\documentclass[a4paper,11pt]{article}
\pdfoutput=1
\usepackage{jheppub}

\usepackage[utf8]{inputenc}

\usepackage{xcolor}

\usepackage{amsmath}
\usepackage{amssymb}
\usepackage{tikz}
\usepackage{siunitx}
\usepackage{physics}
\ExplSyntaxOn
\msg_redirect_name:nnn{siunitx}{physics-pkg}{none}
\ExplSyntaxOff

\usepackage{slashed}

\usepackage{overpic}

\usepackage{graphicx}

\usepackage{mathtools}

\usepackage{slashed}

\newcommand{\Lt}{\mathbf{L}}
\newcommand{\Pt}{\mathbf{P}}

\newcommand{\Kt}{\mathbf{K}}
\newcommand{\rt}{\mathbf{r}}
\newcommand{\xt}{\mathbf{x}}

\newcommand{\kt}{\mathbf{k}}
\newcommand{\qt}{\mathbf{q}}

\newcommand{\Kb}{K}

\newcommand{\kmin}{k_\text{min}}
\newcommand{\deltas}{\delta_s}

\newcommand{\lo}{\mathrm{LO}}

\newcommand{\cf}{C_F}
\newcommand{\as}{\alpha_s}
\newcommand{\aem}{\alpha_\text{em}}

\newcommand{\dipole}{\mathcal{S}_{01}}
\newcommand{\tripole}{\mathcal{S}_{012}}

\renewcommand{\order}[1]{O \qty( #1 )} 
\renewcommand{\vdot}{\cdot} 

\title{ The transverse DIS structure function at low $x$ at NLO with alternative rapidity regularization schemes}

\author[a]{Tolga Altinoluk,}
\affiliation[a]{Theoretical Physics Division, National Centre for Nuclear Research,
Pasteura 7, Warsaw 02-093, Poland}
\emailAdd{tolga.altinoluk@ncbj.gov.pl}

\author[a]{Guillaume Beuf,}
\emailAdd{guillaume.beuf@ncbj.gov.pl}

\author[b]{Jani Penttala}
\affiliation[b]{Universit\'e Paris-Saclay, CNRS/IN2P3, IJCLab, 91405 Orsay, France
}
\emailAdd{jani.penttala@ijclab.in2p3.fr}

\abstract{
In this work, we compute the next-to-leading order (NLO) corrections to the transverse structure function $F_T$ in inclusive deep inelastic scattering (DIS) at low $x$, using three alternative rapidity regularization schemes introduced in our previous study of the longitudinal structure function $F_L$. We first calculate the one-loop corrections to the $\gamma^*_T\to q\bar q$ light-front wave function in momentum space and perform the Fourier transform to mixed space. We find that the one-loop correction factor in mixed space is independent of the photon polarization for all three rapidity regularization schemes. We then compute the contributions from the $q\bar q g$ Fock state and obtain the complete NLO result for $F_T$. The ultraviolet, soft and collinear divergences cancel at the level of the structure function, while the remaining rapidity divergences are absorbed into the high-energy evolution of the dipole operator, formulated in terms of $k^+$, $k^-$, or rapidity, depending on the chosen regularization scheme. The final results for $F_T$ at NLO, after rapidity renormalization, exhibit different patterns of large collinear and anticollinear logarithms depending on the choice of rapidity regulator.   
}

\begin{document}

\maketitle

\section{Introduction}
\label{sec:intro}
At high energies, the rapid growth of the gluon density in hadronic targets is expected to lead to the onset of gluon saturation \cite{Gribov:1983ivg,Mueller:1985wy,McLerran:1993ni,McLerran:1993ka,McLerran:1994vd}, where non-linear QCD effects become important. The Color Glass Condensate (CGC) effective theory \cite{Gelis:2010nm,Albacete:2014fwa,Blaizot:2016qgz} provides a suitable framework to describe scattering processes in this regime. The nonlinear rapidity evolution is provided by the Balitsky-Kovchegov / Jalilian-Marian-Iancu-McLerran-Weigert-Leonidov-Kovner (BK/JIMWLK) evolution~\cite{Balitsky:1995ub,Kovchegov:1999yj,Kovchegov:1999ua,Jalilian-Marian:1996mkd,Jalilian-Marian:1997qno,Jalilian-Marian:1997jhx,Jalilian-Marian:1997ubg,Kovner:2000pt,Weigert:2000gi,Iancu:2000hn,Iancu:2001ad,Ferreiro:2001qy} within the framework of this effective theory.  Inclusive deep inelastic scattering (DIS) at low $x$ provides an important probe of gluon saturation within the dipole factorization framework \cite{Bjorken:1970ah,Nikolaev:1990ja,Nikolaev:1991et}. For quantitative phenomenological applications, it is essential to go beyond leading-order (LO) accuracy and include next-to-leading order (NLO) corrections in the strong coupling. Over the past years, substantial progress has been made towards extending the CGC framework to NLO accuracy. On the one hand, the NLO corrections to the nonlinear evolution equations have been computed \cite{Balitsky:2007feb,Balitsky:2009xg,Balitsky:2013fea,Kovner:2013ona,Kovner:2014lca,Lublinsky:2016meo}. On the other hand, the fixed-order NLO corrections to a wide range of observables have been calculated, particularly for processes involving  DIS \cite{Balitsky:2010ze,Balitsky:2012bs,Beuf:2011xd,Beuf:2016wdz,Beuf:2017bpd,Ducloue:2017ftk,Hanninen:2017ddy,Beuf:2020dxl,Hanninen:2022gje,Casuga:2025etc,Beuf:2021qqa,Beuf:2021srj,Beuf:2022ndu,Caucal:2024cdq,Bergabo:2024ivx,Bergabo:2022zhe,Altinoluk:2024vgg,Altinoluk:2025dwd,Caucal:2021ent,Taels:2022tza,Caucal:2023fsf,Bergabo:2023wed,Bergabo:2022tcu,Caucal:2024nsb,Roy:2019hwr,Taels:2023czt,Beuf:2022kyp,Beuf:2024msh,Fucilla:2023mkl,Boussarie:2016ogo,Boussarie:2019ero,Fucilla:2022wcg,Boussarie:2016bkq,Mantysaari:2022kdm,Mantysaari:2022bsp,Mantysaari:2021ryb}. These developments are particularly important for precision phenomenology at the future Electron-Ion Collider (EIC).

At NLO, the calculation involves both transverse-momentum and longitudinal-mo\-men\-tum integrations, which give rise to different types of divergences. Ultraviolet (UV) and collinear divergences associated with transverse-momentum integrations are conveniently regularized using dimensional regularization in $D=4-2\epsilon$ dimensions. On the other hand, integrations over the longitudinal momentum $k^+$  of the emitted gluon lead to soft and rapidity divergences\footnote{As in Ref.~\cite{Altinoluk:2025tms}, we always choose a frame in which the dense target is left-moving, with a large momentum component $P^-$, and the dilute projectile (here the virtual photon) is right-moving, with a large momentum component $q^+$.}. In most of NLO calculations within the CGC framework, these divergences are regulated by introducing a lower cutoff $k_{\rm min}^+$ on the gluon longitudinal momentum. The limit $k^+_{\rm min}\to 0$ is then taken after the $\epsilon\to 0$ limit. 

However, the conventional $k^+$ cutoff prescription has several limitations. In particular, it does not provide a clean separation between soft and rapidity divergences. Moreover, the use of $k^+$ as the regularization variable naturally leads to high-energy evolution formulated in terms of this longitudinal momentum component. This choice is not optimal for DIS, where the resulting evolution can generate large collinear and anticollinear logarithms that require appropriate resummation. These issues have been extensively studied in the literature, leading to various prescriptions for improving the perturbative stability of high-energy evolution, including collinear resummation and the implementation of kinematical constraints \cite{Salam:1998tj,Motyka:2009gi,Beuf:2014uia,Iancu:2015vea,Iancu:2015joa,Hatta:2016ujq,Ducloue:2019ezk,Boussarie:2025mzh,Avsar:2011ds,Lappi:2015fma,Lappi:2016fmu}.

In Ref.~\cite{Altinoluk:2025tms}, we introduced three alternative rapidity regulators, closely related to the $\eta$ regulator \cite{Chiu:2011qc,Chiu:2012ir}, the analytic regulator \cite{Becher:2010tm,Becher:2011dz} and the pure rapidity regulator \cite{Ebert:2018gsn} used in transverse-momentum-dependent (TMD) factorization\footnote{ Other rapidity regularization prescriptions used in TMD factorization include Wilson lines taken off the light cone \cite{Collins:2011zzd}, the $\delta$ regulator \cite{Echevarria:2011epo,Echevarria:2012js,Echevarria:2015usa,Echevarria:2015byo} and the exponential regulator \cite{Li:2016axz}.}, with applications of the former to small $x$ physics \cite{Liu:2020mpy,Liu:2022ijp,Kang:2019ysm,Mukherjee:2023snp}. These prescriptions allow the high-energy evolution to be formulated in terms of $k^+$, $k^-$, or rapidity, with the choice determined by the regulator adopted in the calculation. Moreover, the rapidity regulator is removed at fixed $\epsilon$, before taking the four-dimensional limit, allowing rapidity divergences to be treated separately from those regulated by dimensional regularization. We applied these prescriptions to the NLO calculation of the longitudinal structure function $F_L$ in inclusive DIS at low $x$, providing a nontrivial test of the different regularization schemes. 

In the present work, we extend the analysis of Ref. \cite{Altinoluk:2025tms} to the transverse structure function $F_T$, thereby completing the NLO calculation of the inclusive DIS structure functions, including $F_2=F_L+F_T$, within the three rapidity regularization schemes. Since $F_2$ is the most precisely measured inclusive DIS observable, this extension is an important step towards phenomenological applications, particularly NLO fits of the dipole amplitude to HERA data. The transverse photon case is technically more involved than the longitudinal one due to the more complicated Dirac structure of the $\gamma^*_T\to q\bar q$ light-front wave function (LFWF), which gives rise to additional loop integrals and more involved Fourier transforms. The calculation therefore provides a nontrivial test of the consistency of the different rapidity regularization prescriptions. In particular, we find that the one-loop correction factor multiplying the $q\bar q$ LFWF in mixed space is independent of the photon polarization for all three rapidity regularization schemes. 

The paper is organized as follows. In Sec. \ref{sec:framework}, we briefly recall the theoretical framework for inclusive DIS at low $x$ and introduce the rapidity regularization prescriptions used in our calculation. In Sec. \ref{sec:gamma_T_qqbar}, we compute the one-loop corrections to the $\gamma^*_T\to q\bar q$ LFWF in momentum space and perform the Fourier transform to mixed space. The NLO contributions to the $q\bar q g$ Fock state are calculated in Sec.~\ref{sec:FT_qqbarg}, and the final results for the transverse structure function $F_T$ are presented in Sec. \ref{sec:FT_final}. We summarize our findings in Sec. \ref{sec:conclu}. Additional technical details are provided in the appendices. 

\section{Theoretical framework
\label{sec:framework}}
In this section, we recall the theoretical framework for the calculation of the transverse structure function at NLO at low $x$, following the conventions of Ref.~\cite{Altinoluk:2025tms}. We first introduce the dipole factorization formula for inclusive DIS and then specify the dimensional and rapidity regularization prescriptions used throughout the calculation.

\subsection{Inclusive DIS at low $x$ at NLO}
\label{subsec:Inclusive_DIS}

We consider inclusive DIS at low $x$ in the eikonal approximation, and neglecting quark masses. In this limit, the virtual photon fluctuates into a partonic Fock state before interacting with the target. The photon splitting is described by perturbative LFWFs,  whereas the interaction of the partons with the target is encoded in Wilson lines. At NLO in $\as$, the relevant Fock states are $q\bar q$ and $q\bar q g$.  

Using the optical theorem, the total cross section for a virtual photon of polarization $\lambda$ scattering off the target can be written as~\cite{Beuf:2016wdz, Beuf:2017bpd,Altinoluk:2025tms}   
\begin{equation}
\begin{split}
    \sigma_\lambda
    =&
2 N_c  \widetilde{ \sum_{q \bar q}}
   2 q^+ 2\pi \delta(k_0^+ + k_1^+ - q^+)
   \abs{\widetilde \psi_{\gamma_\lambda^* \to q_0 + \bar q_1}}^2
    \Re[ 1 - \dipole ]
    \\
    &+
 2 N_c C_F \widetilde{ \sum_{q \bar q g}}
   2 q^+ 2\pi \delta(k_0^+ + k_1^+ + k_2^+ - q^+)
   \abs{\widetilde \psi_{\gamma_\lambda^* \to q_0 + \bar q_1 + g_2}}^2
    \Re[ 1 - \tripole ]
    +O(\alpha_{\textrm{em}} \alpha_s^2)
\end{split}
\label{eq:sigma_NLO}
\end{equation}
Here $q$ is the photon momentum, with $Q^2=-q^2>0$, and the labels $0$, $1$ and $2$ refer to the quark, antiquark and gluon respectively. The quantities $\widetilde\psi$ are reduced LFWFs in mixed space, expressed in terms of transverse positions $\xt_i$ and longitudinal momenta $k_i^+$, with the overall momentum-conserving delta function, overall transverse phase and color structure factored out, using the normalization conventions of Ref.~\cite{Altinoluk:2025tms}.   

The sums and phase-space integrations are defined by
\begin{equation}
    \widetilde{\sum_n}
    =
    \sum_f
    \sum_\text{helicities}
    \int
    \prod_{i \in n}
    \qty[ \frac{\dd[2-2\epsilon]{\xt_i} \dd{k_i^+}}{2k_i^+ (2\pi)} ]
    \label{Fock_state_phase_space}
\end{equation}
where $f$ labels the quark flavor and the helicity sum runs over the partons in the Fock state $n$. The color sums have already been performed in Eq.\eqref{eq:sigma_NLO}. At the accuracy considered here, the $q\bar q$ contribution includes the squared LO LFWF and its interference with the one-loop correction, whereas the $q\bar q g$ contribution involves the squared tree-level LFWF. 

The eikonal interaction with the target is encoded in the dipole and tripole operators, 
\begin{align}
\dipole &\equiv \frac{1}{N_c}\mathrm{tr}\qty[U_F(\xt_0)U_F^\dagger(\xt_1)], 
\label{eq:dipole_definition}
\\
\tripole & \equiv \frac{1}{N_c\, C_F}\mathrm{tr}\qty[t^b U_F(\xt_0) t^a U_F^\dagger(\xt_1)] U_A^{ba}(\xt_2), 
\label{eq:tripole_definition}
\end{align}
where $U_F(\xt)$ and $U_A(\xt)$ are the eikonal Wilson lines through the target at transverse position $\xt$, in the fundamental and adjoint representations, respectively. The fundamental generators are normalized as $\mathrm{tr}[t^at^b]=\delta^{ab}/2$, and $C_F=(N_c^2-1)/(2N_c)$. Target expectation values of these operators are understood in Eq. \eqref{eq:sigma_NLO}. 

The transverse cross section is defined as the average over the transverse polarizations of the photon. In dimensional regularization, we take this average over $D_s-2=2(1-\deltas\epsilon)$ polarization states, 
\begin{align}
\sigma_T\equiv \frac{1}{D_s-2}\sum_{\lambda\in T}\sigma_\lambda, 
\label{eq:sigma_T_average}
\end{align}
where $D_s$ and $\deltas$ are defined in Sec.~\ref{sec:regulators}. In the four-dimensional limit this reduces to $\sigma_T=\frac{1}{2}\sum_{\lambda=\pm 1}\sigma_\lambda$.\footnote{We treat the transverse photon polarizations in the same way as the gluon polarizations, with $D_s-2$ states in both cases.
}

In the low-$x$ limit considered here, DIS structure functions are related to the photon cross sections by 
\begin{align}
F_T=\frac{Q^2}{(2\pi)^2\aem}\, \sigma_T, 
\qquad 
F_L=\frac{Q^2}{(2\pi)^2\aem}\, \sigma_L, 
\qquad
F_2=F_L+F_T\, .
\end{align}
The longitudinal contribution was studied in Ref.~\cite{Altinoluk:2025tms}. In the present work, we compute the transverse contribution using the same rapidity regularization schemes. 

\subsection{Regularization schemes}
\label{sec:regulators}
We follow the regularization prescriptions introduced in Ref. \cite{Altinoluk:2025tms}, and recall their main features here. Transverse integrations are performed in $D-2=2-2\epsilon$ dimensions. For the polarization sums and numerator algebra, we distinguish between conventional dimensional regularization (CDR) and the four-dimensional helicity (FDH) scheme by introducing  
\begin{equation}
    D_s=4-2\deltas\epsilon,
    \qquad
    \deltas=
    \begin{cases}
        1 & \text{in CDR},\\
        0 & \text{in FDH}.
    \end{cases}
\end{equation}
In particular, metric traces arising purely from the numerator algebra are evaluated in $D_s$ dimensions, and both the gluon and transverse photon polarizations are treated in $D_s-2$ dimensions. 

Dimensional regularization is supplemented by one of the following three rapidity regulators\footnote{Note that in the context of Light-Front perturbation theory (LFPT), the $-$ component of the momenta of each partons in each intermediate Fock state is integrated over from start, and the $+$ component is always positive and oriented towards the future. Hence, the absolute value in Eqs.~\eqref{def_etaplus_reg}, \eqref{def_etaminus_reg} and \eqref{def_pure_rap_reg} has no effect. In the context of TMD physics, rapidity regularization is in principle needed only for real gluons in cut diagrams, which have a fixed orientation of the energy flow, so that the situation is similar. By contrast, extra care would be required in the implementation of rapidity regularization for virtual diagrams a low $x$ when using ordinary Feynman diagrams instead of LFPT.}: 
\begin{enumerate}
    \item $\eta^+$ \textit{regulator}:
\begin{equation}
    \int_0^\infty\frac{\dd{k_2^+}}{k_2^+}\, (\cdots) \mapsto
    \int_{0}^\infty \frac{\dd{k_2^+}}{k_2^+}\,
    \qty(\frac{|k_2^+|}{\nu_B^+})^\eta\, (\cdots),
    \label{def_etaplus_reg}
\end{equation}
    \item $\eta^-$ \textit{regulator}:
\begin{equation}
    \int_0^\infty \frac{\dd{k_2^+}}{k_2^+}\, (\cdots) \mapsto
    \int_{0}^\infty \frac{\dd{k_2^+}}{k_2^+}\,
    \qty(\frac{\nu_B^-}{|k_2^-|})^\eta\, (\cdots)
    =
    \int_{0}^\infty \frac{\dd{k_2^+}}{k_2^+}\,
    \qty(\frac{2k_2^+\nu_B^-}{\kt_2^2})^\eta\, (\cdots),
    \label{def_etaminus_reg}
\end{equation}
    \item \textit{pure rapidity regulator}:
\begin{equation}
    \int_0^\infty \frac{\dd{k_2^+}}{k_2^+}\, (\cdots) \mapsto
    \int_{0}^\infty \frac{\dd{k_2^+}}{k_2^+}\,
    \qty(\frac{|k_2^+| \nu_B^-}{|k_2^-| \nu_B^+})^{\frac{\eta}{2}}
    (\cdots)
    =
    \int_{0}^\infty \frac{\dd{k_2^+}}{k_2^+}\,
    \qty(\frac{2 (k_2^+)^2 \nu_B^-}{\kt_2^2 \nu_B^+})^{\frac{\eta}{2}}
    (\cdots).
    \label{def_pure_rap_reg}
\end{equation}
\end{enumerate}
Here, $k_2$ is the gluon momentum, with $k_2^-=\kt_2^2/(2k_2^+)$ taken at its on-shell value, and $\nu_B^\pm$ are the bare rapidity scales. 

In all three cases, we first expand around $\eta=0$ at fixed $\epsilon$, and only afterwards around $\epsilon=0$. The coefficient of the $1/\eta$ pole is therefore kept with its full $\epsilon$ dependence, whereas terms of order $\eta f(\epsilon)$, with an arbitrary function $f$, are discarded. 

Following Ref.~\cite{Altinoluk:2025tms}, after changing variable to the $+$ momentum fraction $\xi$ carried by the gluon, we isolate the rapidity divergence by adding and subtracting the value of the integrand at $\xi=0$. The subtraction makes the remaining integral rapidity safe, allowing us to set $\eta=0$ in that term. This gives results of the form 
\begin{equation}
\begin{split}
    I(\eta,\epsilon)
    &\equiv
    \int_0^1 \dd{\xi}\,
    \xi^{-1+\eta}F(\xi,\eta,\epsilon)
    \\
    &=
    \frac{F(0,\eta,\epsilon)}{\eta}
    +\int_0^1 \frac{\dd{\xi}}{(\xi)_+}
        F(\xi,0,\epsilon)
    +\order{\eta f(\epsilon)},
\end{split}
\label{split_etapole_plusdistr}
\end{equation}
where $F$ is regular at $\xi=0$, and
\begin{equation}
    \int_0^1 \frac{\dd{\xi}}{(\xi)_+}\,f(\xi)
    \equiv
    \int_0^1 \frac{\dd{\xi}}{\xi}
    \qty[f(\xi)-f(0)].
\end{equation}
The plus-distribution term is independent of the rapidity regulator, and the rapidity regulator dependence of $F(0,\eta,\epsilon)$ is in the first term. The further expansion in $\eta$ of that first term generates a regulator-independent $1/\eta$ pole contribution and a regulator-dependent contribution of order $\eta^0$, which can still contain poles in $\epsilon$. As shown in Ref. \cite{Altinoluk:2025tms}, at NLO the result with the pure rapidity regulator is the arithmetic mean of those obtained with the $\eta^+$ and $\eta^-$ regulators. We therefore compute only the latter two explicitly. 

\section{\texorpdfstring{NLO corrections to the $\gamma_T^*\rightarrow q\bar{q}$ LFWF}
{NLO corrections to the gammaT qq LFWF}}
\label{sec:gamma_T_qqbar}

In this section, we compute the one-loop corrections to the $\gamma_T^*\to q\bar q$ LFWF using the rapidity regularization prescriptions introduced in Sec. \ref{sec:regulators}. We follow the notation and diagram labeling of Ref. \cite{Beuf:2016wdz}, where this calculation was performed with a cut-off on the gluon longitudinal momentum. We first obtain the LFWF in momentum space and then perform the Fourier transform to mixed space, which enters the $q\bar q$ contribution to the transverse structure function $F_T$.  

\subsection{General structure}
\begin{figure}
\setbox1\hbox to 10cm{
\includegraphics{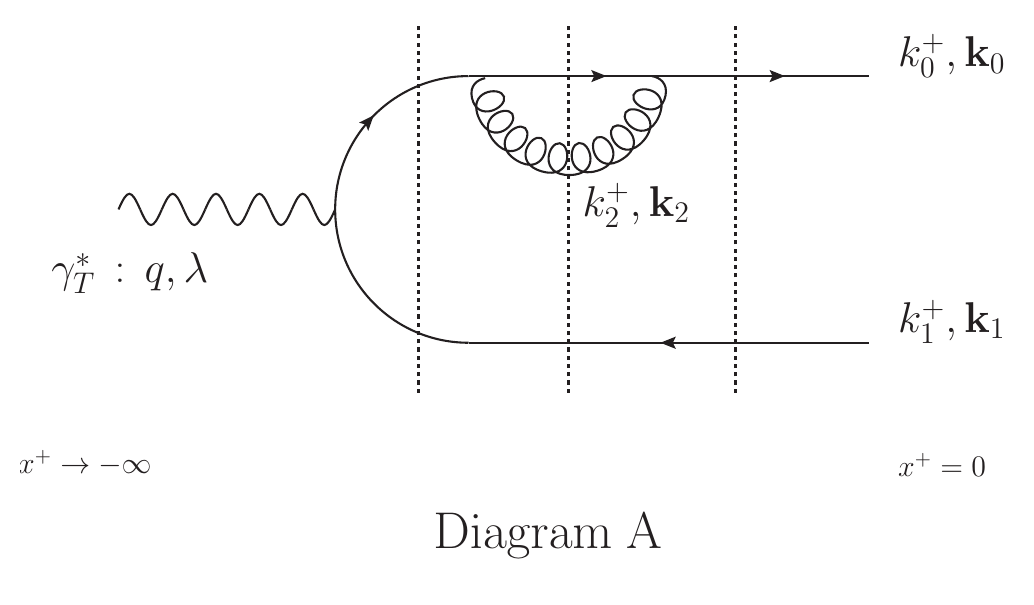}
}
\setbox2\hbox to 10cm{
\includegraphics{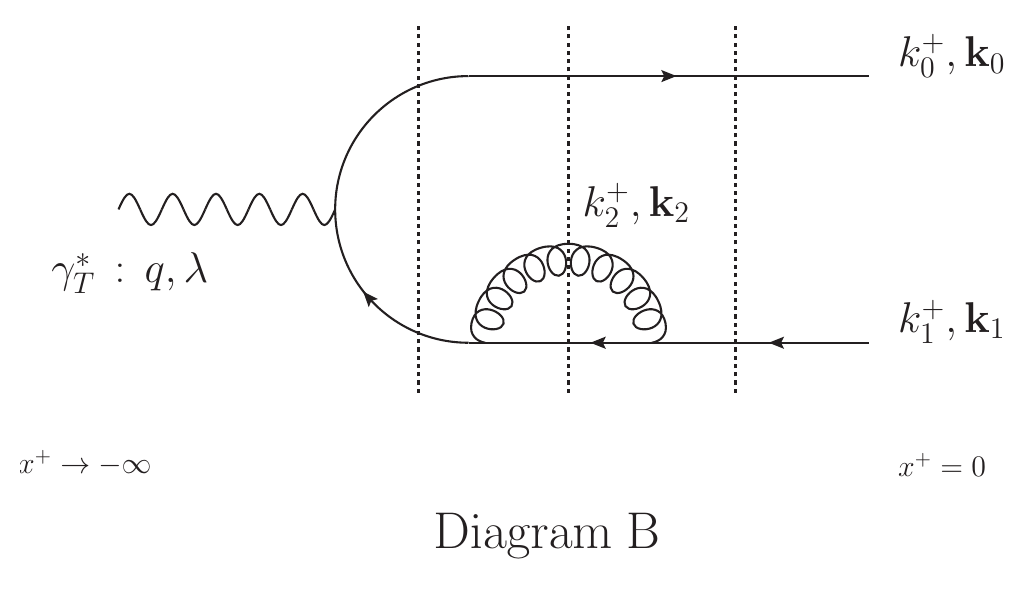}
}
\setbox3\hbox to 10cm{
\includegraphics{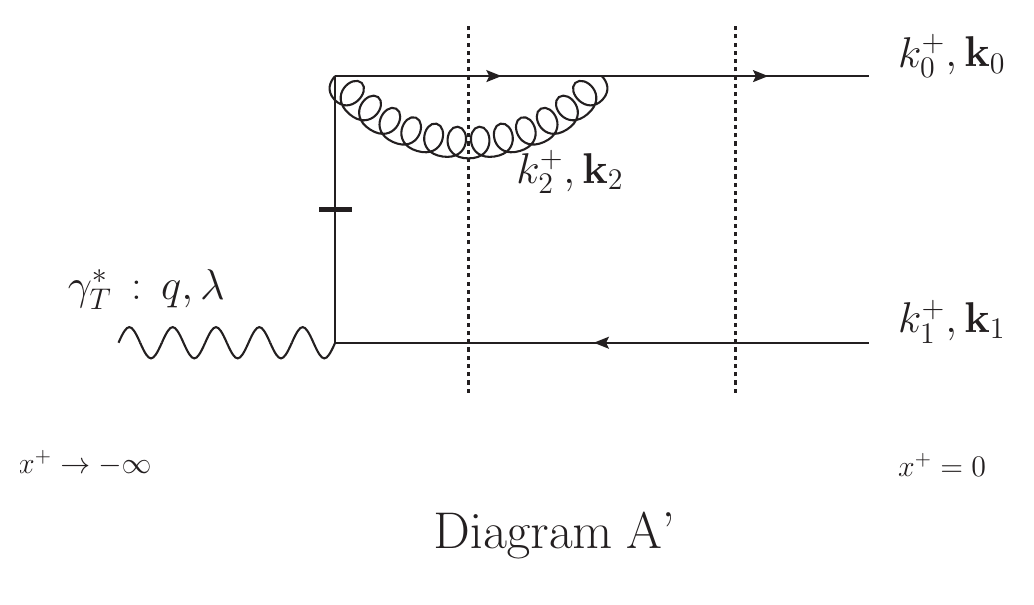}
}
\setbox4\hbox to 10cm{
\includegraphics{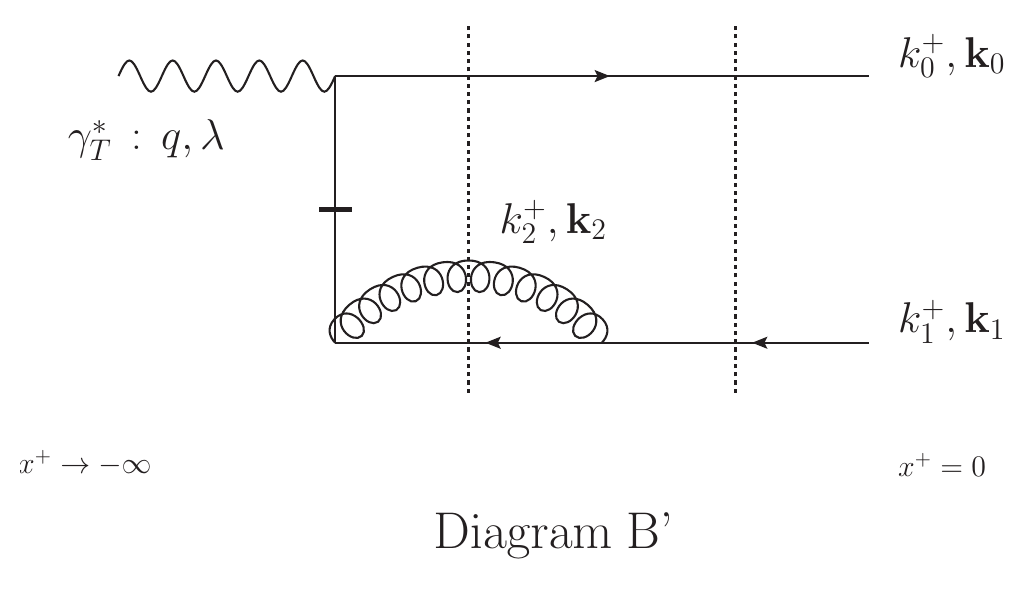}
}
\setbox5\hbox to 10cm{
\includegraphics{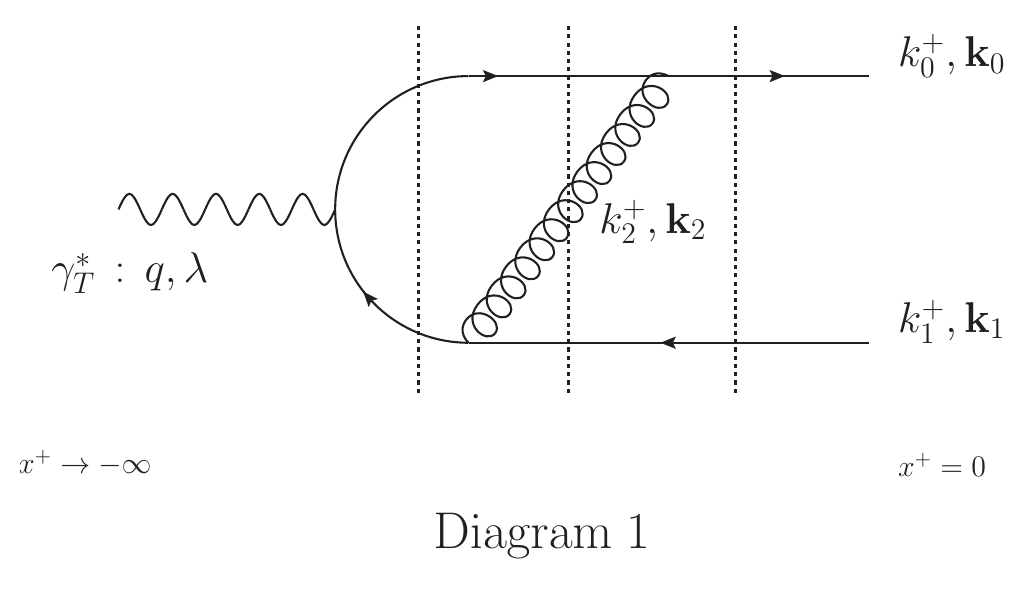}
}
\setbox6\hbox to 10cm{
\includegraphics{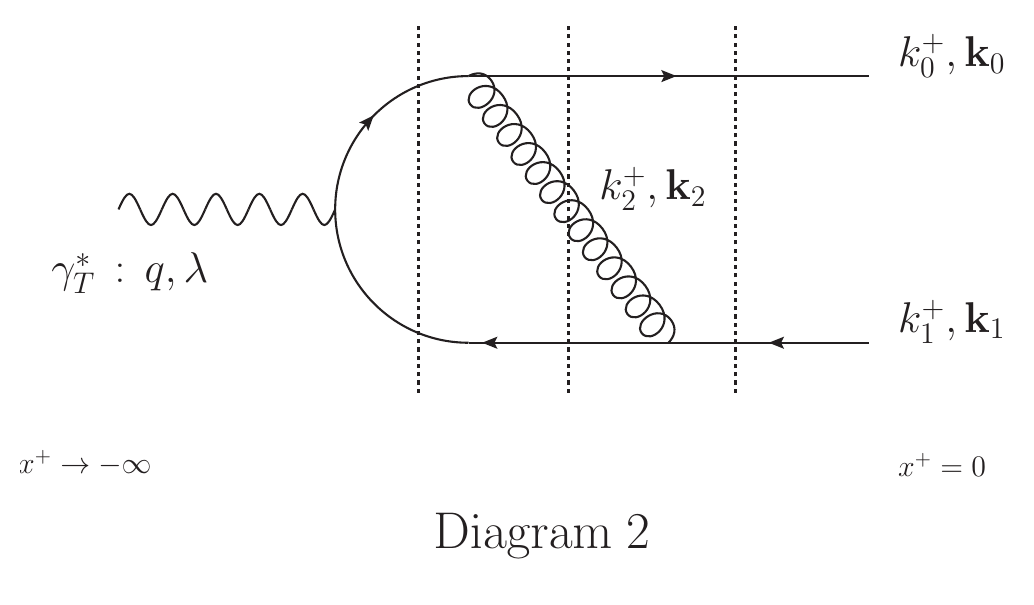}
}
\setbox7\hbox to 10cm{
\includegraphics{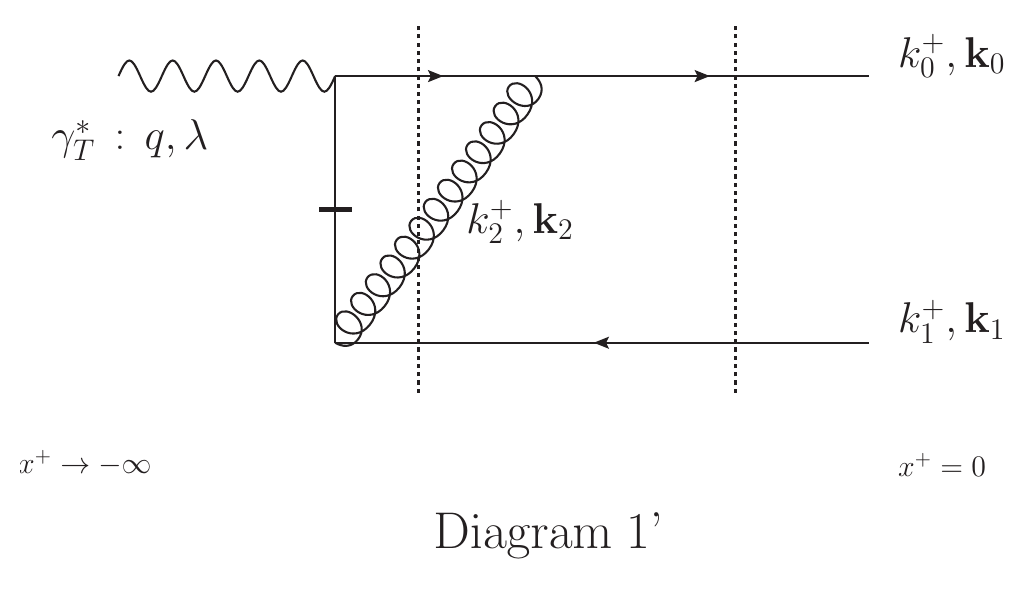}
}
\setbox8\hbox to 10cm{
\includegraphics{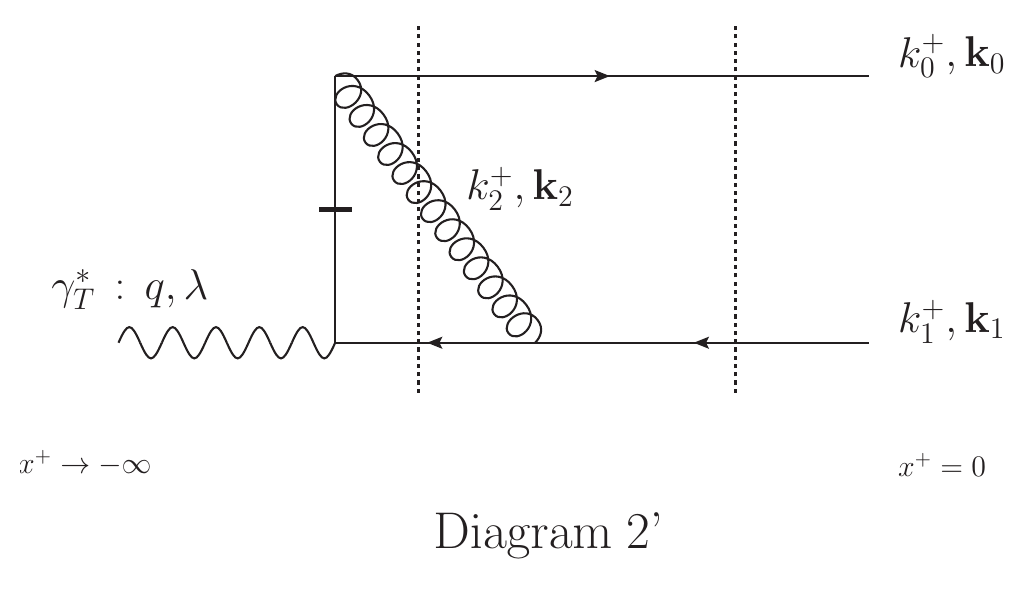}
}
\setbox9\hbox to 10cm{
\includegraphics{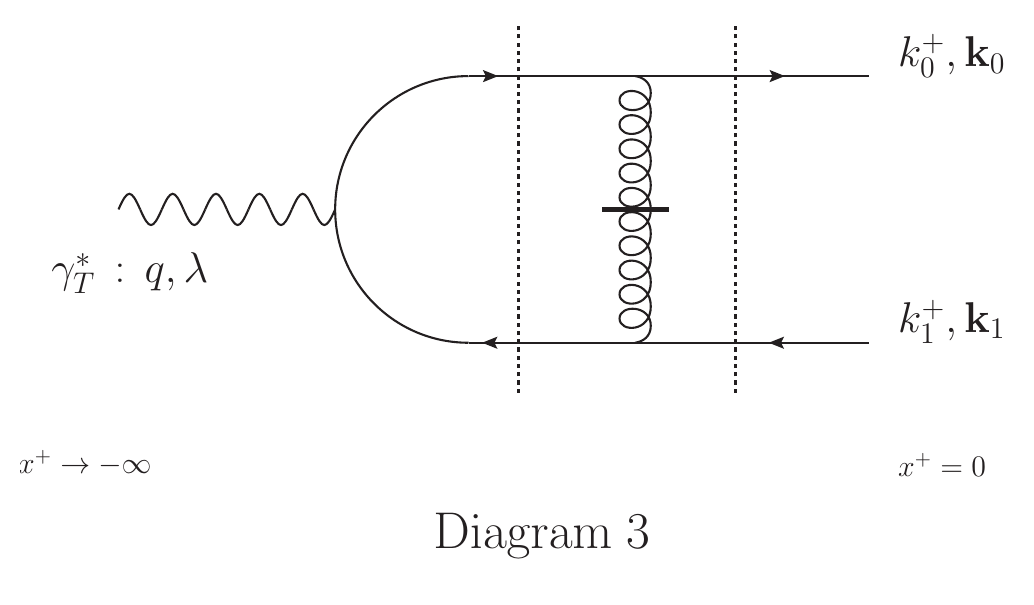}
}
\begin{center}
\resizebox*{8.5cm}{!}{\hspace{-7cm}\mbox{\box1 \hspace{9cm} \box2}}
\resizebox*{8.5cm}{!}{\hspace{-7cm}\mbox{\box3 \hspace{9cm} \box4}}
\resizebox*{8.5cm}{!}{\hspace{-7cm}\mbox{\box5 \hspace{9cm} \box6}}
\resizebox*{8.5cm}{!}{\hspace{-7cm}\mbox{\box7 \hspace{9cm} \box8}}
\resizebox*{8cm}{!}{\mbox{\box9 \hspace{9cm}}}
\caption{\label{fig:NLO_qqbar_diagrams_T}Light-front perturbation theory diagrams giving non-vanishing contributions to the NLO corrections to the $\gamma_T^* \to q  \bar q$ light-front wave-function: self-energy diagrams $A$ and $B$ and their variants $A'$ and $B'$ with an instantaneous quark line, and vertex correction diagrams $1$ and $2$ and their variants $A'$ and $B'$ with an instantaneous quark line, or $3$ with an instantaneous gluon line. Vertical dotted lines indicate the energy denominators associated with an intermediate Fock state.
}
\end{center}
\end{figure}

At leading order (LO), the momentum-space LFWF for the splitting of a transversely polarized virtual photon into a massless quark-antiquark pair reads~\cite{Beuf:2016wdz}
\begin{equation}
{\Psi}^{\lo}_{\gamma^*_T\rightarrow q_0+\bar{q}_1}
=
(2\pi)^{3-2\epsilon}\, \delta^{(3-2\epsilon)}(k_0+k_1-q)\,
\delta_{\alpha_0 \alpha_1}\,
\frac{e e_f\, \mu^{\epsilon}}{\textrm{ED}_{\lo}}\;
\overline u(0)\, \slashed{\varepsilon}_\lambda(q)\, v(1)
\, ,
\label{LO_LFWF_T}
\end{equation}
where $e_f$ is the quark electric charge in units of $e$, $\alpha_0$ and $\alpha_1$ are the quark and antiquark color indices, and $\varepsilon_\lambda^\mu(q)$ is the photon polarization vector. The notation $u(0)$ and $v(1)$ denotes spinors with momenta $k_0$ and $k_1$ and their respective light-front helicities. The delta function enforces conservation of the plus and transverse components of momentum.  

Following Ref.~\cite{Altinoluk:2025tms}, we introduce
\begin{equation}
\Pt\equiv \kt_0-\frac{k_0^+}{q^+}\qt
=
-\kt_1+\frac{k_1^+}{q^+}\qt\, , 
\qquad
\overline{Q}^2\equiv z(1-z)Q^2\, , 
\end{equation}
where $z=k_0^+/q^+$ is the quark longitudinal momentum fraction, so that $k_1^+=(1-z)q^+$. The LO light-front energy denominator is then 
\begin{equation}
\textrm{ED}_{\lo} = q^- - k_0^- - k_1^- = -\frac{q^+}{2k_0^+k_1^+}\, \Big[\Pt^2+\overline{Q}^2\Big]
\, .
\label{eq:ED_LO_T}
\end{equation}

Choosing a frame with $\qt=0$, the photon polarization vector has only transverse components $\varepsilon_\lambda^i$. The LO Dirac structure in Eq.~\eqref{LO_LFWF_T} can then be expressed in terms of the good components of the spinors as 
\begin{equation}
\overline u(0)\, \slashed{\varepsilon}_\lambda(q)\, v(1)
=
\frac{q^+}{2k_0^+k_1^+}\;
\varepsilon_\lambda^i\, \Pt^j\;
\overline u(0)\gamma^+
\Big[(2z\!-\!1)\,\delta^{ij}+\frac{1}{2}\big[\gamma^j,\gamma^i\big]\Big]
v(1)
\, ,
\label{eps_slash_good}
\end{equation}
where $\{\gamma^i,\gamma^j\}=-2\delta^{ij}$. This form makes the dependence on the relative transverse momentum explicit and will be useful when performing the Fourier transform to mixed space.

At NLO, the Dirac structure of the vertex corrections is richer than in the longitudinal case. Following Ref.~\cite{Beuf:2016wdz}, the NLO LFWF can be written as
\begin{equation}
\begin{split}
{\Psi}_{\gamma^*_T\rightarrow q_0+\bar{q}_1}
=&\,
(2\pi)^{3-2\epsilon}\, \delta^{(3-2\epsilon)}(k_0+k_1-q)\,
\delta_{\alpha_0 \alpha_1}\,
\frac{e e_f\, \mu^{\epsilon}}{\textrm{ED}_{\lo}}
\bigg\{
\qty[1+\frac{\as \cf}{2\pi}\,{\cal V}^{T}]\,
\overline u(0)\, \slashed{\varepsilon}_\lambda(q)\, v(1)
\\
&
+\frac{\as \cf}{2\pi}\,{\cal N}^{T}\,
\frac{(\Pt\vdot\boldsymbol{\varepsilon}_\lambda)}{q^+}\,
\overline u(0)\gamma^+ v(1)
\bigg\}
+\order{e\, \as^2}
\, .
\end{split}
\label{NLO_qqbar_LFWF_T}
\end{equation}
In the present study, we focus on the loop factor ${\cal V}^T$ multiplying the LO Dirac structure. The coefficient ${\cal N}^T$ vanishes in the four-dimensional limit after combining the contributions from the  vertex correction diagrams $1$ and $2$ in Fig. \ref{fig:NLO_qqbar_diagrams_T}, as in Ref.~\cite{Beuf:2016wdz}. Indeed, the factor $\Pt\cdot\boldsymbol{\varepsilon}_\lambda$ changes sign under quark-antiquark exchange, whereas the integrated coefficient ${\cal N}_1^T$ is symmetric under $z\leftrightarrow (1-z)$. The additional contributions arising from the transverse-momentum-dependent rapidity regulators preserve this symmetry, so that the cancellation holds for all three rapidity regularization schemes, as demonstrated in Appendix~\ref{app:NT_cancellation}.

The instantaneous diagrams (denoted $1'$, $A'$, $2'$, $B'$ and $3$ on Fig.~\ref{fig:NLO_qqbar_diagrams_T} and in Ref.~\cite{Beuf:2016wdz}) vanish in dimensional regularization for transverse photon polarization, also with the rapidity regulators considered here. As shown in Ref. \cite{Beuf:2016wdz}, their contributions reduce to transverse integrals that vanish by rotational symmetry. The loop factor $\mathcal{V}^T$ therefore receives contributions from the self-energy diagrams $A$ and $B$ and the vertex correction diagrams $1$ and $2$, shown in Fig.~\ref{fig:NLO_qqbar_diagrams_T}:
\begin{equation}
    \mathcal{V}^T
    =
    \mathcal{V}_A^T
    +
    \mathcal{V}_B^T
    +
    \mathcal{V}_1^T
    +
    \mathcal{V}_2^T
    \, .
   \end{equation}
Diagrams $B$ and $2$ can be related to diagrams $A$ and $1$, respectively, by exchanging $z \leftrightarrow 1-z$.
It is thus sufficient to compute the corrections on the quark side. For the loop corrections on the quark side, corresponding to diagrams A and $1$ in Fig. \ref{fig:NLO_qqbar_diagrams_T}, we parametrize the gluon plus momentum as $k_2^+=\xi k_0^+$. The longitudinal momenta are then written as 
\begin{align}
\label{eq:xi_variable}
    k_0^+ &= z q^+,
    &
    k_1^+ &=(1-z) q^+,
    &
    k_2^+ &= z \xi q^+
\end{align}
with $0<z<1$ and $0<\xi<1$. 

Introducing the relative transverse loop momentum $\Kt=\kt_2-\xi\kt_0$, we use scalar integrals defined and evaluated in Ref. \cite{Beuf:2016wdz}, also employed in the longitudinal calculation of Ref.~\cite{Altinoluk:2025tms}, 
\begin{align}
\mathcal{A}_0(\Delta)
&\equiv
4\pi\, \mu^{2\epsilon}
\int \frac{\dd[2-2\epsilon]{\Kt}}{(2\pi)^{2-2\epsilon}}\,
\frac{1}{\left[\Kt^2+\Delta\right]}
=
\Gamma\qty(\epsilon)
\qty[
\frac{\Delta}{ 4\pi \mu^2}
]^{-\epsilon},
\label{eq:A0}
\\
    \mathcal{B}_0 &\equiv
    4\pi \mu^{2\epsilon}
\int \frac{\dd[2-2\epsilon]{\Kt}}{(2\pi)^{2-2\epsilon}}
\frac{1}{\qty[\Kt^2 + \Delta_1]  \qty[(\Kt+\Lt)^2 + \Delta_2]}
\, ,
\label{eq:B0}
\end{align}
where the arguments relevant to the vertex correction are 
\begin{align}
\Delta_1 &=
\frac{ k_2^+ q^+ ( k_0^+ - k_2^+)}{(k_0^+)^2 k_1^+} \qty[\Pt^2 + \overline{Q}^2]
= \frac{\xi(1\!-\!\xi)}{(1\!-\!z)}\qty[\Pt^2 + \overline{Q}^2]
\, ,
\label{eq:Delta1}
\\
    \Delta_2 &= \frac{(k_0^+ - k_2^+)(k_1^+ + k_2^+)}{k_0^+ k_1^+} \overline{Q}^2
    = (1\!-\!\xi)\left(1\!+\!\frac{z\xi}{1\!-\!z}\right)\overline{Q}^2
    \, ,
    \label{eq:Delta2}
\\
    \Lt &= - \frac{k_0^+ - k_2^+}{k_0^+} \Pt = -(1\!-\!\xi)\Pt
    \, .
\end{align}
The transverse photon calculation also involves tensor integrals, which we decompose as 
\begin{align}
4\pi \mu^{2\epsilon}
\int \frac{\dd[2-2\epsilon]{\Kt}}{(2\pi)^{2-2\epsilon}}
\frac{\Kt^i}{\qty[\Kt^2 + \Delta_1]  \qty[(\Kt+\Lt)^2 + \Delta_2]}
&= \Lt^i\, \mathcal{B}_1
\, ,
\\
4\pi \mu^{2\epsilon}
\int \frac{\dd[2-2\epsilon]{\Kt}}{(2\pi)^{2-2\epsilon}}
\frac{\Kt^i\Kt^j}{\qty[\Kt^2 + \Delta_1]  \qty[(\Kt+\Lt)^2 + \Delta_2]}
&= \delta^{ij}\, \mathcal{B}_{22} + \Lt^i\Lt^j\, \mathcal{B}_{21}
\, .
\end{align}
The coefficients needed below satisfy the Passarino-Veltman relations \cite{Passarino:1978jh} given in Ref.~\cite{Beuf:2016wdz}, 
\begin{align}
\mathcal{B}_1 &= \frac{1}{2\Lt^2}\Big[\mathcal{A}_0(\Delta_1)-\mathcal{A}_0(\Delta_2)+(\Delta_1\!-\!\Delta_2\!-\!\Lt^2)\, \mathcal{B}_0\Big]
\, ,
\label{eq:PV_B1}
\\
(D\!-\!3)\, \mathcal{B}_{22} &= (1\!-\!2\epsilon)\, \mathcal{B}_{22}
=\frac{1}{2}\mathcal{A}_0(\Delta_2) - \Delta_1\, \mathcal{B}_0 - \frac{(\Delta_1\!-\!\Delta_2\!-\!\Lt^2)}{2}\, \mathcal{B}_1
\, .
\label{eq:PV_B22}
\end{align}
The factor $1-2\epsilon=D-3$ in Eq. \eqref{eq:PV_B22} follows from the dimension of the transverse integration space and is independent of $D_s$. It is convenient to introduce the combinations
\begin{equation}
\mathcal{I}_{\pm}
 \equiv \,
 \frac{1}{2}\,
\bigg\{\mathcal{A}_0(\Delta_1)-\mathcal{A}_0(\Delta_2)
\pm(1\!-\!\xi)
\left[\left(1\!+\!\frac{z\xi}{1\!-\!z}\right)\, \Pt^2
  + (1\!-\!\xi)\, \overline{Q}^2 \right]
\mathcal{B}_0\bigg\}
\, ,
\label{I_pm_def}
\end{equation}
where $\mathcal{I}_{+}$ is the combination used in the longitudinal calculation of Ref. \cite{Altinoluk:2025tms}. Equation \eqref{eq:PV_B22} then becomes
\begin{equation}
(1\!-\!2\epsilon)\, \mathcal{B}_{22}
=\frac{1}{2}\mathcal{A}_0(\Delta_2)
- \frac{\xi}{2(1\!-\!\xi)(1\!-\!z)}\, \mathcal{I}_+
+ \qty(\frac{\Pt^2+\overline{Q}^2}{2\Pt^2})\, \mathcal{I}_-
\, .
\label{eq:B22_reduced}
\end{equation}
These definitions and reduction identities refer to the transverse integrals without a rapidity-regulator insertion. The modifications required when the regulator depends on the transverse gluon momentum are discussed below.

\subsection{Self-energy diagrams}

The self-energy correction multiplies the LO LFWF by a photon-polarization-independent loop factor. Consequently, ${\cal V}_A^T={\cal V}_A^L$, and we can use the result of Refs. \cite{Beuf:2016wdz, Altinoluk:2025tms}, 
\begin{align}
{\cal V}_{A}^T
=&\,
-\int_{0}^{k_0^+}\!\!\frac{\dd{k_2^+}}{k_{0}^+}\;
\qty{2 \qty(\frac{k_0^+\!-\!k_2^+}{k_2^+}) +\frac{(D_s\!-\!2) k_2^+}{2k_0^+} }\;
\mathcal{A}_0(\Delta_1)
\nonumber\\
=&\,
-\int_{0}^{1}\!\!\dd{\xi}
\left\{\frac{2(1\!-\!\xi)}{\xi} +(1\!-\!\deltas \epsilon) \xi \right\}\;
\mathcal{A}_0(\Delta_1)
\, .
\label{VA_1}
\end{align}
Since $\Delta_1\propto \xi$ as $\xi\to 0$, the transverse scalar integral supplies a factor $\xi^{-\epsilon}$. The $\xi\to 0$ singularity is therefore regulated by dimensional regularization, and the rapidity regulator can be removed at fixed $\epsilon$. Evaluating the longitudinal integral by analytic continuation gives 
\begin{equation}
\begin{split}
{\cal V}_{A}^T
=&\,
-\frac{\Gamma(1\!+\!\epsilon)}{\epsilon_{\rm UV}}
\qty[\frac{\Pt^2\!+\!\overline{Q}^2}{4\pi\mu^2}]^{-\epsilon}
(1\!-\!z)^{\epsilon}
\Bigg\{
2\frac{\Gamma(-\epsilon)\Gamma(1\!-\!\epsilon)}{\Gamma(1\!-\!2\epsilon)}
-2\frac{\Gamma(1\!-\!\epsilon)^2}{\Gamma(2\!-\!2\epsilon)}
+(1\!-\!\deltas\epsilon)\frac{\Gamma(1\!-\!\epsilon)\Gamma(2\!-\!\epsilon)}{\Gamma(3\!-\!2\epsilon)}
\Bigg\}
\\
=&\,
\frac{\Gamma(1\!+\!\epsilon)}{\epsilon_{\rm UV}}
\qty[\frac{\Pt^2\!+\!\overline{Q}^2}{4\pi\mu^2}]^{-\epsilon}
(1\!-\!z)^{\epsilon}\,
\frac{\Gamma(1\!-\!\epsilon)^2}{\Gamma(1\!-\!2\epsilon)}
\Bigg\{
\frac{2}{\epsilon_{\rm IR}}
+\frac{2}{(1\!-\!2\epsilon)}
-\frac{(1\!-\!\deltas\epsilon)}{2(1\!-\!2\epsilon)}
\Bigg\}
\, ,
\label{VA_2}
\end{split}
\end{equation}
The overall $1/\epsilon$ pole originates from the transverse UV integration, whereas the pole inside the bracket is of IR origin and arises in the $\xi\to 0$ limit. Note that the subscripts UV and IR only indicate the origin of the poles, with $\epsilon_{\rm UV}=\epsilon_{\rm IR}=\epsilon$. 

The antiquark self-energy contribution follows by quark-antiquark exchange, 
\begin{equation}
{\cal V}_B^T={\cal V}_A^T(z\leftrightarrow 1-z)
\end{equation}
which explicitly reads 
\begin{equation}
{\cal V}_{B}^T
=
\frac{\Gamma(1\!+\!\epsilon)}{\epsilon_{\rm UV}}
\qty[\frac{\Pt^2\!+\!\overline{Q}^2}{4\pi\mu^2}]^{-\epsilon}
z^{\epsilon}\,
\frac{\Gamma(1\!-\!\epsilon)^2}{\Gamma(1\!-\!2\epsilon)}
\Bigg\{
\frac{2}{\epsilon_{\rm IR}}
+\frac{2}{(1\!-\!2\epsilon)}
-\frac{(1\!-\!\deltas\epsilon)}{2(1\!-\!2\epsilon)}
\Bigg\}
\, .
\label{VB}
\end{equation}
To facilitate the combination with the vertex corrections, we split ${\cal V}_{A}^T$ into the term proportional to $1/\xi$, which is singular at $\xi\to 0$ but regulated by dimensional regularization, and a remainder term which is integrable in the  $\xi\to 0$ limit, so that we have 
\begin{align}
{\cal V}_{A}^T
=&\,
{\cal V}_{A}^T\Big|_{\mathcal{A}_0(\Delta_1)/\xi}
+{\cal V}_{A}^T\Big|_{\xi \; \textrm{safe}}
\, .
\end{align}
The first contribution reads 
\begin{align}
{\cal V}_{A}^T\Big|_{\mathcal{A}_0(\Delta_1)/\xi}
=&\,
-2\int_0^1\frac{\dd{\xi}}{\xi}\, \mathcal{A}_0(\Delta_1)
=
2\,\frac{\Gamma(1\!+\!\epsilon)}{\epsilon_{\rm UV}\, \epsilon_{\rm IR}}
\qty[\frac{\Pt^2\!+\!\overline{Q}^2}{4\pi\mu^2}]^{-\epsilon}
(1\!-\!z)^{\epsilon}\,
\frac{\Gamma(1\!-\!\epsilon)^2}{\Gamma(1\!-\!2\epsilon)}
\, .
\label{VA_A0Delta1_div}
\end{align}
The remaining contribution, which is regular at $\xi=0$, can be written as  
\begin{align}
{\cal V}_{A}^T\Big|_{\xi \; \textrm{safe}}
=&\,
\int_0^1\dd{\xi}\, \Big[2-(1\!-\!\deltas\epsilon)\xi\Big]\, \mathcal{A}_0(\Delta_1)
\nonumber\\
=&\,
\frac{\Gamma(1\!+\!\epsilon)}{\epsilon_{\rm UV}}
\qty[\frac{\Pt^2\!+\!\overline{Q}^2}{4\pi\mu^2}]^{-\epsilon}
(1\!-\!z)^{\epsilon}\,
\frac{\Gamma(1\!-\!\epsilon)^2}{\Gamma(1\!-\!2\epsilon)}\,
\frac{1}{(1\!-\!2\epsilon)}
\qty[\frac{3}{2}+\frac{\deltas\epsilon}{2}]
\nonumber\\
=&\,
\frac{3}{2}\qty{
\frac{\Gamma(1\!+\!\epsilon)}{\epsilon_{\rm UV}}
\qty(\frac{\overline{Q}^2}{4\pi\mu^2})^{-\epsilon}
-\log\qty(\frac{\Pt^2\!+\!\overline{Q}^2}{\overline{Q}^2})
+\log(1\!-\!z)
}
+3+\frac{\deltas}{2}
+\order{\epsilon}
\, .
\label{VA_reg}
\end{align}

The self-energy contributions are thus identical to those in the longitudinal calculation and independent of the rapidity regularization prescription after taking $\eta\to0$ at fixed $\epsilon$. The separation above will be useful when combining them with the terms proportional to $\mathcal A_0(\Delta_1)$ from the vertex corrections, which we consider next. 

\subsection{Vertex correction diagrams}
\label{sec:vertex_T}

We now consider the vertex correction diagram $1$, in which the gluon is emitted from the antiquark and absorbed by the quark. Following Ref. \cite{Beuf:2016wdz}, its contribution to the LFWF can be written as 
\begin{equation}
{\Psi}^{(1)}_{\gamma^*_T\rightarrow q_0+\bar{q}_1}
=
(2\pi)^{3-2\epsilon}\, \delta^{(3-2\epsilon)}(k_0+k_1-q)\,
\delta_{\alpha_0 \alpha_1}\,
\frac{e e_f\, \mu^{\epsilon}}{\textrm{ED}_{\lo}}\,
\qty(\frac{\as\cf}{2\pi})\,
\qty(\frac{-z}{2})
\int_0^1\dd{\xi}\, (1\!-\!\xi)\; \mathcal{J}_1^T
\, ,
\end{equation}
where $\mathcal J_1^T$ contains the transverse loop integration and the spinor structure. The two coefficients introduced in Eq. \eqref{NLO_qqbar_LFWF_T} are obtained from 
\begin{equation}
\qty(\frac{-z}{2})\int_0^1\dd{\xi}\, (1\!-\!\xi)\; \mathcal{J}_1^T
=
{\cal V}_1^T\; \overline u(0)\, \slashed{\varepsilon}_\lambda(q)\, v(1)
+{\cal N}_1^T\; \frac{(\Pt\vdot\boldsymbol{\varepsilon}_\lambda)}{q^+}\, \overline u(0)\gamma^+ v(1)
\, .
\label{def_V1T_N1T}
\end{equation}
In what follows, we focus on the terms contributing to ${\cal V}_1^T$. The additional Dirac structure which is proportional to ${\cal N}_1^T$ and its cancellation between the two vertex diagrams are discussed in Appendix \ref{app:NT_cancellation}. 

Following the numerator decomposition of Ref. \cite{Beuf:2016wdz}, we separate the contributions ${\rm I-IV}$. In what follows, ${\mathcal J}_1^{T, ({\rm j})}$, with ${\rm j}=\mathrm{I},\ldots,\mathrm{IV}$, denotes only the component of contribution $\mathrm{j}$ proportional to $\overline u(0)\slashed{\varepsilon}_\lambda(q)v(1)$. The terms contributing to ${\cal N}_1^T$ are omitted from the expressions below and are discussed in Appendix \ref{app:NT_cancellation}. The expressions below therefore give only the components entering ${\cal V}_1^T$, rather than the full contributions to $\mathcal{J}_1^T$. After performing the numerator algebra and the transverse tensor reduction, these components read
\begin{align}
\mathcal{J}_1^{T,({\rm I})}
=&\,
-\frac{(1\!-\!z)}{\xi(1\!-\!\xi)z}
\bigg\{
\qty[\frac{2}{\xi}-2(1\!+\!\deltas\epsilon)z]\overline u(0)\slashed{\varepsilon}_\lambda(q)v(1)
\bigg\}
\nonumber\\
&\times
\bigg\{
\qty[1\!+\!\frac{z\xi}{1\!-\!z}]\mathcal{A}_0(\Delta_2)
+\frac{\xi}{(1\!-\!z)}\qty(\frac{\Pt^2\!+\!\overline{Q}^2}{2\Pt^2})
\Big[\mathcal{A}_0(\Delta_1)-\mathcal{A}_0(\Delta_2)
\nonumber\\
&\qquad
-(1\!-\!\xi)\qty(\qty[1\!+\!\frac{z\xi}{1\!-\!z}]\Pt^2+(1\!-\!\xi)\overline{Q}^2)\mathcal{B}_0\Big]
\bigg\}
\, ,
\label{J1T_I}
\\
\mathcal{J}_1^{T,({\rm II})}
=&\,
-\frac{1}{\xi}\,\mathcal{A}_0(\Delta_2)
\bigg\{
\qty[\frac{2(1\!-\!z)}{z\xi}+2(1\!+\!\deltas\epsilon)(1\!-\!z)]\overline u(0)\slashed{\varepsilon}_\lambda(q)v(1)
\bigg\}
\, ,
\label{J1T_II}
\\
\mathcal{J}_1^{T,({\rm III})}
=&\,
-\frac{4}{(1\!-\!\xi)}
\bigg\{
-\frac{(1\!-\!z)(1\!-\!\xi)}{z\xi^2}\mathcal{A}_0(\Delta_2)
+\frac{1}{z\xi}\,\mathcal{I}_+
\bigg\}
\overline u(0)\slashed{\varepsilon}_\lambda(q)v(1)
\, ,
\label{J1T_III}
\\
\mathcal{J}_1^{T,({\rm IV})}
=&\,
2(D_s\!-\!2)\, \mathcal{B}_{22}\;
\overline u(0)\slashed{\varepsilon}_\lambda(q)v(1)
\, ,
\label{J1T_IV}
\end{align}
where we have used $D_s-6=-2(1+\deltas\epsilon)$ and $D_s-2=2(1-\deltas\epsilon)$.
The contribution IV originates from the terms quadratic in the transverse loop momenta. Summing these components and performing the longitudinal integration determines ${\mathcal V}_1^T$ through
\begin{equation}
-\frac{z}{2}\int_0^1\dd\xi (1-\xi)\sum_{\rm j=I}^{\rm IV}{\mathcal J}_1^{T,({\rm j})}={\mathcal V}_1^T\bar u(0)\slashed{\varepsilon}_\lambda (q)v(1) \, . 
\end{equation}
The transverse-momentum-dependent rapidity regulators require modifications to these expressions, which we discuss below. 

Using the expressions above, the contributions to ${\mathcal V}_1^T$ from terms I and II read 
\begin{align}
{\cal V}_1^{T, ({\rm I})}
=&\,
\int_0^1\dd{\xi}\qty[\frac{1}{\xi}-(1\!+\!\deltas\epsilon)z]
\bigg\{
\frac{(1\!-\!z\!+\!z\xi)}{\xi}\mathcal{A}_0(\Delta_2)
+\qty(\frac{\Pt^2\!+\!\overline{Q}^2}{\Pt^2})\mathcal{I}_-
\bigg\}
\, ,
\\
{\cal V}_1^{T,({\rm II})}
=&\,
\int_0^1\dd{\xi}\,\mathcal{A}_0(\Delta_2)
\bigg\{
\frac{(1\!-\!z)(1\!-\!\xi)}{\xi^2}
+(1\!+\!\deltas\epsilon)z(1\!-\!z)\frac{(1\!-\!\xi)}{\xi}
\bigg\}
\, ,
\end{align}
so that 
\begin{equation}
\begin{split}
{\cal V}_1^{T,{(\rm I)}}+{\cal V}_1^{T,{(\rm II)}}
=&\,
\int_0^1\dd{\xi}\,\mathcal{A}_0(\Delta_2)
\qty[\frac{2(1\!-\!z)}{\xi^2}+\frac{(2z\!-\!1)}{\xi}-(1\!+\!\deltas\epsilon)z]
\\
&
+\int_0^1\dd{\xi}\qty[\frac{1}{\xi}-(1\!+\!\deltas\epsilon)z]
\qty(\frac{\Pt^2\!+\!\overline{Q}^2}{\Pt^2})\mathcal{I}_-
\, .
\end{split}
\label{eq:V1T_I+II}
\end{equation}
The contribution III gives 
\begin{equation}
{\cal V}_1^{T,({\rm III})}
=
\int_0^1\dd{\xi}
\qty[
-\frac{2(1\!-\!z)(1\!-\!\xi)}{\xi^2}\mathcal{A}_0(\Delta_2)
+\frac{2}{\xi}\,\mathcal{I}_+
]
\, ,
\end{equation}
Adding contribution III to Eq. \eqref{eq:V1T_I+II} cancels the terms proportional to ${\mathcal A}_0(\Delta_2)/\xi^2$, giving 
\begin{equation}
{\cal V}_1^{T,({\rm I})}+{\cal V}_1^{T,({\rm II})}+{\cal V}_1^{T,({\rm III})}
=
\int_0^1\dd{\xi}
\bigg\{
\qty[\frac{1}{\xi}-(1\!+\!\deltas\epsilon)z]\qty[\mathcal{A}_0(\Delta_2)+\qty(\frac{\Pt^2\!+\!\overline{Q}^2}{\Pt^2})\mathcal{I}_-]
+\frac{2}{\xi}\,\mathcal{I}_+
\bigg\}
\, .
\label{eq:V1T_I+II+III}
\end{equation}
Finally, the contribution IV reads 
\begin{equation}
{\cal V}_1^{T,({\rm IV})}
=
-2(1\!-\!\deltas\epsilon)z\int_0^1\dd{\xi}\,(1\!-\!\xi)\,\mathcal{B}_{22}
\, .
\end{equation}
Writing $\mathcal{B}_{22}=(1-2\epsilon)\mathcal{B}_{22}+2\epsilon\mathcal{B}_{22}$ and using Eq.~\eqref{eq:B22_reduced}, the contribution IV can be written explicitly as 
\begin{equation}
\begin{split}
{\cal V}_1^{T,({\rm IV})}
=
\int_0^1\dd{\xi}
\bigg\{&
-(1\!-\!\deltas\epsilon)z(1\!-\!\xi)\mathcal{A}_0(\Delta_2)
+\frac{(1\!-\!\deltas\epsilon)z\xi}{(1\!-\!z)}\,\mathcal{I}_+
\\
&
-(1\!-\!\deltas\epsilon)z(1\!-\!\xi)\qty(\frac{\Pt^2\!+\!\overline{Q}^2}{\Pt^2})\mathcal{I}_-
-4(1\!-\!\deltas\epsilon)z(1\!-\!\xi)\,\epsilon\,\mathcal{B}_{22}
\bigg\}
\, .
\end{split}
\label{eq:V1T_IV_exp}
\end{equation}
The total loop factor from diagram 1 then can be written as a sum of the four contributions given in Eqs.\eqref{eq:V1T_I+II+III} and \eqref{eq:V1T_IV_exp}, which reads 
\begin{align}
{\cal V}_1^T
= & {\cal V}_1^{T,({\rm I})}+{\cal V}_1^{T,({\rm II})}+{\cal V}_1^{T,({\rm III})}+{\cal V}_1^{T,({\rm IV})} \nonumber
\\
 = &
\int_0^1\dd{\xi}
\bigg\{
\frac{1}{\xi}\qty[\mathcal{A}_0(\Delta_2)+\qty(\frac{\Pt^2\!+\!\overline{Q}^2}{\Pt^2})\mathcal{I}_-+2\mathcal{I}_+]
+\frac{(1\!-\!\deltas\epsilon)z\xi}{(1\!-\!z)}\,\mathcal{I}_+ \nonumber
\\
& \qquad 
-z\Big(2\!-\!\xi\!+\!\deltas\epsilon\xi\Big)\qty[\mathcal{A}_0(\Delta_2)+\qty(\frac{\Pt^2\!+\!\overline{Q}^2}{\Pt^2})\mathcal{I}_-]
-4(1\!-\!\deltas\epsilon)z(1\!-\!\xi)\,\epsilon\,\mathcal{B}_{22}
\bigg\}
\, .
\label{V1T_total}
\end{align}
In the total loop factor from diagram~1, we separate the terms with an explicit $1/\xi$ factor, which are potentially divergent at $\xi\to 0$ limit, from the remainder, which is regular in this limit. Using the definitions of $\mathcal {I}_{\pm}$ given in Eq. \eqref{I_pm_def}, the total loop factor from diagram~1 can be organized as 
\begin{equation}
{\cal V}_1^T
=
{\cal V}_1^T\bigg|_{\textrm{reg.}}
+{\cal V}_1^T\bigg|_{\mathcal{A}_0(\Delta_1)\textrm{; div.}}
+{\cal V}_1^T\bigg|_{\mathcal{A}_0(\Delta_2)\textrm{; div.}}
+{\cal V}_1^T\bigg|_{\mathcal{B}_0\textrm{; div.}}
\, ,
\label{V1T_split}
\end{equation}
with
\begin{align}
{\cal V}_1^T\bigg|_{\textrm{reg.}}
=&\,
\int_0^1\dd{\xi}
\bigg\{
-z\Big(2\!-\!\xi\!+\!\deltas\epsilon\xi\Big)\qty[\mathcal{A}_0(\Delta_2)+\qty(\frac{\Pt^2\!+\!\overline{Q}^2}{\Pt^2})\mathcal{I}_-]
+\frac{(1\!-\!\deltas\epsilon)z\xi}{(1\!-\!z)}\,\mathcal{I}_+
\nonumber\\
&\qquad\qquad
-4(1\!-\!\deltas\epsilon)z(1\!-\!\xi)\,\epsilon\,\mathcal{B}_{22}
\bigg\}
\, ,
\label{V1T_reg_def}
\\
{\cal V}_1^T\bigg|_{\mathcal{A}_0(\Delta_1)\textrm{; div.}}
=&\,
\qty[\frac{\Pt^2\!+\!\overline{Q}^2}{2\Pt^2}+1]
\int_0^1\frac{\dd{\xi}}{\xi}\,\mathcal{A}_0(\Delta_1)
\, ,
\label{V1T_A0D1_def}
\\
{\cal V}_1^T\bigg|_{\mathcal{A}_0(\Delta_2)\textrm{; div.}}
=&\,
-\qty(\frac{\Pt^2\!+\!\overline{Q}^2}{2\Pt^2})
\int_0^1\frac{\dd{\xi}}{\xi}\,\mathcal{A}_0(\Delta_2)
\, ,
\label{V1T_A0D2_def}
\\
{\cal V}_1^T\bigg|_{\mathcal{B}_0\textrm{; div.}}
=&\,
\qty(\frac{\Pt^2\!-\!\overline{Q}^2}{2\Pt^2})
\int_0^1\frac{\dd{\xi}}{\xi}\,(1\!-\!\xi)
\qty[\qty(1\!+\!\frac{z\xi}{1\!-\!z})\Pt^2+(1\!-\!\xi)\overline{Q}^2]\mathcal{B}_0
\, .
\label{V1T_B0_def}
\end{align}
Here, the label reg. refers to convergence of the $\xi$ integration and does not exclude UV poles. The regular contribution and the term proportional to ${\mathcal A}_0(\Delta_1)/\xi$ can be evaluated using dimensional regularization, with rapidity regulator removed at fixed $\epsilon$. The terms involving $\mathcal A_0(\Delta_2)/\xi$ and $\mathcal B_0/\xi$ require rapidity regulator. We evaluate these contributions separately below. Note that the integral in Eq. \eqref{V1T_B0_def} is exactly the one appearing in the longitudinal case \cite{Altinoluk:2025tms}, so that 
\begin{equation}
{\cal V}_1^T\bigg|_{\mathcal{B}_0\textrm{; div.}}
=
\qty(\frac{\Pt^2\!-\!\overline{Q}^2}{2\Pt^2})\;
{\cal V}_1^L\bigg|_{\mathcal{B}_0\textrm{; div.}}
\, ,
\label{V1T_B0_vs_L}
\end{equation}
for any choice of rapidity regulator. Similarly by comparison with Eq.~\eqref{VA_A0Delta1_div},
\begin{align}
{\cal V}_1^T\bigg|_{\mathcal{A}_0(\Delta_1)\textrm{; div.}}
=&\,
-\frac{1}{2}\qty[\frac{\Pt^2\!+\!\overline{Q}^2}{2\Pt^2}+1]\,
{\cal V}_A^T\bigg|_{\mathcal{A}_0(\Delta_1)\textrm{; div.}}
\nonumber\\
=&\,
-\qty[\frac{\Pt^2\!+\!\overline{Q}^2}{2\Pt^2}+1]
\frac{\Gamma(1\!+\!\epsilon)}{\epsilon^2}
\qty[\frac{\Pt^2\!+\!\overline{Q}^2}{4\pi\mu^2}]^{-\epsilon}
(1\!-\!z)^{\epsilon}\,
\frac{\Gamma(1\!-\!\epsilon)^2}{\Gamma(1\!-\!2\epsilon)}
\, .
\label{V1T_A0D1}
\end{align}
We first evaluate the regular contribution defined in Eq. \eqref{V1T_reg_def}. For this purpose, we write 
\begin{equation}
\mathcal A_0(\Delta_2)=
\frac{\Gamma(1\!+\!\epsilon)}{\epsilon}\qty(\frac{\overline{Q}^2}{4\pi\mu^2})^{-\epsilon}
(1\!-\!\xi)^{-\epsilon}\qty(1\!+\!\frac{z\xi}{1\!-\!z})^{-\epsilon}
\end{equation}
and we use the expansions 
\begin{align}
\mathcal{I}_+ &= -\log(\xi)+\log\qty(1\!+\!\frac{z\xi}{1\!-\!z})+\log(1\!-\!z)+\order{\epsilon}
\, ,
\\
\mathcal{I}_- &= -\log\qty(\frac{\Pt^2\!+\!\overline{Q}^2}{\overline{Q}^2})+\order{\epsilon}
\, ,
\\
2\epsilon\,\mathcal{B}_{22} &= 1+\order{\epsilon}
\, ,
\end{align}
The last relation follows from $\mathcal{B}_{22}=\frac{1}{2}\mathcal{A}_0(\Delta_2)+\order{\epsilon^0}$. Thus, the term proportional to $\epsilon\mathcal B_{22}$ in Eq. \eqref{V1T_reg_def} gives a finite contribution through the UV pole of $\mathcal B_{22}$. 

Performing the $\xi$ integration gives 
\begin{equation}
\begin{split}
{\cal V}_1^T\bigg|_{\textrm{reg.}}
=&\,
-\frac{3z}{2}\qty{
\frac{\Gamma(1\!+\!\epsilon)}{\epsilon}\qty(\frac{\overline{Q}^2}{4\pi\mu^2})^{-\epsilon}
-\qty(\frac{\Pt^2\!+\!\overline{Q}^2}{\Pt^2})\log\qty(\frac{\Pt^2\!+\!\overline{Q}^2}{\overline{Q}^2})
}
\\
&
-\frac{3}{2}\log(1\!-\!z)
-4z+\frac{z}{2}(1\!-\!\deltas)
+\order{\epsilon}
\, .
\end{split}
\label{V1T_reg}
\end{equation}
Combining this result with the regular self-energy contribution in Eq. \eqref{VA_reg}, and adding the antiquark contributions obtained by $z\leftrightarrow 1-z$, we find 
\begin{equation}
{\cal V}^T\bigg|_{\textrm{reg.}}
=
\frac{3}{2}\,\frac{S_\epsilon}{\epsilon}\qty(\frac{\overline{Q}^2}{\mu^2})^{-\epsilon}
-\frac{3}{2}\qty(\frac{\Pt^2\!-\!\overline{Q}^2}{\Pt^2})\log\qty(\frac{\Pt^2\!+\!\overline{Q}^2}{\overline{Q}^2})
+\frac{5}{2}+\frac{\deltas}{2}
+\order{\epsilon}
\, ,
\label{VT_reg}
\end{equation}
where $S_\epsilon\equiv(4\pi e^{-\gamma_E})^{\epsilon}$, with $\gamma_E$ the Euler-Mascheroni constant. 

We next combine the terms proportional to $\mathcal A_0(\Delta_1)/\xi$ from the self-energy and vertex corrections. Adding Eqs. \eqref{VA_A0Delta1_div} and \eqref{V1T_A0D1}, together with their antiquark counterparts obtained by $z\to1-z$, gives
\begin{equation}
\begin{split}
{\cal V}^T\bigg|_{\mathcal{A}_0(\Delta_1)\textrm{; div.}}
=&\,
\qty(\frac{\Pt^2\!-\!\overline{Q}^2}{2\Pt^2})
\frac{\Gamma(1\!+\!\epsilon)}{\epsilon^2}
\qty[\frac{\Pt^2\!+\!\overline{Q}^2}{4\pi\mu^2}]^{-\epsilon}
\frac{\Gamma(1\!-\!\epsilon)^2}{\Gamma(1\!-\!2\epsilon)}
\Big[(1\!-\!z)^{\epsilon}+z^{\epsilon}\Big]
\\
=&\,
\qty(\frac{\Pt^2\!-\!\overline{Q}^2}{\Pt^2})
\Bigg\{
S_\epsilon\qty(\frac{\overline{Q}^2}{\mu^2})^{-\epsilon}
\qty[\frac{1}{\epsilon^2}
-\frac{1}{\epsilon}\log\qty(\frac{\Pt^2\!+\!\overline{Q}^2}{\overline{Q}^2})
+\frac{1}{2\epsilon}\log\big(z(1\!-\!z)\big)]
\\
&\,
+\frac{1}{2}\qty[\log\qty(\frac{\Pt^2\!+\!\overline{Q}^2}{\overline{Q}^2})]^2
-\frac{1}{2}\log\big(z(1\!-\!z)\big)\log\qty(\frac{\Pt^2\!+\!\overline{Q}^2}{\overline{Q}^2})
\\
&\,
+\frac{1}{4}\big[\log z\big]^2
+\frac{1}{4}\big[\log(1\!-\!z)\big]^2
-\frac{\pi^2}{12}
+\order{\epsilon}
\Bigg\}
\, ,
\end{split}
\label{VT_A0D1}
\end{equation}
where we have used 
\begin{equation}
\frac{\Gamma(1+\epsilon)\Gamma(1-\epsilon)^2}{\Gamma(1-2\epsilon)}
=
e^{-\gamma_E\epsilon}\qty[1-\frac{\pi^2}{12}\epsilon^2+\order{\epsilon^3}]\, .
\end{equation}
Together with the regular contribution in Eq. \eqref{VT_reg}, this gives the part of the loop factor for which the rapidity regulator can be removed at fixed $\epsilon$,
\begin{equation}
\begin{split}
{\cal V}^{T}\bigg|_{\textrm{rap. safe}}
=&\,
\qty(\frac{\Pt^2\!-\!\overline{Q}^2}{2\Pt^2})
\Bigg\{
2\,  \frac{S_{\epsilon} }{\epsilon^2}\, \left[\frac{\Pt^2\!+\!\overline{Q}^2}{\mu^2}\right]^{-\epsilon}\,
+\log\left(z(1\!-\!z)\right)\frac{S_{\epsilon} }{\epsilon} \left[\frac{\Pt^2\!+\!\overline{Q}^2}{\mu^2}\right]^{-\epsilon}\,
\\
&\qquad\qquad\quad
+\frac{1}{2}\Big[\log(1\!-\!z)\Big]^{2}+\frac{1}{2} \Big[\log(z)\Big]^{2}
-\frac{\pi^2}{6}
\Bigg\}
\\
&
-\frac{3}{2}\,\left[-\frac{S_{\epsilon} }{\epsilon} \left[\frac{\overline{Q}^2}{\mu^2}\right]^{-\epsilon}\,
+\qty(\frac{\Pt^2\!-\!\overline{Q}^2}{\Pt^2}) \log\left(\frac{\Pt^2\!+\!\overline{Q}^2}{\overline{Q}^2}\right)
\right]
+\frac{(5\!+\!\deltas)}{2}
+\order{\epsilon}
\, .
\end{split}
\label{VT_rap_safe_terms}
\end{equation}
The corresponding rapidity-safe contribution in longitudinal calculation \cite{Altinoluk:2025tms} is recovered by replacing $(\Pt^2-\overline Q^2)/\Pt^2$ with $2$. 

We next consider the terms proportional to $\mathcal A_0(\Delta_2)$. Since $\Delta_2$ approaches the finite value of $\overline{Q}^2$ as $\xi\to 0$, the corresponding integral in Eq. \eqref{V1T_A0D2_def} contains a rapidity divergence. This differs from the longitudinal case, where the rapidity divergences associated with $\mathcal A_0(\Delta_2)$ cancel between diagram $1$ and the instantaneous diagram $3a$ \cite{Altinoluk:2025tms}. For the transverse photon, the divergence does not cancel. Following Eq. \eqref{split_etapole_plusdistr}, we separate the contribution into a regulator-independent plus-distribution term and a regulator-dependent rapidity pole term.  

The plus-distribution contribution is finite in rapidity and can be evaluated directly in dimensional regularization. One obtains 
\begin{equation}
\begin{split}
{\cal V}_1^T\bigg|_{\mathcal{A}_0(\Delta_2)\textrm{;+ distr.}}
=&\,
-\qty(\frac{\Pt^2\!+\!\overline{Q}^2}{2\Pt^2})
\int_0^1\frac{\dd{\xi}}{\xi}\Big[\mathcal{A}_0(\Delta_2)-\mathcal{A}_0(\overline{Q}^2)\Big]
\\
=&\,
-\qty(\frac{\Pt^2\!+\!\overline{Q}^2}{2\Pt^2})
\frac{\Gamma(1\!+\!\epsilon)}{\epsilon}\qty(\frac{\overline{Q}^2}{4\pi\mu^2})^{-\epsilon}
\int_0^1\frac{\dd{\xi}}{\xi}\qty[(1\!-\!\xi)^{-\epsilon}\qty(1\!+\!\frac{z\xi}{1\!-\!z})^{-\epsilon}-1]
\\
=&\,
-\qty(\frac{\Pt^2\!+\!\overline{Q}^2}{2\Pt^2})
\qty{\frac{\pi^2}{6}+\textrm{Li}_2\qty(-\frac{z}{1\!-\!z})}
+\order{\epsilon}
\, .
\end{split}
\label{V1T_A0D2_plus}
\end{equation}

We can now continue with the evaluation of the rapidity-pole contribution using different regularization prescriptions. For the $\eta^+$ regulator, the factor $(k_2^+/\nu_B^+)^\eta=(\xi zq^+/\nu_B^+)^\eta$ is independent of the transverse loop momentum. The corresponding contribution reads 
\begin{equation}
\begin{split}
{\cal V}_1^T\bigg|^{\eta+}_{\mathcal{A}_0(\Delta_2)\textrm{;}\eta\textrm{ pole}}
=&\,
-\qty(\frac{\Pt^2\!+\!\overline{Q}^2}{2\Pt^2})
\qty[\frac{zq^+}{\nu_B^+}]^{\eta}
\mathcal{A}_0(\overline{Q}^2)
\int_0^1\dd{\xi}\,\xi^{\eta-1}
\\
=&\,
-\qty(\frac{\Pt^2\!+\!\overline{Q}^2}{2\Pt^2})
\qty[\frac{1}{\eta}+\log\qty(\frac{zq^+}{\nu_B^+})]
\frac{\Gamma(1\!+\!\epsilon)}{\epsilon}\qty(\frac{\overline{Q}^2}{4\pi\mu^2})^{-\epsilon}
+\order{\eta f(\epsilon)}
\, .
\end{split}
\label{V1T_A0D2_eta_plus}
\end{equation}

For the $\eta^-$ regulator, the situation is more involved because the regulator factor in Eq.~\eqref{def_etaminus_reg} depends on the transverse loop momentum and must therefore be included inside the transverse integral. As in Ref.~\cite{Altinoluk:2025tms}, in the limit $k_2^+\to 0$ this factor can be approximated by $[2\xi z q^+\nu_B^-/\Kt^2]^\eta$ where $\Kt$ denotes the transverse momentum of the gluon relative to its parent quark. A subtlety arises at this point. In diagram~$1$, the tadpole integrals contributing to Eq.~\eqref{V1T_A0D2_def} arise in the form
\begin{equation}
\mathcal{A}_0(\Lt,\Delta_2)
\equiv
4\pi\, \mu^{2\epsilon}
\int \frac{\dd[2-2\epsilon]{\Kt}}{(2\pi)^{2-2\epsilon}}\,
\frac{1}{\big[(\Kt\!+\!\Lt)^2+\Delta_2\big]}
\, ,
\label{A0_L_def}
\end{equation}
which can be identified with $\mathcal{A}_0(\Delta_2)$ by a shift of the loop momentum $\Kt$. Once the factor $[\Kt^2]^{-\eta}$ from the $\eta^-$ regulator is included, the shift of the loop momentum no longer leaves the integral in the same form. Consequently, the dependence on $\Lt$ must be kept, and one has to consider instead 
\begin{equation}
\mathcal{A}_0^{\eta}(\Lt,\Delta)
\equiv
4\pi\, \mu^{2\epsilon}
\int \frac{\dd[2-2\epsilon]{\Kt}}{(2\pi)^{2-2\epsilon}}\,
\frac{1}{\big[(\Kt\!+\!\Lt)^2+\Delta\big]\qty[\Kt^2]^{\eta}}
=
\mathcal{A}_0^{\eta}(\Delta)
+\delta\mathcal{A}_0^{\eta}
\, ,
\label{A0_eta_L}
\end{equation}
with the unshifted integral (see Appendix~\ref{app:integrals})
\begin{equation}
\mathcal{A}_0^{\eta}(\Delta)
\equiv
4\pi\, \mu^{2\epsilon}
\int \frac{\dd[2-2\epsilon]{\Kt}}{(2\pi)^{2-2\epsilon}}\,
\frac{1}{\left[\Kt^2+\Delta\right]\qty[\Kt^2]^{\eta}}
=
\frac{\Gamma(\epsilon\!+\!\eta)\,\Gamma(1\!-\!\epsilon\!-\!\eta)}{\Gamma(1\!-\!\epsilon)}\;
\Delta^{-\eta}\qty[\frac{\Delta}{4\pi\mu^2}]^{-\epsilon}
\, ,
\label{A0_eta}
\end{equation}
and the difference
\begin{equation}
\delta\mathcal{A}_0^{\eta}
=
4\pi\, \mu^{2\epsilon}
\int \frac{\dd[2-2\epsilon]{\Kt}}{(2\pi)^{2-2\epsilon}}\,
\frac{1}{\qty[\Kt^2]^{\eta}}
\qty[\frac{1}{(\Kt\!+\!\Lt)^2+\Delta}-\frac{1}{\Kt^2+\Delta}]
=
\eta\,\qty[\textrm{Li}_2\qty(-\frac{\Lt^2}{\Delta})+\order{\eta}+\order{\epsilon}]
\, ,
\label{Delta_A0_eta}
\end{equation}
which vanishes for $\eta\to 0$ but contributes a finite term when multiplying a rapidity pole. Note that this issue does not arise with the $\eta^+$ regulator, which does not depend on $\Kt$, nor in the longitudinal case, for which the $\mathcal{A}_0(\Delta_2)$ terms are rapidity safe~\cite{Altinoluk:2025tms}. Using Eq.~\eqref{A0_eta_L}, the $\eta$-pole contribution becomes
\begin{equation}
\begin{split}
{\cal V}_1^T\bigg|^{\eta-}_{\mathcal{A}_0(\Delta_2)\textrm{;}\eta\textrm{ pole}}
=&\,
-\qty(\frac{\Pt^2\!+\!\overline{Q}^2}{2\Pt^2})
\int_0^1\frac{\dd{\xi}}{\xi}\,
\qty[2\xi zq^+\nu_B^-]^{\eta}\,
\mathcal{A}_0^{\eta}(\Pt,\overline{Q}^2)
\\
=&\,
-\qty(\frac{\Pt^2\!+\!\overline{Q}^2}{2\Pt^2})
\frac{\Gamma(1\!+\!\epsilon)}{\epsilon}\qty(\frac{\overline{Q}^2}{4\pi\mu^2})^{-\epsilon}
\Bigg\{
\frac{1}{\eta}+\log\qty(\frac{2zq^+\nu_B^-}{\overline{Q}^2})
\\
&\qquad\qquad\qquad\qquad\qquad\qquad
-\frac{1}{\epsilon}
+\Psi(1\!+\!\epsilon)-\Psi(1\!-\!\epsilon)
\Bigg\}
\\
&
-\qty(\frac{\Pt^2\!+\!\overline{Q}^2}{2\Pt^2})\,
\textrm{Li}_2\qty(-\frac{\Pt^2}{\overline{Q}^2})
+\order{\epsilon}
+\order{\eta f(\epsilon)}
\, ,
\end{split}
\label{V1T_A0D2_eta_minus}
\end{equation}
Here, we have used $\Psi(\epsilon)=\Psi(1+\epsilon)-1/\epsilon.$ In the term involving $\delta\mathcal{A}_0^\eta$, we have set $\xi=0$ wherever possible, so that $\Lt=-\Pt$ and $\Delta_2=\overline{Q}^2$. This is justified because $\delta\mathcal{A}_0^\eta$ is already of order $\eta$, and the $\xi$-dependent corrections do not contribute in the limit $\eta\to0$.  

We finally consider the terms proportional to $\mathcal{B}_0$. Using the relation  \eqref{V1T_B0_vs_L}, these contributions can be obtained directly from the longitudinal calculation of Ref. \cite{Altinoluk:2025tms}. The plus-distribution contribution, which is independent of rapidity regularization scheme, reads 
\begin{equation}
\begin{split}
{\cal V}_1^T\bigg|_{\mathcal{B}_0\textrm{;+ distr.}}
=&\,
\qty(\frac{\Pt^2\!-\!\overline{Q}^2}{2\Pt^2})
\Bigg\{
-\log(1\!-\!z)\,\frac{S_\epsilon}{\epsilon}\qty(\frac{\overline{Q}^2}{\mu^2})^{-\epsilon}
+\log(1\!-\!z)\log\qty(\frac{\Pt^2\!+\!\overline{Q}^2}{\overline{Q}^2})
\\
&
-\frac{1}{2}\Big[\log(1\!-\!z)\Big]^2
-\textrm{Li}_2\qty(-\frac{z}{1\!-\!z})
+\textrm{Li}_2\qty(\frac{\Pt^2}{\Pt^2\!+\!\overline{Q}^2})
\Bigg\}
+\order{\epsilon}
\, .
\end{split}
\label{V1T_B0_plus}
\end{equation}
For the $\eta^+$ regulator, the rapidity-pole contribution is 
\begin{equation}
\begin{split}
{\cal V}_1^T\bigg|^{\eta+}_{\mathcal{B}_0\textrm{;}\eta\textrm{ pole}}
=&\,
\qty(\frac{\Pt^2\!-\!\overline{Q}^2}{2\Pt^2})
\Bigg\{
\qty[\frac{1}{\eta}+\log\qty(\frac{zq^+}{\nu_B^+})]
\qty[\frac{4\pi \mu^2}{\Pt^2 + \overline Q^2}]^\epsilon
\qty[\frac{\Pt^2}{\Pt^2 + \overline Q^2}]^{\epsilon}
\\
&\times
\Gamma(1+\epsilon)\,
\text{B}\qty(\frac{\Pt^2}{\Pt^2 + \overline Q^2};-\epsilon,-\epsilon)
\\
&
-\frac{S_\epsilon}{\epsilon^2}\qty(\frac{\Pt^2\!+\!\overline{Q}^2}{\mu^2})^{-\epsilon}
-\textrm{Li}_2\qty(\frac{\Pt^2}{\Pt^2\!+\!\overline{Q}^2})
-\frac{\pi^2}{12}
\Bigg\}
+\order{\epsilon}+\order{\eta f(\epsilon)}
\, .
\end{split}
\label{V1T_B0_eta_plus}
\end{equation}
For the $\eta^-$ regulator, one obtains 
\begin{equation}
\begin{split}
{\cal V}_1^T\bigg|^{\eta-}_{\mathcal{B}_0\textrm{;}\eta\textrm{ pole}}
=&\,
\qty(\frac{\Pt^2\!-\!\overline{Q}^2}{2\Pt^2})
\Bigg\{
\qty[\frac{1}{\eta}+\log\qty(\frac{2zq^+\nu_B^-}{\Pt^2\!+\!\overline{Q}^2})]
\qty[\frac{4\pi \mu^2}{\Pt^2 + \overline Q^2}]^\epsilon
\qty[\frac{\Pt^2}{\Pt^2 + \overline Q^2}]^{\epsilon}
\\
&\times
\Gamma(1+\epsilon)\,
\text{B}\qty(\frac{\Pt^2}{\Pt^2 + \overline Q^2};-\epsilon,-\epsilon)
-\frac{\pi^2}{3}
\Bigg\}
\\
&
+\order{\epsilon}+\order{\eta f(\epsilon)}
\, ,
\end{split}
\label{V1T_B0_eta_minus}
\end{equation}
Here, $\text{B}(x;a,b)$ denotes the incomplete beta function, whose expansion in $\epsilon$ is given by \cite{Altinoluk:2025tms}
\begin{equation}
   x^\epsilon\, \text{B}\qty(x;-\epsilon,-\epsilon)
=
    -\frac{1}{\epsilon}
    - \log(1-x)
    + \order{\epsilon}
    \, .
\label{eq:inc_beta}
\end{equation}
However, the incomplete Beta function must be kept unexpanded in the coefficient of the rapidity pole $1/\eta$. 

\subsection{Complete one-loop correction in momentum space}
\label{subsec:full_one_loop_qbarq_in_p_space}

We now combine the contributions from the self-energy and vertex correction diagrams to obtain the complete one-loop correction in momentum space. We first consider the contributions that are independent of the rapidity regularization scheme, namely the rapidity-safe and plus-distribution terms. 

Adding Eqs. \eqref{V1T_A0D2_plus} and \eqref{V1T_B0_plus}, together with their counterparts from diagram $2$, and using the dilogarithm identity, which reads 
\begin{equation}
\textrm{Li}_2(-X)+\textrm{Li}_2\qty(-\frac{1}{X})=-\frac{1}{2}\Big[\log X\Big]^2-\frac{\pi^2}{6},
\end{equation}
we obtain 
\begin{equation}
\begin{split}
{\cal V}^T\bigg|_{\textrm{+ distr.}}
=&\,
\qty(\frac{\Pt^2\!-\!\overline{Q}^2}{2\Pt^2})
\Bigg\{
\log\big(z(1\!-\!z)\big)
\qty[-\frac{S_\epsilon}{\epsilon}\qty(\frac{\overline{Q}^2}{\mu^2})^{-\epsilon}
+\log\qty(\frac{\Pt^2\!+\!\overline{Q}^2}{\overline{Q}^2})]
+2\,\textrm{Li}_2\qty(\frac{\Pt^2}{\Pt^2\!+\!\overline{Q}^2})
\\
&
-\frac{1}{2}\Big[\log(1\!-\!z)\Big]^2
-\frac{1}{2}\Big[\log z\Big]^2
\Bigg\}
+\frac{1}{2}\qty[\log\qty(\frac{z}{1\!-\!z})]^2
-\frac{\pi^2}{6}\,\frac{\overline{Q}^2}{\Pt^2}
+\order{\epsilon}
\, .
\end{split}
\label{VT_plus_distr}
\end{equation}
Combining the rapidity-safe contributions in Eq. \eqref{VT_rap_safe_terms} with the plus-distribution terms in Eq. \eqref{VT_plus_distr}, the single poles proportional to $\log\big[z(1-z)\big]$ cancel, together with the corresponding finite logarithmic terms. We thus obtain the regulator-independent part of the loop factor, 
\begin{equation}
\begin{split}
{\cal V}^T\bigg|_{\textrm{rap. safe}}
+{\cal V}^T\bigg|_{\textrm{+ distr.}}
=&\,
\qty(\frac{\Pt^2\!-\!\overline{Q}^2}{\Pt^2})
\qty{
\frac{S_\epsilon}{\epsilon^2}\qty(\frac{\Pt^2\!+\!\overline{Q}^2}{\mu^2})^{-\epsilon}
+\textrm{Li}_2\qty(\frac{\Pt^2}{\Pt^2\!+\!\overline{Q}^2})
}
\\
&
-\qty(\frac{\Pt^2\!+\!\overline{Q}^2}{\Pt^2})\frac{\pi^2}{12}
+\frac{1}{2}\qty[\log\qty(\frac{z}{1\!-\!z})]^2
\\
&
+\frac{3}{2}\,\frac{S_\epsilon}{\epsilon}\qty(\frac{\overline{Q}^2}{\mu^2})^{-\epsilon}
-\frac{3}{2}\qty(\frac{\Pt^2\!-\!\overline{Q}^2}{\Pt^2})\log\qty(\frac{\Pt^2\!+\!\overline{Q}^2}{\overline{Q}^2})
+\frac{(5\!+\!\deltas)}{2}
+\order{\epsilon}
\, .
\end{split}
\label{VT_reg_indep}
\end{equation}

We next consider the rapidity-pole contributions. For the $\eta^+$ regulator, adding Eqs. \eqref{V1T_A0D2_eta_plus} and \eqref{V1T_B0_eta_plus} together with their counterparts from diagram $2$, gives 
\begin{equation}
\begin{split}
{\cal V}^T\bigg|^{\eta+}_{\eta\textrm{ pole}}
=&\,
-\qty(\frac{\Pt^2\!+\!\overline{Q}^2}{\Pt^2})
\qty[\frac{1}{\eta}+\log\qty(\frac{\sqrt{z(1\!-\!z)}\,q^+}{\nu_B^+})]
\frac{\Gamma(1\!+\!\epsilon)}{\epsilon}\qty(\frac{\overline{Q}^2}{4\pi\mu^2})^{-\epsilon}
\\
&
+\qty(\frac{\Pt^2\!-\!\overline{Q}^2}{\Pt^2})
\Bigg\{
\qty[\frac{1}{\eta}+\log\qty(\frac{\sqrt{z(1\!-\!z)}\,q^+}{\nu_B^+})]
\qty[\frac{4\pi \mu^2}{\Pt^2 + \overline Q^2}]^\epsilon
\qty[\frac{\Pt^2}{\Pt^2 + \overline Q^2}]^{\epsilon}
\\
&\times
\Gamma(1+\epsilon)\,
\text{B}\qty(\frac{\Pt^2}{\Pt^2 + \overline Q^2};-\epsilon,-\epsilon)
\\
&
-\frac{S_\epsilon}{\epsilon^2}\qty(\frac{\Pt^2\!+\!\overline{Q}^2}{\mu^2})^{-\epsilon}
-\textrm{Li}_2\qty(\frac{\Pt^2}{\Pt^2\!+\!\overline{Q}^2})
-\frac{\pi^2}{12}
\Bigg\}
+\order{\epsilon}+\order{\eta f(\epsilon)}
\, .
\end{split}
\label{VT_eta_pole_plus}
\end{equation}
Combining Eq. \eqref{VT_eta_pole_plus} with the regulator-independent contribution in Eq. \eqref{VT_reg_indep}, the explicit double poles in $\epsilon$ and the dilogarithmic terms cancel. We thus obtain the complete one-loop correction in momentum space for the $\eta^+$ regulator, 
\begin{equation}
\begin{split}
{\cal V}^{T}\bigg|^{\eta+}
=&\,
\qty(\frac{\Pt^2\!-\!\overline{Q}^2}{\Pt^2})
\qty[\frac{1}{\eta}+\log\qty(\frac{\sqrt{z(1\!-\!z)}\,q^+}{\nu_B^+})]
\qty[\frac{4\pi \mu^2}{\Pt^2 + \overline Q^2}]^\epsilon
\qty[\frac{\Pt^2}{\Pt^2 + \overline Q^2}]^{\epsilon}
\\
&\times
\Gamma(1+\epsilon)\,
\text{B}\qty(\frac{\Pt^2}{\Pt^2 + \overline Q^2};-\epsilon,-\epsilon)
\\
&
-\qty(\frac{\Pt^2\!+\!\overline{Q}^2}{\Pt^2})
\qty[\frac{1}{\eta}+\log\qty(\frac{\sqrt{z(1\!-\!z)}\,q^+}{\nu_B^+})]
\frac{\Gamma(1\!+\!\epsilon)}{\epsilon}\qty(\frac{\overline{Q}^2}{4\pi\mu^2})^{-\epsilon}
\\
&
+\frac{3}{2}\qty[\frac{S_\epsilon}{\epsilon}\qty(\frac{\overline{Q}^2}{\mu^2})^{-\epsilon}
-\qty(\frac{\Pt^2\!-\!\overline{Q}^2}{\Pt^2})\log\qty(\frac{\Pt^2\!+\!\overline{Q}^2}{\overline{Q}^2})]
+\frac{1}{2}\qty[\log\qty(\frac{z}{1\!-\!z})]^2
-\frac{\pi^2}{6}
+\frac{(5\!+\!\deltas)}{2}
\\
&
+\order{\epsilon}+\order{\eta f(\epsilon)}
\, .
\end{split}
\label{VT_eta_plus_mom}
\end{equation}
As a consistency check, we compare this result with the calculation performed in Ref.~\cite{Beuf:2016wdz} using a $k^+$ cutoff regulator. For this purpose, we expand the coefficient of the rapidity divergence using Eq. \eqref{eq:inc_beta}, rather than keeping its full $\epsilon$ dependence as required by our regularization prescription. This gives 
\begin{align}
{\cal V}^{T}\bigg|^{\eta+}
\simeq&\,
2\qty[\frac{1}{\eta}+\log\qty(\frac{\sqrt{z(1\!-\!z)}\,q^+}{\nu_B^+})]
\Bigg\{
-\frac{\Gamma(1\!+\!\epsilon)}{\epsilon}\qty(\frac{\overline{Q}^2}{4\pi\mu^2})^{-\epsilon}
\nonumber\\
&
+\qty(\frac{\Pt^2\!-\!\overline{Q}^2}{\Pt^2})\log\qty(\frac{\Pt^2\!+\!\overline{Q}^2}{\overline{Q}^2})
+\order{\epsilon}
\Bigg\}
+\cdots
\, .
\end{align}
This agrees with the result obtained using the $k^+$ cutoff regulator in Ref. \cite{Beuf:2016wdz}, upon identifying $\frac{1}{\eta}+\log\big(q^+/\nu_B^+\big)$ with $\log\big(q^+/k_{\rm min}^+\big)$ as in the longitudinal case \cite{Altinoluk:2025tms}. 

Let us now consider the $\eta^-$ regulator. Combining Eqs. \eqref{V1T_A0D2_eta_minus} and~\eqref{V1T_B0_eta_minus}, together with their counterparts from diagram $2$, and using the dilogarithm identity 
\begin{equation}
\textrm{Li}_2\qty(-\frac{\Pt^2}{\overline{Q}^2})
=
-\textrm{Li}_2\qty(\frac{\Pt^2}{\Pt^2\!+\!\overline{Q}^2})
-\frac{1}{2}\qty[\log\qty(\frac{\Pt^2\!+\!\overline{Q}^2}{\overline{Q}^2})]^2
\, ,
\label{dilog_identity_2}
\end{equation}
we obtain the rapidity-pole contribution 
\begin{equation}
\begin{split}
{\cal V}^T\bigg|^{\eta-}_{\eta\textrm{ pole}}
=&\,
\qty(\frac{\Pt^2\!-\!\overline{Q}^2}{\Pt^2})
\Bigg\{
\qty[\frac{1}{\eta}+\log\qty(\frac{2\sqrt{z(1\!-\!z)}\,q^+\nu_B^-}{\Pt^2\!+\!\overline{Q}^2})]
\qty[\frac{4\pi \mu^2}{\Pt^2 + \overline Q^2}]^\epsilon
\qty[\frac{\Pt^2}{\Pt^2 + \overline Q^2}]^{\epsilon}
\\
&\times
\Gamma(1+\epsilon)\,
\text{B}\qty(\frac{\Pt^2}{\Pt^2 + \overline Q^2};-\epsilon,-\epsilon)
-\frac{\pi^2}{3}
\Bigg\}
\\
&
-\qty(\frac{\Pt^2\!+\!\overline{Q}^2}{\Pt^2})
\frac{\Gamma(1\!+\!\epsilon)}{\epsilon}\qty(\frac{\overline{Q}^2}{4\pi\mu^2})^{-\epsilon}
\qty[\frac{1}{\eta}+\log\qty(\frac{2\sqrt{z(1\!-\!z)}\,q^+\nu_B^-}{\overline{Q}^2})-\frac{1}{\epsilon}]
\\
&
-\qty(\frac{\Pt^2\!+\!\overline{Q}^2}{\Pt^2})\frac{\pi^2}{3}
\\
&
+\qty(\frac{\Pt^2\!+\!\overline{Q}^2}{\Pt^2})
\qty{
\textrm{Li}_2\qty(\frac{\Pt^2}{\Pt^2\!+\!\overline{Q}^2})
+\frac{1}{2}\qty[\log\qty(\frac{\Pt^2\!+\!\overline{Q}^2}{\overline{Q}^2})]^2
}
\\
&
+\order{\epsilon}+\order{\eta f(\epsilon)}
\, .
\end{split}
\label{VT_eta_pole_minus}
\end{equation}
Combining Eq. \eqref{VT_eta_pole_minus} with the regulator-independent contribution in Eq. \eqref{VT_reg_indep}, and using
\begin{equation}
\Gamma(1+\epsilon)(4\pi)^{\epsilon}=S_\epsilon
\qty[1+\epsilon^2\, \frac{\pi^2}{12}+\order{\epsilon^3}] \, , 
\end{equation}
we obtain the complete one-loop correction in momentum space for the $\eta^-$ regulator,  
\begin{equation}
\begin{split}
{\cal V}^{T}\bigg|^{\eta-}
=&\,
\qty(\frac{\Pt^2\!-\!\overline{Q}^2}{\Pt^2})
\qty[\frac{1}{\eta}+\log\qty(\frac{2\sqrt{z(1\!-\!z)}\,q^+\nu_B^-}{\overline{Q}^2})]
\qty[\frac{4\pi \mu^2}{\Pt^2 + \overline Q^2}]^\epsilon
\qty[\frac{\Pt^2}{\Pt^2 + \overline Q^2}]^{\epsilon}
\\
&\times
\Gamma(1+\epsilon)\,
\text{B}\qty(\frac{\Pt^2}{\Pt^2 + \overline Q^2};-\epsilon,-\epsilon)
\\
&
-\qty(\frac{\Pt^2\!+\!\overline{Q}^2}{\Pt^2})
\qty[\frac{1}{\eta}+\log\qty(\frac{2\sqrt{z(1\!-\!z)}\,q^+\nu_B^-}{\overline{Q}^2})]
\frac{\Gamma(1\!+\!\epsilon)}{\epsilon}\qty(\frac{\overline{Q}^2}{4\pi\mu^2})^{-\epsilon}
\\
&
+\frac{3}{2}\qty[\frac{S_\epsilon}{\epsilon}\qty(\frac{\overline{Q}^2}{\mu^2})^{-\epsilon}
-\qty(\frac{\Pt^2\!-\!\overline{Q}^2}{\Pt^2})\log\qty(\frac{\Pt^2\!+\!\overline{Q}^2}{\overline{Q}^2})]
+2\,\frac{S_\epsilon}{\epsilon^2}\qty(\frac{\overline{Q}^2}{\mu^2})^{-\epsilon}
\\
&
+2\,\textrm{Li}_2\qty(\frac{\Pt^2}{\Pt^2\!+\!\overline{Q}^2})
-3\qty[\log\qty(\frac{\Pt^2\!+\!\overline{Q}^2}{\overline{Q}^2})]^2
+2\qty(\frac{\Pt^2\!+\!\overline{Q}^2}{\Pt^2})\qty[\log\qty(\frac{\Pt^2\!+\!\overline{Q}^2}{\overline{Q}^2})]^2
\\
&
+\frac{1}{2}\qty[\log\qty(\frac{z}{1\!-\!z})]^2
-\frac{2\pi^2}{3}
+\frac{(5\!+\!\deltas)}{2}
+\order{\epsilon}+\order{\eta f(\epsilon)}
\, .
\end{split}
\label{VT_eta_minus_mom}
\end{equation}
Alternatively, the result can be expressed in terms of the corresponding $\eta^+$ loop factor given in Eq. \eqref{VT_eta_plus_mom} as 
\begin{equation}
\begin{split}
{\cal V}^{T}\bigg|^{\eta-}
=&\,
{\cal V}^{T}\bigg|^{\eta+}_{\nu_B^+\mapsto \overline{Q}^2/2\nu_B^-}
+2\,\frac{S_\epsilon}{\epsilon^2}\qty(\frac{\overline{Q}^2}{\mu^2})^{-\epsilon}
-\frac{\pi^2}{2}
+2\,\textrm{Li}_2\qty(\frac{\Pt^2}{\Pt^2\!+\!\overline{Q}^2})
-3\qty[\log\qty(\frac{\Pt^2\!+\!\overline{Q}^2}{\overline{Q}^2})]^2
\\
&
+2\qty(\frac{\Pt^2\!+\!\overline{Q}^2}{\Pt^2})\qty[\log\qty(\frac{\Pt^2\!+\!\overline{Q}^2}{\overline{Q}^2})]^2
+\order{\epsilon}+\order{\eta f(\epsilon)}
\, .
\end{split}
\label{VT_eta_minus_vs_plus}
\end{equation}

The difference between the two regularization schemes has the same structure as in the longitudinal case \cite{Altinoluk:2025tms}, apart from the additional finite term in the last line of Eq. \eqref{VT_eta_minus_vs_plus}. This finite term originates from the terms proportional to $\mathcal{A}_0(\Delta_2)$ that are specific to the transverse photon. As in the longitudinal case, a double pole in $\epsilon$ remains in the momentum-space result obtained with the $\eta^-$ regulator.  

Finally, as discussed in Sec.\ref{sec:regulators}, the one-loop correction obtained with the pure rapidity regulator is given by the arithmetic mean of the corresponding result for the $\eta^+$ and $\eta^-$ regulators, 
\begin{equation}
{\cal V}^{T}\bigg|^{\textrm{pure rap. reg.}}
=
\frac{1}{2}\,{\cal V}^{T}\bigg|^{\eta+}
+\frac{1}{2}\,{\cal V}^{T}\bigg|^{\eta-}
\, .
\end{equation}
%

\subsection{Fourier transform to mixed space}
\label{subsec:Fourier_2_mixed_space}

We can now perform the Fourier transform of the $q\bar q$ LFWF, that is computed in momentum space at one loop accuracy, to mixed space following the same procedure as in the longitudinal case \cite{Altinoluk:2025tms}.  The transformation is defined by 
\begin{equation}
\widetilde{\Psi}_{\gamma^*_T\rightarrow q_0+\bar{q}_1}
\equiv
\int\frac{\dd[2-2\epsilon]{\kt_0}}{(2\pi)^{2-2\epsilon}}
\int\frac{\dd[2-2\epsilon]{\kt_1}}{(2\pi)^{2-2\epsilon}}\,
e^{i\kt_0\vdot\xt_0 +i \kt_1\vdot\xt_1}\,
{\Psi}_{\gamma^*_T\rightarrow q_0+\bar{q}_1}
\, .
\label{FT_of_qqbar_LFWF_T}
\end{equation}
For transverse photon polarization, the LO Dirac structure $\overline u(0)\slashed{\varepsilon}_\lambda(q)v(1)$ is linear in $\Pt$ and can be expressed as $\Pt^j$ multiplying a combination of good-component spinor structures that are independent of the transverse momenta, see Eq.~\eqref{eps_slash_good}. Consequently, the Fourier transform of the one-loop correction involves integrals of the form
\begin{equation}
\textrm{FT}^j\Big[f\Big]
\equiv
\int \frac{\dd[2-2\epsilon]{\Pt}}{(2\pi)^{2-2\epsilon}}\;
\frac{\Pt^j\; e^{i\Pt\vdot\rt}}{\qty[\Pt^2+\overline{Q}^2]}\;
f(\Pt)
\, ,
\label{def_FTj}
\end{equation}
with $\rt=\xt_{01}=\xt_0-\xt_1$. At LO \cite{Beuf:2016wdz}, the additional momentum-dependent factor is unity, which corresponds to taking $f(\Pt)=1$ in Eq. \eqref{def_FTj}. Therefore, the corresponding Fourier transform reads 
\begin{equation}
\textrm{FT}^j\Big[1\Big]
= \int \frac{\dd[2-2\epsilon]{\Pt}}{(2\pi)^{2-2\epsilon}}\;
\frac{\Pt^j\; e^{i\Pt\vdot\rt}}{\qty[\Pt^2+\overline{Q}^2]}
=
i\,\rt^j\qty(\frac{\overline{Q}}{2\pi|\rt|})^{1-\epsilon}
\Kb_{1-\epsilon}\big(\overline{Q}|\rt|\big)
\, .
\label{FTj_LO}
\end{equation}
Let us first consider the $\eta^+$ regulator. The Fourier transform of the momentum-space loop factor in Eq. \eqref{VT_eta_plus_mom} requires two nontrivial identities, derived in Appendix \ref{app:FT}. For the logarithmic contribution, we have 
\begin{equation}
\textrm{FT}^j\qty[\qty(\frac{\overline{Q}^2\!-\!\Pt^2}{\Pt^2})\log\qty(\frac{\Pt^2\!+\!\overline{Q}^2}{\overline{Q}^2})]
=
\textrm{FT}^j\Big[1\Big]\,
\qty{\log\qty(\frac{\rt^2\overline{Q}^2}{c_0^2})+\order{\epsilon}}
\, ,
\label{FTj_log_combination}
\end{equation}
with $c_0 = 2 e^{\Psi(1)}=2 e^{-\gamma_E}$. The second identity concerns the coefficient of the rapidity divergence in Eq.~\eqref{VT_eta_plus_mom}. Although the individual contributions have nontrivial Fourier transforms, their sum remarkably simplifies to 
\begin{equation}
\begin{split}
\textrm{FT}^j\Bigg[&
\qty(\frac{\Pt^2\!-\!\overline{Q}^2}{\Pt^2})
\Gamma(1\!+\!\epsilon)\,(4\pi\mu^2)^\epsilon\,
\frac{(\Pt^2)^\epsilon}{(\Pt^2\!+\!\overline{Q}^2)^{2\epsilon}}\,
\text{B}\qty(\frac{\Pt^2}{\Pt^2 + \overline Q^2};-\epsilon,-\epsilon)
\\
&
-\qty(\frac{\Pt^2\!+\!\overline{Q}^2}{\Pt^2})
\frac{\Gamma(1\!+\!\epsilon)}{\epsilon}\qty(\frac{\overline{Q}^2}{4\pi\mu^2})^{-\epsilon}
\Bigg]
\\
&=
\textrm{FT}^j\Big[1\Big]\;
2\,\Gamma(-\epsilon)\,\qty[\pi\mu^2\rt^2]^{\epsilon}
\, .
\end{split}
\label{FTj_eta_pole_combination}
\end{equation}
This relation is exact in $\epsilon$. In particular, the terms independent of $\overline{Q}^2$ that appear in the separate Fourier transforms cancel in their sum. 

Using the identities given in Eqs. \eqref{FTj_log_combination} and \eqref{FTj_eta_pole_combination}, the one-loop corrected LFWF in mixed space takes the factorized form 
\begin{equation}
\widetilde{\Psi}_{\gamma^*_T\rightarrow q_0+\bar{q}_1}
=
\qty[1+\frac{\as \cf}{2\pi}\,\widetilde{\cal V}^{T}]\,
\widetilde{\Psi}^{\lo}_{\gamma^*_T\rightarrow q_0+\bar{q}_1}
+\order{e\, \as^2}
\, ,
\label{NLO_qqbar_LFWF_T_mixed}
\end{equation}
For the $\eta^+$ regulator, the corresponding mixed-space loop factor is 
\begin{equation}
\begin{split}
\widetilde{\cal V}^{T}\bigg|^{\eta+}
=&\,
\qty[\frac{1}{\eta}+\log\qty(\frac{\sqrt{z(1\!-\!z)}\,q^+}{\nu_B^+})]
2\,\Gamma(-\epsilon)\,\qty[\pi\mu^2\rt^2]^{\epsilon}
\\
&
+\frac{3}{2}\qty{\frac{S_\epsilon}{\epsilon}\qty(\frac{\overline{Q}^2}{\mu^2})^{-\epsilon}
+\log\qty(\frac{\rt^2\overline{Q}^2}{c_0^2})}
+\frac{1}{2}\qty[\log\qty(\frac{z}{1\!-\!z})]^2
\\
&
-\frac{\pi^2}{6}
+\frac{(5\!+\!\deltas)}{2}
+\order{\epsilon}+\order{\eta f(\epsilon)}
\\
=&\,
-2\qty[\frac{1}{\eta}
+ \log\left(\frac{\sqrt{z(1-z)} q^+}{\nu_B^+}\right)
-\frac{3}{4}]
\frac{\Gamma(1\!-\!\epsilon)}{\epsilon}
\qty[ \pi \mu^2 \rt^2]^\epsilon
\\
&
+\frac{1}{2}\left[\log\left(\frac{z}{1\!-\!z}\right)\right]^{2}
-\frac{\pi^2}{6}+\frac{(5\!+\!\deltas)}{2}
+\order{\epsilon}+\order{\eta f(\epsilon)}
\, .
\end{split}
\label{VT_eta_plus_pos}
\end{equation}
In the last step, we have used $S_\epsilon/c_0^{2\epsilon}=\pi^\epsilon e^{-\epsilon\Psi(1)}=\pi^\epsilon[\Gamma(1-\epsilon)+\order{\epsilon^2}]$. The resulting loop factor agrees with that obtained for longitudinal photon polarization~\cite{Altinoluk:2025tms},
\begin{equation}
\widetilde{\cal V}^{T}\bigg|^{\eta+}
=
\widetilde{\cal V}^{L}\bigg|^{\eta+}
\, .
\end{equation}
This agreement was also found with the $k^+$ cutoff regulator \cite{Beuf:2016wdz,Hanninen:2017ddy}. In particular, the dependence on $Q^2$ disappears from the mixed-space loop factor. 

We next consider the $\eta^-$ regulator. The coefficient of the rapidity divergence in Eq.~\eqref{VT_eta_minus_mom} has the same structure as in the $\eta^+$ case, up to the replacement $\nu_B^+\mapsto\overline{Q}^2/(2\nu_B^-)$. Its Fourier transform therefore follows from Eq.~\eqref{FTj_eta_pole_combination}, while the regulator-independent terms are unchanged. The additional ingredient is the Fourier transform of the combination of dilogarithmic and squared logarithmic terms in Eq.~\eqref{VT_eta_minus_mom}. As shown in Appendix~\ref{app:FT_dilog}, this gives
\begin{equation}
\begin{split}
\textrm{FT}^j\Bigg[
2\,\textrm{Li}_2\qty(\frac{\Pt^2}{\Pt^2\!+\!\overline{Q}^2})
-3\qty[\log\qty(\frac{\Pt^2\!+\!\overline{Q}^2}{\overline{Q}^2})]^2
&+2\qty(\frac{\Pt^2\!+\!\overline{Q}^2}{\Pt^2})\qty[\log\qty(\frac{\Pt^2\!+\!\overline{Q}^2}{\overline{Q}^2})]^2
\Bigg]
\\
&=
\textrm{FT}^j\Big[1\Big]\,
\qty{
\frac{\pi^2}{3}
-\qty[\log\qty(\frac{\rt^2\overline{Q}^2}{c_0^2})]^2
+\order{\epsilon}}
\, .
\end{split}
\label{FTj_dilog_T}
\end{equation}
This identity is the transverse counterpart of Eq.~(B.6) of Ref.~\cite{Altinoluk:2025tms}. The last term on the left-hand side of Eq.~\eqref{FTj_dilog_T} originates from the finite correction $\delta\mathcal{A}_0^\eta$ in Eq.~\eqref{V1T_A0D2_eta_minus}, which arises from the transverse-momentum dependence of the $\eta^-$ regulator.

This contribution is essential for obtaining the factorized mixed-space result. Indeed, if one were to identify $\mathcal{A}_0^\eta(\Lt,\Delta_2)$ with $\mathcal{A}_0^\eta(\Delta_2)$ and discard $\delta\mathcal{A}_0^\eta$ in Eq. \eqref{A0_eta_L}, the momentum-space loop factor would contain an additional term proportional to $\frac{\Pt^2+\overline{Q}^2}{\Pt^2}\textrm{Li}_2(-\Pt^2/\overline{Q}^2)$, whose Fourier transform at $\epsilon=0$ is
\begin{equation}
\textrm{FT}^j\qty[\frac{(\Pt^2\!+\!\overline{Q}^2)}{\Pt^2}\,\textrm{Li}_2\qty(-\frac{\Pt^2}{\overline{Q}^2})]
=
-\frac{4i}{2\pi}\,\frac{\rt^j}{\rt^2}
\int_1^{\infty}\frac{\dd{v}}{v}\,\Kb_0\big(\overline{Q}|\rt|v\big)
\, .
\label{FTj_Li2_extra}
\end{equation}
This contribution is not proportional to $\textrm{FT}^j[1]$ and would therefore prevent the NLO LFWF from taking the factorized form in Eq.~\eqref{NLO_qqbar_LFWF_T_mixed}. The correct implementation of the regulator eliminates this additional term and restores agreement with the longitudinal result. Collecting all the contributions and using the identity
\begin{align}
2\,\frac{S_\epsilon}{\epsilon^2}\qty(\frac{\overline{Q}^2}{\mu^2})^{-\epsilon}
+2\log\qty(\frac{\rt^2\overline{Q}^2}{c_0^2})\frac{\Gamma(1\!-\!\epsilon)}{\epsilon}\qty[\pi\mu^2\rt^2]^\epsilon
=
2\,\frac{S_\epsilon}{\epsilon^2}\qty(\frac{\rt^2\mu^2}{c_0^2})^{\epsilon}
+\qty[\log\qty(\frac{\rt^2\overline{Q}^2}{c_0^2})]^2
+\order{\epsilon}
\, ,
\end{align}
we obtain the mixed-space loop factor with the $\eta^-$ regulator as 
\begin{equation}
\begin{split}
\widetilde{\cal V}^{T}\bigg|^{\eta-}
=&\,
-2\qty[\frac{1}{\eta}
+\log\left(
\frac{2\sqrt{z(1-z)} q^+ \nu_B^- \rt^2}{c_0^2}\right)
]
\frac{\Gamma(1\!-\!\epsilon)}{\epsilon}
\qty[ \pi \mu^2 \rt^2]^\epsilon
\\
&\,
+2\,  \frac{S_{\epsilon} }{\epsilon^2}\,  \left[\frac{\rt^2 \mu^2}{c_0^2}\right]^{\epsilon}\,
+\frac{3}{2}
\frac{S_{\epsilon} }{\epsilon} \left[\frac{\rt^2 \mu^2}{c_0^2}\right]^{\epsilon}\,
\\
&\,
+\frac{1}{2} \left[ \log\left(\frac{z}{1\!-\!z}\right)\right]^2
-\frac{\pi^2}{3}+\frac{(5+\deltas)}{2}
  +\order{\epsilon}+\order{\eta  f(\epsilon)}
\\
=&\,
\widetilde{\cal V}^{L}\bigg|^{\eta-}
\, ,
\label{VT_eta_minus_pos}
\end{split}
\end{equation}
which is again identical to the result obtained in the longitudinal case~\cite{Altinoluk:2025tms}. Equivalently, it can be written as
\begin{equation}
\begin{split}
\widetilde{\cal V}^{T}\bigg|^{\eta-}
=&\,
-2\,\frac{\Gamma(1\!-\!\epsilon)}{\epsilon}
\qty[ \pi \mu^2 \rt^2]^\epsilon
\qty[\frac{1}{\eta}-\frac{1}{\epsilon}
+\log\left(\frac{2\sqrt{z(1-z)} q^+ \nu_B^- \rt^2}{c_0^2}\right)
-\frac{3}{4}]
\\
&\,
+\frac{1}{2} \left[ \log\left(\frac{z}{1\!-\!z}\right)\right]^2
-\frac{\pi^2}{2}+\frac{(5+\deltas)}{2}
  +\order{\epsilon}+\order{\eta  f(\epsilon)}
\, .
\end{split}
\label{VT_eta_minus_pos_alt}
\end{equation}
Hence, the dependence on $Q^2$ drops out in mixed space, but a double pole in $\epsilon$ is left, as for longitudinal polarization \cite{Altinoluk:2025tms}.

Finally, using the arithmetic-mean prescription for the pure rapidity regulator discussed in Sec.~\ref{sec:regulators}, we combine Eqs.~\eqref{VT_eta_plus_pos} and~\eqref{VT_eta_minus_pos} to obtain
\begin{equation}
    \begin{split}
\widetilde{\cal V}^{T}\bigg|^{\textrm{pure rap. reg.}}
=&\,
-\left[
\frac{2}{\eta}
+
\log\left(
\frac{2 z(1-z) (q^+)^2 \nu_B^- \rt^2}{c_0^2 \nu_B^+}
\right)
\right]
\frac{\Gamma(1\!-\!\epsilon)}{\epsilon}
\qty[ \pi \mu^2 \rt^2]^\epsilon
\\
&\,
+  \frac{S_{\epsilon} }{\epsilon^2}\,  \left[\frac{\rt^2 \mu^2}{c_0^2}\right]^{\epsilon}\,
+\frac{3}{2}
\frac{S_{\epsilon} }{\epsilon} \left[\frac{\rt^2 \mu^2}{c_0^2}\right]^{\epsilon}\,
+\frac{1}{2} \left[ \log\left(\frac{z}{1\!-\!z}\right)\right]^2
\\
&\,
-\frac{\pi^2}{4}
+\frac{(5+\deltas)}{2}
  +\order{\epsilon}+\order{\eta f(\epsilon)}
=
\widetilde{\cal V}^{L}\bigg|^{\textrm{pure rap. reg.}}
\label{VT_pure_rap_pos}
\, .
    \end{split}
\end{equation}
We thus find that, for all three rapidity regularization prescriptions considered here, the one-loop correction to the $\gamma^*\to q\bar{q}$ LFWF in mixed space is independent of the photon polarization, in agreement with the result obtained using a $k^+$ cutoff~\cite{Beuf:2016wdz}:
\begin{equation}
\widetilde{\cal V}^{T} = \widetilde{\cal V}^{L} \equiv \widetilde{\cal V}
\, .
\label{VT_equals_VL}
\end{equation}
%

\subsection{\texorpdfstring{Contribution to $F_T$ from the $q\bar{q}$ Fock states at NLO}
{Contribution to FT from the qq Fock states at NLO}}

Using Eqs.~\eqref{LO_LFWF_T}, \eqref{eps_slash_good} and~\eqref{FTj_LO}, the reduced LO LFWF in mixed space, defined as in Ref.~\cite{Altinoluk:2025tms}, reads
\begin{equation}
\begin{split}
\widetilde{\psi}^{\lo}_{\gamma^*_T\rightarrow q_0+\bar{q}_1}
=&\,
\frac{1}{2q^+}\,
\varepsilon_\lambda^i\,
\overline u(0)\gamma^+
\Big[(2z\!-\!1)\,\delta^{ij}+\frac{1}{2}\big[\gamma^j,\gamma^i\big]\Big]
v(1)
\\
&\times
\frac{e e_f}{2\pi}\,
\qty(-i\,\frac{\xt_{01}^j}{|\xt_{01}|})\,
\overline{Q}\,
\qty(\frac{\overline Q}{2\pi \abs{\xt_{01}} \mu})^{-\epsilon}
\Kb_{1-\epsilon} \qty( \abs{\xt_{01}} \overline Q )
\, .
\end{split}
\label{FT_of_qqbar_LFWF_T_LO_reduced}
\end{equation}
Summing over the quark and antiquark helicities and averaging over the photon polarizations, we get
\begin{equation}
\frac{1}{(D_s\!-\!2)}\sum_\lambda \sum_{\textrm{hel.}}
\Big|\varepsilon_\lambda^i\,\frac{\xt_{01}^j}{|\xt_{01}|}\,
\overline u(0)\gamma^+
\Big[(2z\!-\!1)\,\delta^{ij}+\frac{1}{2}\big[\gamma^j,\gamma^i\big]\Big]
v(1)\Big|^2
=
8 k_0^+ k_1^+\;
{\cal P}_T(z)
\, ,
\end{equation}
where we have introduced the $D_s$-dimensional photon splitting factor
\begin{equation}
{\cal P}_T(z)
\equiv
\frac{(D_s\!-\!3)+(2z\!-\!1)^2}{(D_s\!-\!2)}
=
1-\frac{2z(1\!-\!z)}{(1\!-\!\deltas\epsilon)}
\, . 
\label{def_PT}
\end{equation}
In the four-dimensional limit, this reduces to the familiar ${\cal P}_T(z)=z^2+(1-z)^2$. The same expression is obtained in the FDH scheme ($\deltas=0$) for arbitrary $\epsilon$. Using the factorized form of the NLO LFWF in Eq.~\eqref{NLO_qqbar_LFWF_T_mixed}, together with the polarization-independent loop factor in Eq.~\eqref{VT_equals_VL}, we obtain the $q\bar{q}$ contribution to the transverse photon cross section,
\begin{equation}
    \begin{split}
\sigma^{\gamma^*}_{T} \Big|_{q\bar{q}}
=&\, 4 N_c \aem
\sum_{f}  e_f^2
\int_{0}^{1} \!\!
\dd{z}
\int\frac{\dd[2-2\epsilon]{\xt_0}}{2\pi}
\int\frac{\dd[2-2\epsilon]{\xt_1}}{2\pi}
\;
\overline{Q}^2\, {\cal P}_T(z)\,
\left(\frac{(2\pi)^2\mu^2\xt_{01}^2}{\overline{Q}^2}\right)^{\epsilon}
\\
&\, \times\,
\left[\Kb_{1-\epsilon}\qty(\overline{Q}|\xt_{01}|)\right]^2
{\textrm{Re}}\left[1-\dipole\right]\,
\left[1+\frac{\as \cf}{\pi}\,
\widetilde{\cal V}
\right]\:
+\order{\aem \as^2}
\, ,
\label{sigma_T_qqbar_1}
    \end{split}
\end{equation}
This result is the transverse counterpart of the longitudinal photon cross section obtained in Ref.~\cite{Altinoluk:2025tms}. At LO and for $\epsilon=0$, it reduces to the standard dipole factorization formula for $\sigma_T$~\cite{Nikolaev:1990ja}, with the characteristic factor $\overline{Q}^2[z^2+(1-z)^2][\Kb_1(\overline{Q}|\xt_{01}|)]^2$.


\section{\texorpdfstring{Contributions to $F_T$ at NLO from the $q\bar{q}g$ Fock states}
{Contributions to FT at NLO from the qqg Fock states}}
\label{sec:FT_qqbarg}

Now that we have calculated the $q \bar q$ Fock state component to $F_T$, we still have the remaining $q \bar q g$ contribution in the second line of Eq.~\eqref{eq:sigma_NLO} to consider.
As we will see, including this contribution will cancel the $1/\epsilon$ divergences from dimensional regularization, such that only the rapidity divergence $1/\eta$ for the BK evolution of the dipole amplitude will remain.
The calculation of the $q \bar q g$ component follows closely the one for the longitudinal case in Ref.~\cite{Altinoluk:2025tms} and the previous calculation using the $k^+$ cut-off regulator in Ref.~\cite{Beuf:2017bpd}.
As in the longitudinal case, the main point is to isolate the terms which are sensitive to the rapidity regulator, and to show that they have the same structure as in the longitudinal case, up to the replacement of the LO longitudinal photon wave function by the transverse one.

\begin{figure}
\setbox1\hbox to 10cm{
\includegraphics{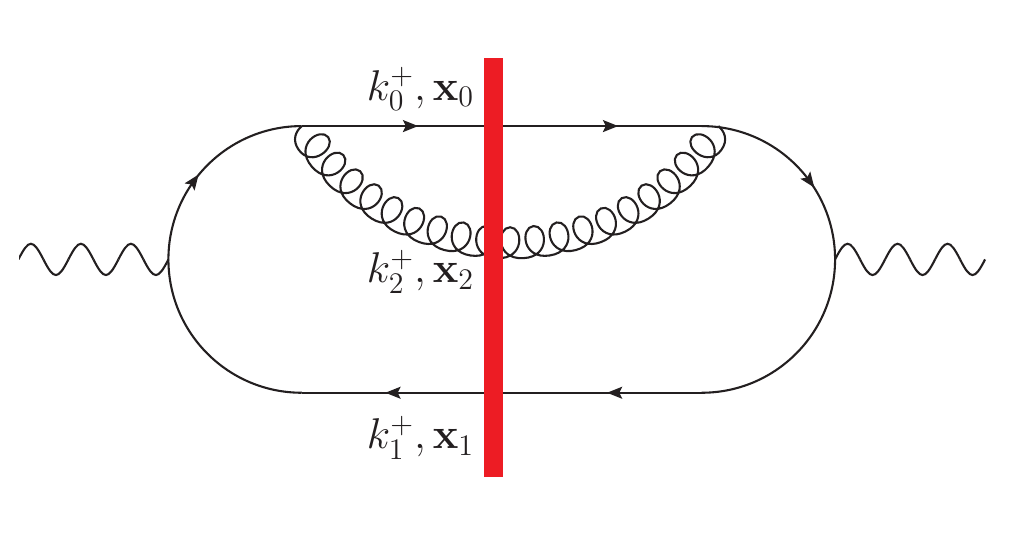}
}
\setbox2\hbox to 10cm{
\includegraphics{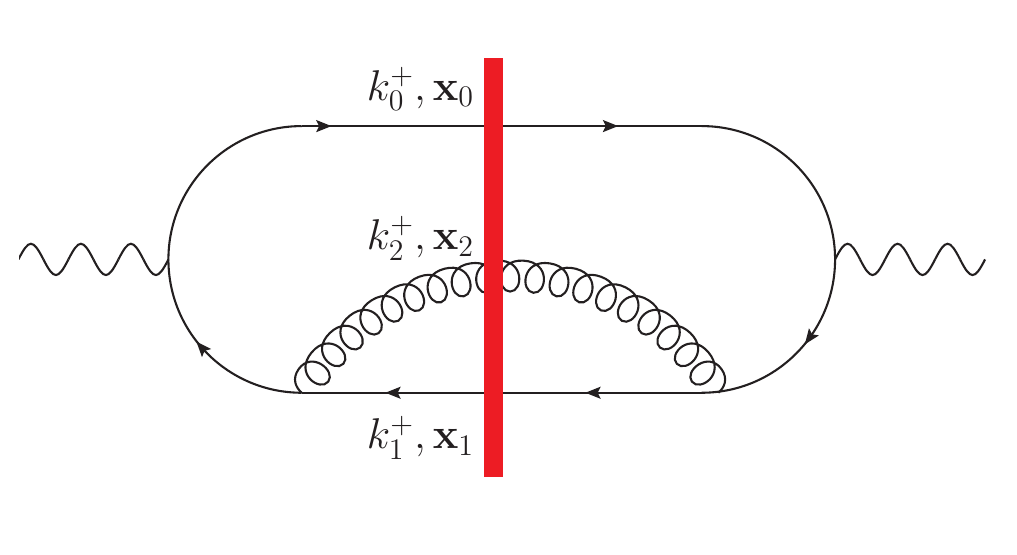}
}
\setbox3\hbox to 10cm{
\includegraphics{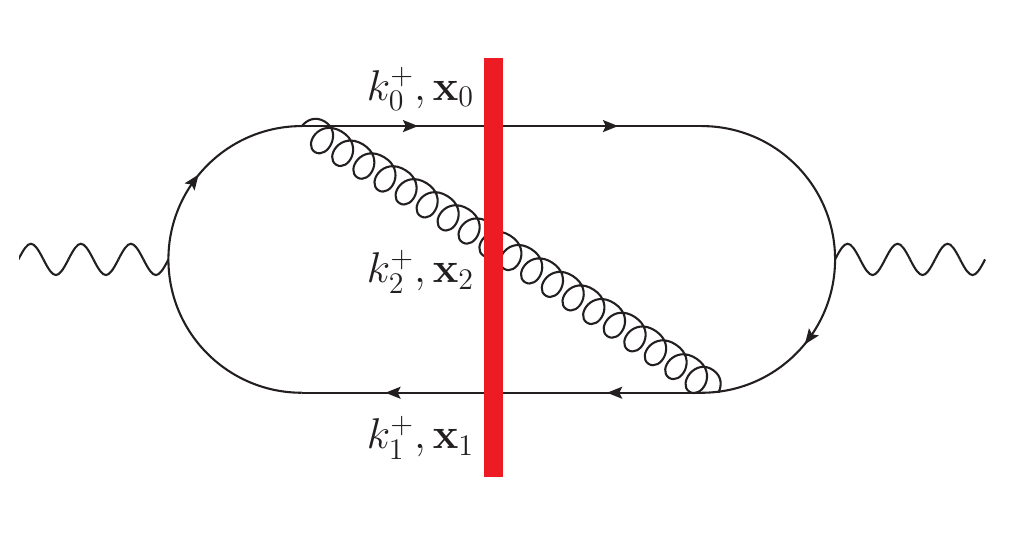}
}
\setbox4\hbox to 10cm{
\includegraphics{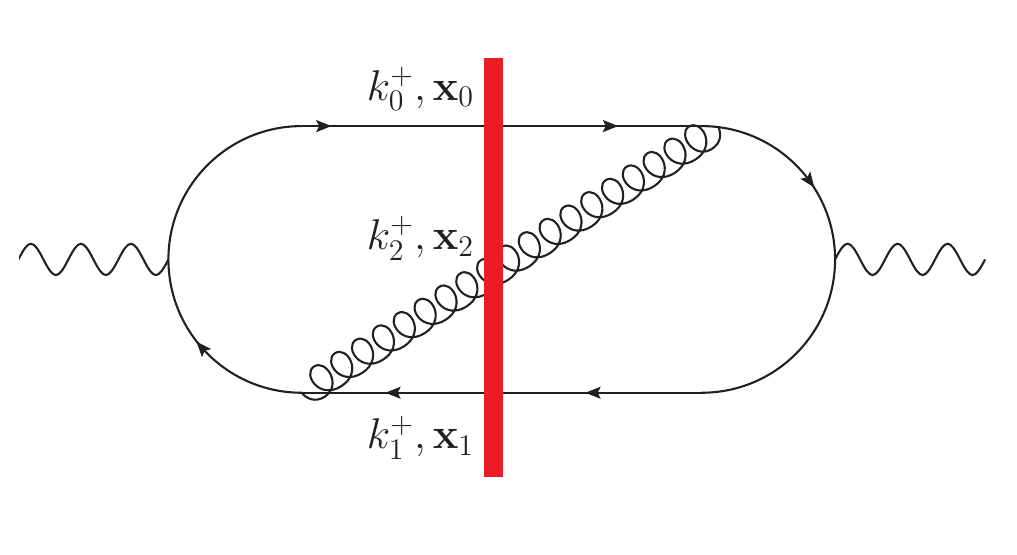}
}
\begin{center}
\resizebox*{9cm}{!}{\hspace{-7cm}\mbox{\box1 \hspace{9cm} \box2}}
\resizebox*{9cm}{!}{\hspace{-7cm}\mbox{\box3 \hspace{9cm} \box4}}
\caption{\label{fig:NLO_qqbarg_diagrams_T} Diagram topologies contributing to the $F_T$ structure function at NLO with a $q\bar q g$ intermediate Fock state scattering on the target. On each side of the target shockwave, the quark line between the photon and gluon vertices can be either instantaneous or not, leading to 16 diagrams in total.
}
\end{center}
\end{figure}

The diagram topologies contributing to the $q \bar q g$ Fock state component of $F_T$ are shown in Fig.~\ref{fig:NLO_qqbarg_diagrams_T}.
In addition to the standard emission (or absorption) of the gluon from the quark or antiquark, we also have instantaneous gluon emission diagrams that do not exist for the longitudinal polarization.
The required $q \bar q g$ wave function has already been calculated in Ref.~\cite{Beuf:2017bpd}, and it reads
\begin{equation}
    \widetilde \psi_{\gamma_\lambda^* \to q_0 + \bar q_1 + g_2} 
    = e e_f g \varepsilon^l_\lambda \varepsilon_\sigma^{* j} \Sigma^{lj}
\end{equation}
where
\begin{equation}
    \begin{split}
        \Sigma^{lj}= \bar u(k_0^+) \gamma^+
        \Bigg\{&
            -\frac{1}{k_0^+ + k_2^+} 
            \left[ 
                (2 k_0^+ + k_2^+) \delta^{ij}- \frac{k_2^+}{2} \left[ \gamma^i, \gamma^j \right]
            \right]
            \left[ 
                \qty(\frac{2 k_1^+}{q^+} - 1) \delta^{kl}- \frac{1}{2} \left[ \gamma^k, \gamma^l \right]
            \right]
            \mathcal{I}^{ki}(a) \\
            &
            -\frac{1}{k_1^+ + k_2^+} 
            \left[ 
                (\frac{2 k_0^+}{q^+} -1) \delta^{kl}+ \frac{1}{2} \left[ \gamma^k, \gamma^l \right]
            \right]
            \left[ 
                (2 k_1^+ + k_2^+ ) \delta^{ij}+ \frac{k_2^+}{2} \left[ \gamma^i, \gamma^j \right]
            \right]
            \mathcal{I}^{ki}(b) \\
            &+ \frac{ k_0^+ k_2^+ }{( k_0^+ + k_2^+ )^2} \gamma^j \gamma^l \mathcal{I}(a)
            - \frac{ k_1^+ k_2^+ }{( k_1^+ + k_2^+ )^2}  \gamma^l \gamma^j\mathcal{I}(b) 
        \Bigg\}
        v(k_1^+),
    \end{split}
  \label{qqbarg_LFWF_factor}
\end{equation}
where we have introduced the Fourier integrals
\begin{align}
\mathcal{I}^{ki}\!\left(a\right) \equiv &\,
\mathcal{I}^{ki}\!\left(\xt_{0+2;1},\xt_{20};\overline{Q}_{(a)}^2,{\cal C}_{(a)}\right),
&
\mathcal{I}\!\left(a\right) \equiv &\,
\mathcal{I}\!\left(\xt_{0+2;1},\xt_{20};\overline{Q}_{(a)}^2,{\cal C}_{(a)}\right),
\\
\mathcal{I}^{ki}\!\left(b\right) \equiv &\,
\mathcal{I}^{ki}\!\left(\xt_{0;1+2},\xt_{21};\overline{Q}_{(b)}^2,{\cal C}_{(b)}\right),
&
\mathcal{I}\!\left(b\right) \equiv &\,
\mathcal{I}\!\left(\xt_{0;1+2},\xt_{21};\overline{Q}_{(b)}^2,{\cal C}_{(b)}\right),
\end{align}
with
\begin{align}
\mathcal{I}^{ki}\!\left(\rt,\rt';\overline{Q}^2,{\cal C}\right)
\equiv &\,
\mu^{2\epsilon}\,
\int \frac{\dd[D-2]{\Pt}}{(2\pi)^{D-2}}\; \int \frac{\dd[D-2]{\Kt}}{(2\pi)^{D-2}}\;
\frac{\Kt^i\, \Pt^k\:   e^{i\Kt\vdot \rt'}\:
e^{i\Pt\vdot \rt}\,}{ \qty[\Pt^2+\overline{Q}^2] \qty{\Kt^2 + {\cal C} \qty[\Pt^2+\overline{Q}^2]}}
\, ,
\label{def_int_Jmj}
\\
\mathcal{I}\!\left(\rt,\rt';\overline{Q}^2,{\cal C}\right)
\equiv &\,
\mu^{2\epsilon}\,
\int \frac{\dd[D-2]{\Pt}}{(2\pi)^{D-2}}\; \int \frac{\dd[D-2]{\Kt}}{(2\pi)^{D-2}}\;
\frac{e^{i\Kt\vdot \rt'}\:
e^{i\Pt\vdot \rt}\,}{ \Kt^2 + {\cal C} \qty[\Pt^2+\overline{Q}^2]}
\, ,
\label{def_int_J}
\end{align}
and the additional variables are defined as in Ref.~\cite{Beuf:2017bpd}:
\begin{align}
\overline{Q}_{(a)}^2
\equiv &\,
\frac{k_1^+ (q^+\!-\!k_1^+)}{(q^+)^2}\; Q^2,
&
{\cal C}_{(a)}
\equiv &\,
\frac{q^+\, k_0^+\,k_2^+}{k_1^+ (k_0^+\!+\!k_2^+)^2},
&
\xt_{n+m;p}
\equiv \left(\frac{k_n^+\xt_n + k_m^+\xt_m }{k_n^+\!+\!k_m^+}\right) -\xt_p,
\\
\overline{Q}_{(b)}^2
\equiv &\,
\frac{k_0^+ (q^+\!-\!k_0^+)}{(q^+)^2}\; Q^2,
&
{\cal C}_{(b)}
\equiv &\,
\frac{q^+\, k_1^+\,k_2^+}{k_0^+ (k_1^+\!+\!k_2^+)^2}
.
\end{align}
In Eq.~\eqref{qqbarg_LFWF_factor}, the first two contributions correspond  to the non instantaneous emission of the gluon respectively from the quark or the antiquark, and the last two contributions are their instantaneous counterparts.

Squaring the LFWF, summing over the helicities of the quark, antiquark and gluon, and averaging over the photon polarizations, we obtain the raw $q\bar{q}g$ contribution to the transverse photon cross section
\begin{equation}
    \begin{split}
\sigma^{\gamma^*}_{T} \Big|_{q\bar{q}g}
=&\, 4 N_c \aem \left(\frac{\as \cf}{\pi}\right)
\sum_{f}  e_f^2\,
\int_{0}^{\infty} \dd{k^+_0} \int_{0}^{\infty}  \dd{k^+_1}
\int_{0}^{\infty}
\frac{\dd{k^+_2}}{k^+_2}\; \frac{\delta(k_0^+\!+\!k_1^+\!+\!k_2^+\!-\!q^+)}{q^+}\; \\
& \times
\int \frac{\dd[D-2]{\xt_0}}{2\pi} \int \frac{\dd[D-2]{\xt_1}}{2\pi} \int \frac{\dd[D-2]{\xt_2}}{2\pi}\:
{\textrm{Re}}\left[1-\tripole\right]\;
\frac{(2\pi)^4}{2}\;
\Sigma_T
\, .
\label{sigma_T_qqbarg_1}
    \end{split}
\end{equation}
As in the longitudinal case in Ref.~\cite{Altinoluk:2025tms}, it is convenient to collect the different terms without instantaneous gluon emission at the level of the cross section to ``square'' and ``cross-terms'', as the cross-terms contain only rapidity divergences.
Additionally, we will combine a part of the cross-terms to the square terms, such that the remaining cross-term contribution will also be finite in rapidity.
This results in the following decomposition of $\Sigma_T$:
\begin{equation}
\begin{split}
\Sigma_T
=&\,
{\cal K}_{(a)}\,
\Big[
\mathcal{I}^{jm}\!\left(a\right)\mathcal{I}^{jm}\!\left(a\right)^*
-{\textrm{Re}}\Big(\mathcal{I}^{jm}\!\left(a\right)\mathcal{I}^{jm}\!\left(b\right)^*\Big)
\Big]
\\
&
+{\cal K}_{(b)}\,
\Big[
\mathcal{I}^{jm}\!\left(b\right)\mathcal{I}^{jm}\!\left(b\right)^*
-{\textrm{Re}}\Big(\mathcal{I}^{jm}\!\left(a\right)\mathcal{I}^{jm}\!\left(b\right)^*\Big)
\Big]
+\Sigma_T^{\textrm{n.s.}}
\, ,
\end{split}
\label{Sigma_T_split}
\end{equation}
where the different terms are given by:
\begin{align}
    {\cal K}_{(a)} &= 2 \frac{2 k_0^+ (k_0^+ + k_2^+) + (1- \deltas \epsilon) (k_2^+)^2}{(k_0^+ + k_2^+)^2}
 \qty[1 - \frac{2}{1-\deltas \epsilon} \frac{k_1^+ (q^+ - k_1^+) }{(q^+)^2}],
 \\
  {\cal K}_{(b)} &= 2 \frac{2 k_1^+ (k_1^+ + k_2^+) + (1- \deltas \epsilon) (k_2^+)^2}{(k_1^+ + k_2^+)^2}
 \qty[1 - \frac{2}{1-\deltas \epsilon} \frac{k_0^+ (q^+ - k_0^+) }{(q^+)^2}].
\end{align}
The leftover term $\Sigma_T^{\textrm{n.s.}}$ (for non-soft) contains all the contributions from instantaneous diagrams, as well as the leftover part of the non-instantaneous cross-terms not included together with the square terms in Eq.~\eqref{Sigma_T_split}. $\Sigma_T^{\textrm{n.s.}}$ is found to vanish  like $k_2^+$ for $k_2^+\rightarrow 0$, which compensates the $1/k_2^+$ present in Eq.~\eqref{sigma_T_qqbarg_1}. Hence, the term $\Sigma_T^{\textrm{n.s.}}$ does not lead to rapidity divergences, so that the rapidity regulator can be removed safely, so that the calculations of Ref.~\cite{Beuf:2017bpd} are still valid for these contributions. Moreover, $\Sigma_T^{\textrm{n.s.}}$ 
 is free of UV and collinear divergences, so that its contribution to Eq.~\eqref{sigma_T_qqbarg_1} can be evaluated directly at $\epsilon=0$, see Sec.~\ref{sec:non_soft}.
The first two terms in Eq.~\eqref{Sigma_T_split} are the analogs of the $|a|^2$-like and $|b|^2$-like contributions of the longitudinal case, and will be called $q\rightarrow g$ and $\bar q\rightarrow g$ contributions respectively.
Accordingly, we write
\begin{align}
\sigma^{\gamma^*}_{T} \Big|_{q\bar{q}g}
=&\,\sigma^{\gamma^*}_{T} \Big|_{q\bar{q}g,\, |a|^2 \textrm{ like}}
+
\sigma^{\gamma^*}_{T} \Big|_{q\bar{q}g,\, |b|^2 \textrm{ like}}
+
\sigma^{\gamma^*}_{T} \Big|_{q\bar{q}g}^{\textrm{n.s.}}
\, .
\label{sigma_T_qqbarg_3}
\end{align}

For the $|a|^2$-like contribution, we perform the same change of variables as in the longitudinal case,
\begin{align}
k_0^+= &\, (1\!-\!\xi) z q^+,
&
k_1^+ = &\, (1\!-\!z){q^+},
&
k_2^+= &\, \xi z q^+
\, ,\label{a_like_cv_T}
\end{align}
so that $(k_0^+\!+\!k_2^+)/q^+=z$, and 
\begin{equation}
 {\cal K}_{(a)} = 
{\cal P}_T(z)
 \,\big[4(1\!-\!\xi)+2(1\!-\!\deltas\epsilon)\xi^2\big] ,
\end{equation}
with ${\cal P}_T(z)$ defined in Eq.~\eqref{def_PT}.
With this change of variables, we obtain 
\begin{equation}
    \begin{split}
\sigma^{\gamma^*}_{T} \Big|_{q\bar{q}g,\, |a|^2 \textrm{ like}}
=&\, 4 N_c \aem \left(\frac{\as \cf}{\pi}\right)
\sum_{f}  e_f^2\;
(2\pi)
\int_{0}^{1}
\dd{z}\,  
{\cal P}_T(z)
\\
&\times
\int \dd[2-2\epsilon]{\xt_0} \int \dd[2-2\epsilon]{\xt_1} \int \dd[2-2\epsilon]{\xt_2}\:
\int_0^1 \dd{\xi}\,
{\textrm{Re}}\left[1-\tripole\right]\;
\\
&\, \times
\left[\frac{2}{\xi}-2+
(1\!-\!\deltas \epsilon)\xi\right]\,
\Big[
\mathcal{I}^{jm}\!\left(a\right)\mathcal{I}^{jm}\!\left(a\right)^*
-{\textrm{Re}}\Big(\mathcal{I}^{jm}\!\left(a\right)\mathcal{I}^{jm}\!\left(b\right)^*\Big)
\Big]
\, .
\label{sigma_T_qqbarg_a_like_2}
    \end{split}
\end{equation}
In these variables,  
\begin{align}
\mathcal{I}^{jm}\!\left(a\right)
=& \,
\mu^{2\epsilon}\,
\int \frac{\dd[2-2\epsilon]{\Pt}}{(2\pi)^{2-2\epsilon}}\; \int \frac{\dd[2-2\epsilon]{\Kt}}{(2\pi)^{2-2\epsilon}}\;
\frac{\Kt^m\,\Pt^j\:   e^{i\Kt\vdot \xt_{20}}\:
e^{i\Pt\vdot (\xt_{01} +\xi \xt_{20})}}{ \big[\Pt^2+z(1\!-\!z){Q}^2\big] \left\{\Kt^2 + \frac{\xi(1\!-\!\xi)}{(1\!-\!z)} \big[\Pt^2+z(1\!-\!z){Q}^2\big]\right\}}
\, ,
\label{def_int_Jmj_a_alike}
\\
\begin{split}
\mathcal{I}^{jm}\!\left(b\right)
=& 
\mu^{2\epsilon}\,
\int \frac{\dd[2-2\epsilon]{\Pt}}{(2\pi)^{2-2\epsilon}}\; \int \frac{\dd[2-2\epsilon]{\Kt}}{(2\pi)^{2-2\epsilon}}\;
\frac{\Kt^m\:   e^{i\Kt\vdot \xt_{21}}\:
}{\big[\Pt^2+z(1\!-\!\xi)\big(1\!-\!z(1\!-\!\xi)\big){Q}^2\big]}\:
e^{i\Pt\vdot \frac{
[(1\!-\!z)\xt_{01} -z\xi \xt_{20}]
}{(1\!-\!z\!+\!z\xi)}}
\\
&\, \times\,
\frac{\Pt^j}{\left\{\Kt^2 + \frac{\xi(1\!-\!z)}{(1\!-\!\xi)[1\!-\!z\!+\!z\xi]^2} 
\big[\Pt^2+z(1\!-\!\xi)\big(1\!-\!z(1\!-\!\xi)\big){Q}^2\big]
\right\}}.    
\end{split}
\label{def_int_Jmj_b_alike}
\end{align}

\subsection{\texorpdfstring{Rapidity-sensitive terms: $\eta^+$ regulator}{Rapidity-sensitive terms: eta+ regulator}}

The rapidity-sensitive part of Eq.~\eqref{sigma_T_qqbarg_a_like_2} is the one with the factor $2/\xi$. Including the $\eta^+$ regulator factor $[k_2^+/\nu_B^+]^\eta = \xi^\eta [zq^+/\nu_B^+]^\eta$ and splitting it as in Eq.~\eqref{split_etapole_plusdistr}, we get
\begin{align}
\sigma^{\gamma^*}_{T} \Big|_{q\bar{q}g,\, |a|^2 \textrm{ like}}^{\textrm{rap. sensitive};\, \eta+}
=&\,
\sigma^{\gamma^*}_{T} \Big|_{q\bar{q}g,\, |a|^2 \textrm{ like}}^{\eta \textrm{ pole};\, \eta+}
+
\sigma^{\gamma^*}_{T} \Big|_{q\rightarrow g}^{\textrm{+ distr.}}
+\order{\eta}
\, .
\label{sigma_T_qqbarg_a_like_rap_unsafe_plus_2}
\end{align}

Let us first consider the $\eta$ pole term.
At $\xi=0$, the integrals $\mathcal{I}^{jm}\!\left(a\right)$ and $\mathcal{I}^{jm}\!\left(b\right)$ factorize into the LO transverse photon wave function and a soft gluon emission factor. Using Eq.~\eqref{FTj_LO} and the Fourier transform of $\Kt^m/\Kt^2$ in $D\!-\!2$ dimensions (see Appendix B of Ref.~\cite{Altinoluk:2025tms}),
\begin{align}
\mathcal{I}^{jm}\!\left(a\right)
\Big|_{\xi=0}
= &\,
-\frac{\Gamma(1\!-\!\epsilon)}{(2\pi)^2}\,
\frac{\xt_{01}^j}{|\xt_{01}|}\,\overline{Q}\,
\left(\frac{2\pi^2\mu^2|\xt_{01}|}{\overline{Q}}\right)^{\epsilon}
\Kb_{1-\epsilon}\left(\overline{Q}|\xt_{01}|\right)\,
\frac{ \xt_{20}^m}{\left(\xt_{20}^2\right)^{1-\epsilon}},
\label{Jmj_a_xi0}
\\
\mathcal{I}^{jm}\!\left(b\right)
\Big|_{\xi=0}
= &\,
-\frac{\Gamma(1\!-\!\epsilon)}{(2\pi)^2}\,
\frac{\xt_{01}^j}{|\xt_{01}|}\,\overline{Q}\,
\left(\frac{2\pi^2\mu^2|\xt_{01}|}{\overline{Q}}\right)^{\epsilon}
\Kb_{1-\epsilon}\left(\overline{Q}|\xt_{01}|\right)\,
\frac{ \xt_{21}^m}{\left(\xt_{21}^2\right)^{1-\epsilon}}
\, ,
\label{Jmj_b_xi0}
\end{align}
and thus
\begin{equation}
    \begin{split}
&\Big[
\mathcal{I}^{jm}\!\left(a\right)\mathcal{I}^{jm}\!\left(a\right)^*
-{\textrm{Re}}\Big(\mathcal{I}^{jm}\!\left(a\right)\mathcal{I}^{jm}\!\left(b\right)^*\Big)
\Big]\bigg|_{\xi=0} \\
=&\,
\frac{\Gamma(1\!-\!\epsilon)^2}{(2\pi)^4}\,
\overline{Q}^2
\left(\frac{4\pi^4\mu^4\xt_{01}^2}{\overline{Q}^2}\right)^{\epsilon}
\left[\Kb_{1-\epsilon}\left(\overline{Q}|\xt_{01}|\right)\right]^2
\left[\frac{\xt_{20}}{(\xt_{20}^2)^{1-\epsilon}}\vdot\left(\frac{\xt_{20}}{(\xt_{20}^2)^{1-\epsilon}}\!-\!\frac{\xt_{21}}{(\xt_{21}^2)^{1-\epsilon}}\right)\right]
\, .
    \end{split}
    \label{soft_bracket_T_xi0}
\end{equation}
This contribution has a UV divergence from $\xt_{20} \mapsto 0$ that will combine with the one in the $q \bar q$ contribution.
To extract this divergence from the $q \bar q g$ Fock state, we will rewrite the Wilson-line structure as:
\begin{equation}
    1 - \tripole = [1 - \dipole] + [\dipole - \tripole].
    \label{spilt_tripole}
\end{equation}
This leads to the following decomposition:
\begin{align}
\label{eq:qqg_etaplus_pole_decomposition}
\sigma^{\gamma^*}_{T} \Big|_{q\bar{q}g,\, |a|^2 \textrm{ like}}^{\eta \textrm{ pole};\, \eta+}
=&\,
\sigma^{\gamma^*}_{T} \Big|_{q\bar{q}g,\, |a|^2 \textrm{ like}}^{\textrm{dipole-like } \eta \textrm{ pole};\, \eta+}
+
\sigma^{\gamma^*}_{T} \Big|_{q\bar{q}g,\, |a|^2 \textrm{ like}}^{\textrm{BK-like } \eta \textrm{ pole};\, \eta+}
\, ,
\end{align}
with
\begin{equation}
    \begin{split}
\sigma^{\gamma^*}_{T} \Big|_{q\bar{q}g,\, |a|^2 \textrm{ like}}^{\textrm{dipole-like } \eta \textrm{ pole};\, \eta+}
=&\, 4 N_c \aem
\sum_{f}  e_f^2\;
\int_{0}^{1}
\dd{z}
\int \frac{\dd[2-2\epsilon]{\xt_0}}{2\pi} \int \frac{\dd[2-2\epsilon]{\xt_1}}{2\pi}\,
\\
&\times
\overline{Q}^2\, 
{\cal P}_T(z)
\,
\left(\frac{(2\pi)^2\mu^2\xt_{01}^2}{\overline{Q}^2}\right)^{\epsilon}
\left[\Kb_{1-\epsilon}\qty(\overline{Q}|\xt_{01}|)\right]^2
\\
&\times
\left(\frac{\as \cf}{\pi}\right)\,
\widetilde{\cal V}^T_{|a|^2,\textrm{ pole; }\eta+}\;
{\textrm{Re}}\left[1\!-\! \dipole\right],
\label{sigma_T_qqbarg_a_like_dipole_eta_pole_plus}
    \end{split}
\end{equation}
and
\begin{equation}
    \begin{split}
\sigma^{\gamma^*}_{T} \Big|_{q\bar{q}g,\, |a|^2 \textrm{ like}}^{\textrm{BK-like } \eta \textrm{ pole};\, \eta+}
=&\, 4 N_c \aem
\sum_{f}  e_f^2\;
\int_{0}^{1}
\dd{z}
\int \frac{\dd[2-2\epsilon]{\xt_0}}{2\pi} \int \frac{\dd[2-2\epsilon]{\xt_1}}{2\pi}\,
\\
&\times
\overline{Q}^2\, 
{\cal P}_T(z)
\,
\left(\frac{(2\pi)^2\mu^2\xt_{01}^2}{\overline{Q}^2}\right)^{\epsilon}
\left[\Kb_{1-\epsilon}\qty(\overline{Q}|\xt_{01}|)\right]^2
\\
& \times
\frac{2\as \cf}{\pi}
\frac{1}{\eta}
\left[\frac{z q^+}{\nu_B^+}\right]^{\eta}\,
\Gamma(1\!-\!\epsilon)^2\, \pi^{2\epsilon}
\mu^{2\epsilon}
\\
&\, \times\,
\int \frac{\dd[2-2\epsilon]{\xt_2}}{2\pi}
\left[\frac{\xt_{20}}{(\xt_{20}^2)^{1-\epsilon}}\vdot\left(\frac{\xt_{20}}{(\xt_{20}^2)^{1-\epsilon}}\!-\!\frac{\xt_{21}}{(\xt_{21}^2)^{1-\epsilon}}\right)\right]
{\textrm{Re}}\left[\dipole\!-\!\tripole\right]
\, .
\label{sigma_T_qqbarg_a_like_BK_eta_pole_plus_2}
    \end{split}
\end{equation}
For the dipole-like term, we can evaluate the $\xt_2$ integral analytically, which corresponds to integrating over Eq.~\eqref{soft_bracket_T_xi0}.
This gives us:
\begin{equation}
\begin{split}
\widetilde{\cal V}^T_{|a|^2,\textrm{ pole; }\eta+}
=&
\frac{2}{\eta}
\left[\frac{z q^+}{\nu_B^+}\right]^{\eta}\,
\Gamma(1\!-\!\epsilon)^2\, \pi^{2\epsilon}
\mu^{2\epsilon}
\int \frac{\dd[2-2\epsilon]{\xt_2}}{2\pi}
\left[\frac{\xt_{20}}{(\xt_{20}^2)^{1-\epsilon}}\vdot\left(\frac{\xt_{20}}{(\xt_{20}^2)^{1-\epsilon}}\!-\!\frac{\xt_{21}}{(\xt_{21}^2)^{1-\epsilon}}\right)\right]
\\
=&\,
\frac{1}{\eta}
\left[\frac{z q^+}{\nu_B^+}\right]^{\eta}\;
\frac{\Gamma(1\!-\!\epsilon)}{\epsilon}\,
\left[\pi \mu^2 \xt_{01}^2\right]^{\epsilon}
\\
=&\,
\left[\frac{1}{\eta}
+
\log\left(\frac{z q^+}{\nu_B^+}\right)\;
\right]
\frac{\Gamma(1\!-\!\epsilon)}{\epsilon}\,
\left[\pi \mu^2 \xt_{01}^2\right]^{\epsilon}
+O(\eta)
\, ,
\end{split}
\end{equation}
which is the same as in the longitudinal case.

As in the longitudinal case, the subtraction at $\xi=0$ associated with the plus-distribution also removes the UV divergence at $\xt_2\mapsto \xt_0$, since the value at $\xi=0$ of the bracket in Eq.~\eqref{sigma_T_qqbarg_a_like_2} reproduces its behavior in that limit. Hence, the plus-distribution contribution can be evaluated at $\epsilon=0$, in which case we have:
\begin{align}
\mathcal{I}^{jm}\!\left(a\right)
=&\,
-\frac{\overline{Q}_{(a)}^2}{(2\pi)^2}\,
\frac{\Kb_1\big(QX_{012}\big)}{Q X_{012}}\,
\frac{\xt_{20}^m}{\xt_{20}^2}\,
\xt_{0+2;1}^j
+\order{\epsilon}
\label{Ijma}
\, ,
\\
\mathcal{I}^{jm}\!\left(b\right)
=&\,
-\frac{\overline{Q}_{(b)}^2}{(2\pi)^2}\,
\frac{\Kb_1\big(QX_{012}\big)}{Q X_{012}}\,
\frac{\xt_{21}^m}{\xt_{21}^2}\,
\xt_{0;1+2}^j
+\order{\epsilon}
\label{Ijmb}
\,
\end{align}
with $X_{012}$ defined as in Refs.~\cite{Beuf:2017bpd,Altinoluk:2025tms},
\begin{equation}
X_{012}^2
=
\frac{1}{(q^+)^2}\Big[k^+_0 k^+_1\xt_{01}^2
+k^+_2 k^+_0\xt_{20}^2
+k^+_2 k^+_1\xt_{21}^2\Big]
\, ,
\end{equation}
which, after the change of variables~\eqref{a_like_cv_T}, becomes 
\begin{equation}
{X_{012}^{(a)}}^2
=
z(1\!-\!z)(1\!-\!\xi)\xt_{01}^2
+z^2\xi(1\!-\!\xi)\xt_{20}^2
+z(1\!-\!z)\xi \xt_{21}^2
\, .
\label{def_X012_q2g_T}
\end{equation}
This leads to
\begin{equation}
    \begin{split}
\sigma^{\gamma^*}_{T} \Big|_{q\rightarrow g}^{\textrm{+ distr.}}
=&\,
4 N_c \aem
\sum_{f}  e_f^2\;
\int_{0}^{1}
\dd{z}\,  \big[z^2+(1\!-\!z)^2\big] z (1-z)
\int \frac{\dd[2]{\xt_0}}{2\pi} \int \frac{\dd[2]{\xt_1}}{2\pi}\;
\\
&\times
\frac{2\as \cf}{\pi}\!\!\int \frac{\dd[2]{\xt_2}}{2\pi}\:
{\textrm{Re}}\left[1-\tripole\right]
\\
&\times
\int_0^1 \frac{\dd{\xi}}{(\xi)_+}\,
\frac{Q^2\,\Big[\Kb_{1}\big(Q X^{(a)}_{012}\big)\Big]^2}{ {X^{(a)}_{012}}^2}
\left[ z(1-z) \frac{\xt_{0+2;1}^2}{\xt_{20}^2}
\right.
\\
&\left.
- (1-\xi)z (1-z+\xi z) \frac{(\xt_{20}\vdot\xt_{21})\,(\xt_{0+2;1}\vdot \xt_{0;1+2})}{\xt_{20}^2\,\xt_{21}^2}\right]
\\
&
+\order{\epsilon}
\, .
\label{sigma_T_qqbarg_a_like_plus_prescr_4}
    \end{split}
\end{equation}
While not immediately clear, in addition to being finite for $\xi \mapsto 0$ this expression is also free of IR or UV divergences when integrating over $\xt_2$.
In the limit $\abs{\xt_2} \mapsto \infty$, the two terms in the plus-distribution are regulated separately:
When $\xi \neq 0$, we have ${X_{012}^{(a)}}^2 \mapsto z \xi \qty[1-z\xi] \xt_2^2$ and the Bessel function $\Kb_1$ suppresses the integral.
When $\xi = 0$, the terms in the bracket combine to 
\begin{equation}
  z(1-z) \frac{\xt_{01}^2}{\xt_{20}^2} - z(1-z) \frac{\xt_{01}^2(\xt_{20}\vdot\xt_{21})   }{\xt_{20}^2 \xt_{21}^2},
\end{equation}
which has a converging integral for $\abs{\xt_2} \mapsto \infty$.
In the limit $\xt_2 \mapsto \xt_0$, the second term in the brackets does not diverge at the level of the integral.
For the first term, both the $\xi \neq 0$ and $\xi = 0$ terms in the plus-description reduce to
$ \overline Q^2 \qty[\Kb_1( \overline Q \abs{\xt_{01}} )]^2/\qty[z(1-z)  \xt_{01}^2] \times \xt_{01}^2/\xt_{20}^2$ and therefore cancel.
Thus, the full integral is finite and can be evaluated at $\varepsilon \to 0$.

As discussed in Ref.~\cite{Altinoluk:2025tms}, even though the contribution \eqref{sigma_T_qqbarg_a_like_plus_prescr_4} is finite, the regime $\xt_{20}^2\sim\xt_{21}^2\gg 1/Q^2 \gtrsim\xt_{20}^2$ produces a large log upon integration over $\xi$, in the integrand of the integral over $\xt_2$. Nevertheless, this log enhancement of the integrand is harmless due to the convergence of the integral over $\xt_2$.

\subsection{Rapidity-safe terms}

The rapidity-safe part of Eq.~\eqref{sigma_T_qqbarg_a_like_2}, with the factor $[-2+(1\!-\!\deltas\epsilon)\xi]$, contains a UV divergence for $\xt_2\mapsto \xt_0$. Following the same procedure as in the rapidity-divergent term, we subtract and add back the same term with the replacements ${\textrm{Re}}[1-\tripole]\mapsto {\textrm{Re}}[1-\dipole]$
and the $\xi \mapsto 0$ limit of the functions $\mathcal{I}^{jm}$, corresponding to Eq.~\eqref{soft_bracket_T_xi0}. 
The added-back term is a dipole-like contribution of the form
\begin{equation}
    \begin{split}
\sigma^{\gamma^*}_{T} \Big|_{q\bar{q}g,\, |a|^2 \textrm{ like}}^{\textrm{dipole-like; rap. safe}}
=&\, 4 N_c \aem
\sum_{f}  e_f^2\;
\int_{0}^{1}
\dd{z}
\int \frac{\dd[2-2\epsilon]{\xt_0}}{2\pi} \int \frac{\dd[2-2\epsilon]{\xt_1}}{2\pi}\,
\\
&\times
\overline{Q}^2\, 
{\cal P}_T(z)
\,
\left(\frac{(2\pi)^2\mu^2\xt_{01}^2}{\overline{Q}^2}\right)^{\epsilon}
\left[\Kb_{1-\epsilon}\qty(\overline{Q}|\xt_{01}|)\right]^2
\\
&\times
\left(\frac{\as \cf}{\pi}\right)\,
\widetilde{\cal V}^T_{|a|^2,\textrm{ rap. safe; }}\;
{\textrm{Re}}\left[1\!-\! \dipole\right],
\label{sigma_T_qqbarg_a_like_dipole_rap_safe}
    \end{split}
\end{equation}
with the loop factor
\begin{equation}
    \begin{split}
\widetilde{\cal V}^{T}_{|a|^2,\textrm{rap. safe}}
=&\,
\Gamma(1\!-\!\epsilon)^2\, \pi^{2\epsilon}
\mu^{2\epsilon}
\int_0^1 \dd{\xi}
\big[-2+
(1\!-\!\deltas \epsilon)\xi\big]\,
\\
&\times
\int \frac{\dd[2-2\epsilon]{\xt_2}}{2\pi}
\left[\frac{\xt_{20}}{(\xt_{20}^2)^{1-\epsilon}}\vdot\left(\frac{\xt_{20}}{(\xt_{20}^2)^{1-\epsilon}}\!-\!\frac{\xt_{21}}{(\xt_{21}^2)^{1-\epsilon}}\right)\right]
\\
=&\,
\left[-\frac{3}{2}
-\frac{\deltas \epsilon}{2}\right]\,
\frac{\Gamma(1\!-\!\epsilon)}{2\epsilon}\,
\left[\pi \mu^2 \xt_{01}^2\right]^{\epsilon}
\\
=&\,
-\frac{3}{4}\,
\frac{S_{\epsilon} }{\epsilon} \left(\frac{\xt_{01}^2 \mu^2}{c_0^2}\right)^{\epsilon}\,
-\frac{\deltas }{4}
+\order{\epsilon}
\, ,
\label{V_a_like_dipole_rap_safe_T}
\end{split}
\end{equation}
identical to the longitudinal case. The leftover finite piece can be evaluated at $\epsilon=0$, and reads
\begin{equation}
    \begin{split}
&\sigma^{\gamma^*}_{T} \Big|_{q\rightarrow g}^{\textrm{reg.}}
=\,
\sigma^{\gamma^*}_{T} \Big|_{q\bar{q}g,\, |a|^2 \textrm{ like}}^{ \textrm{ rap. safe}}
-
\sigma^{\gamma^*}_{T} \Big|_{q\bar{q}g,\, |a|^2 \textrm{ like}}^{\textrm{dipole-like; rap. safe}}
\\
=&
4 N_c \aem \left(\frac{\as \cf}{\pi}\right)
\sum_{f}  e_f^2\;
\int_{0}^{1}
\dd{z}\, \big[z^2+(1\!-\!z)^2\big] 
\\
&\times
\int \frac{\dd[2]{ \xt_0}}{2\pi}
\int \frac{\dd[2]{ \xt_1}}{2\pi}
\int \frac{\dd[2]{ \xt_2}}{2\pi}
\int_0^1 \dd{\xi}\:
\big(-2+
\xi\big)
\\
&\,
\times
\Bigg\{
\frac{\overline Q^2\,\Big[\Kb_{1}\big(Q X^{(a)}_{012}\big)\Big]^2}{{X^{(a)}_{012}}^2}
\left[ z(1-z) \frac{\xt_{0+2;1}^2}{\xt_{20}^2}
\right.
\\
&\left.
- (1-\xi)z (1-z+\xi z) \frac{(\xt_{20}\vdot\xt_{21})\,(\xt_{0+2;1}\vdot \xt_{0;1+2})}{\xt_{20}^2\,\xt_{21}^2}\right]
{\textrm{Re}}\left[1\!-\!\tripole\right]
\\
&\, \hspace{3cm}
-
\overline{Q}^2\Big[\Kb_{1}\big(\overline{Q}|\xt_{01}|\big)\Big]^2
\left[\frac{\xt_{20}}{\xt_{20}^2}\vdot\left(\frac{\xt_{20}}{\xt_{20}^2}\!-\!\frac{\xt_{21}}{\xt_{21}^2}\right)\right]
{\textrm{Re}}\left[1\!-\!\dipole\right]
\Bigg\}
+\order{\epsilon}
\, .
\label{sigma_T_qqbarg_a_like_rap_safe_finite_leftover}
    \end{split}
\end{equation}

\subsection{\texorpdfstring{Rapidity-sensitive terms: $\eta^-$ regulator}{Rapidity-sensitive terms: eta- regulator}}

With the $\eta^-$ regulator, we follow the same implementation as in the longitudinal case: the integrals $\mathcal{I}^{jm}\!\left(a\right)$ and $\mathcal{I}^{jm}\!\left(b\right)$ are modified by a factor $[\Kt^2]^{-\eta/2}$ in the integrand, and the factor $[2zq^+\nu_B^-]^\eta\xi^\eta$ is included in the integration measure.
The plus-distribution term is then the same as in Eq.~\eqref{sigma_T_qqbarg_a_like_plus_prescr_4}, whereas we have to be more careful when calculating the $\eta$ pole term.
As in the longitudinal case~\cite{Altinoluk:2025tms}, there is an ambiguity for the gluons crossing the shockwave as the momentum $\Kt$ is not conserved in the eikonal scattering off the target.
We follow the regularization of the longitudinal calculation and apply the symmetric choice 
\begin{align}
\left[\frac{2k_2^+ \nu_B^-}{\kt_{2,\textrm{ bef.}}^2}\right]^{\frac{\eta}{2}} \, 
\left[\frac{2k_2^+ \nu_B^-}{\kt_{2,\textrm{ aft.}}^2}\right]^{\frac{\eta}{2}}
\sim &\,
 \frac{\left[2k_2^+ \nu_B^-\right]^{\eta}}{
\left[\Kt^2_{\textrm{ bef.}}\right]^{\frac{\eta}{2}}
 \left[\Kt^2_{\textrm{ aft.}}\right]^{\frac{\eta}{2}}
 }
 \, .
 \label{k_min_rap_reg_def_qqbarg}
\end{align}
The functions~\eqref{def_int_Jmj_a_alike} and \eqref{def_int_Jmj_b_alike} are then modified to:
\begin{align}
\mathcal{I}_\eta^{jm}\!\left(a\right)
=& \,
\mu^{2\epsilon}\,
\int \frac{\dd[2-2\epsilon]{\Pt}}{(2\pi)^{2-2\epsilon}}\; \int \frac{\dd[2-2\epsilon]{\Kt}}{(2\pi)^{2-2\epsilon}}\;
\frac{\Kt^m\,\Pt^j\:   e^{i\Kt\vdot \xt_{20}}\:
e^{i\Pt\vdot (\xt_{01} +\xi \xt_{20})}}{ \big[\Pt^2+z(1\!-\!z){Q}^2\big] \left\{\Kt^2 + \frac{\xi(1\!-\!\xi)}{(1\!-\!z)} \big[\Pt^2+z(1\!-\!z){Q}^2\big]\right\}
\big[\Kt^2\big]^{\frac{\eta}{2}}
}
\, ,
\label{def_int_Jmj_a_alike_eta_minus}
\\
\begin{split}
\mathcal{I}_\eta^{jm}\!\left(b\right)
=& 
\mu^{2\epsilon}\,
\int \frac{\dd[2-2\epsilon]{\Pt}}{(2\pi)^{2-2\epsilon}}\; \int \frac{\dd[2-2\epsilon]{\Kt}}{(2\pi)^{2-2\epsilon}}\;
\frac{\Kt^m\:   e^{i\Kt\vdot \xt_{21}}\:
}{\big[\Pt^2+z(1\!-\!\xi)\big(1\!-\!z(1\!-\!\xi)\big){Q}^2\big]}\:
e^{i\Pt\vdot \frac{
[(1\!-\!z)\xt_{01} -z\xi \xt_{20}]
}{(1\!-\!z\!+\!z\xi)}}
\\
&\, \times\,
\frac{\Pt^j}{\left\{\Kt^2 + \frac{\xi(1\!-\!z)}{(1\!-\!\xi)[1\!-\!z\!+\!z\xi]^2} 
\big[\Pt^2+z(1\!-\!\xi)\big(1\!-\!z(1\!-\!\xi)\big){Q}^2\big]
\right\}
\big[\Kt^2\big]^{\frac{\eta}{2}}
}.    
\end{split}
\label{def_int_Jmj_b_alike_eta_minus}
\end{align}
As only the pole term is modified (not the plus-distribution term or the rapdity safe terms), for a general $\eta$ the integrals 
\eqref{def_int_Jmj_a_alike_eta_minus} and \eqref{def_int_Jmj_b_alike_eta_minus}
need to be evaluated only at $\xi =0$:
\begin{align}
\mathcal{I}_\eta^{jm}\!\left(a\right)
\Big|_{\xi=0}
= &\,
-\frac{2^{-\eta}}{(2\pi)^2}\,
\frac{\Gamma \qty(1\!-\!\epsilon -\frac{\eta}{2})}{\Gamma\qty(1+ \frac{\eta}{2})}
\,
\frac{\xt_{01}^j}{|\xt_{01}|}\,\overline{Q}\,
\left(\frac{2\pi^2\mu^2|\xt_{01}|}{\overline{Q}}\right)^{\epsilon}
\Kb_{1-\epsilon}\left(\overline{Q}|\xt_{01}|\right)\,
\frac{ \xt_{20}^m}{\left(\xt_{20}^2\right)^{1-\epsilon - \frac{\eta}{2}}},
\label{Jmj_a_xi0_eta_minus}
\\
\mathcal{I}_\eta^{jm}\!\left(b\right)
\Big|_{\xi=0}
= &\,
-\frac{2^{-\eta}}{(2\pi)^2}\,
\frac{\Gamma \qty(1\!-\!\epsilon -\frac{\eta}{2})}{\Gamma\qty(1+ \frac{\eta}{2})}
\,
\frac{\xt_{01}^j}{|\xt_{01}|}\,\overline{Q}\,
\left(\frac{2\pi^2\mu^2|\xt_{01}|}{\overline{Q}}\right)^{\epsilon}
\Kb_{1-\epsilon}\left(\overline{Q}|\xt_{01}|\right)\,
\frac{ \xt_{21}^m}{\left(\xt_{21}^2\right)^{1-\epsilon- \frac{\eta}{2}}}
\, ,
\label{Jmj_b_xi0_eta_minus}
\end{align}
which leads to the expression
\begin{equation}
    \begin{split}
&\sigma^{\gamma^*}_{T} \Big|_{q\bar{q}g,\, |a|^2 \textrm{ like}}^{ \eta \textrm{ pole};\, \eta-}
=\, 4 N_c \aem
\sum_{f}  e_f^2\;
\int_{0}^{1}
\dd{z}
\int \frac{\dd[2-2\epsilon]{\xt_0}}{2\pi} \int \frac{\dd[2-2\epsilon]{\xt_1}}{2\pi}
\\
&\times
\overline{Q}^2\, 
{\cal P}_T(z)\,
\left(\frac{(2\pi)^2\mu^2\xt_{01}^2}{\overline{Q}^2}\right)^{\epsilon}
\left[\Kb_{1-\epsilon}\qty(\overline{Q}|\xt_{01}|)\right]^2
\\
& \times
\frac{2\as \cf}{\pi}\,
\frac{1}{\eta}\left[\frac{2z q^+\nu_B^-}{4}\right]^{\eta}
\qty[\frac{\Gamma(1\!-\!\epsilon\!-\!\frac{\eta}{2})}{\Gamma(1\!+\!\frac{\eta}{2})}]^2\,
\pi^{2\epsilon}
\mu^{2\epsilon}
\\
&\, \times\,
\int \frac{\dd[2-2\epsilon]{ \xt_2}}{2\pi}
\left[\frac{\xt_{20}}{\left(\xt_{20}^2\right)^{1-\epsilon-\frac{\eta}{2}}}\vdot\left(\frac{\xt_{20}}{\left(\xt_{20}^2\right)^{1-\epsilon-\frac{\eta}{2}}}\!-\!\frac{\xt_{21}}{\left(\xt_{21}^2\right)^{1-\epsilon-\frac{\eta}{2}}}\right)\right]
{\textrm{Re}}\left[1-\!\tripole\right]
\, .
\label{sigma_T_qqbarg_a_like_eta_pole_minus}
    \end{split}
\end{equation}
We will again extract the UV-divergence with the decomposition as in the $\eta^+$-regulator case, see Eqs.~\eqref{spilt_tripole} and \eqref{eq:qqg_etaplus_pole_decomposition}:
\begin{align}
\label{eq:qqg_etaminus_pole_decomposition}
\sigma^{\gamma^*}_{T} \Big|_{q\bar{q}g,\, |a|^2 \textrm{ like}}^{\eta \textrm{ pole};\, \eta-}
=&\,
\sigma^{\gamma^*}_{T} \Big|_{q\bar{q}g,\, |a|^2 \textrm{ like}}^{\textrm{dipole-like } \eta \textrm{ pole};\, \eta-}
+
\sigma^{\gamma^*}_{T} \Big|_{q\bar{q}g,\, |a|^2 \textrm{ like}}^{\textrm{BK-like } \eta \textrm{ pole};\, \eta-}
\, ,
\end{align}
where
\begin{equation}
    \begin{split}
\sigma^{\gamma^*}_{T} \Big|_{q\bar{q}g,\, |a|^2 \textrm{ like}}^{\textrm{dipole-like } \eta \textrm{ pole};\, \eta-}
=&\, 4 N_c \aem
\sum_{f}  e_f^2\;
\int_{0}^{1}
\dd{z}
\int \frac{\dd[2-2\epsilon]{\xt_0}}{2\pi} \int \frac{\dd[2-2\epsilon]{\xt_1}}{2\pi}\,
\\
&\times
\overline{Q}^2\, 
{\cal P}_T(z)
\,
\left(\frac{(2\pi)^2\mu^2\xt_{01}^2}{\overline{Q}^2}\right)^{\epsilon}
\left[\Kb_{1-\epsilon}\qty(\overline{Q}|\xt_{01}|)\right]^2
\\
&\times
\left(\frac{\as \cf}{\pi}\right)\,
\widetilde{\cal V}^T_{|a|^2,\textrm{ pole; }\eta-}\;
{\textrm{Re}}\left[1\!-\! \dipole\right].
\label{sigma_T_qqbarg_a_like_dipole_eta_pole_minus}
    \end{split}
\end{equation}
We thus obtain a dipole-like term of the form~\eqref{sigma_T_qqbarg_a_like_dipole_eta_pole_minus} with the loop factor
\begin{equation}
    \begin{split}
\widetilde{\cal V}^T_{|a|^2,\textrm{ pole; }\eta-}
=&\,
\frac{2}{\eta}
\left[\frac{2z q^+\nu_B^-}{4}\right]^{\eta}\,
\frac{\Gamma\left(1\!-\!\epsilon\!-\!\frac{\eta}{2}\right)^2}{ \Gamma\left(1\!+\!\frac{\eta}{2}\right)^2}\,\, \pi^{2\epsilon}
\mu^{2\epsilon}
\\
&\times
\int \frac{\dd[2-2\epsilon]{\xt_2}}{2\pi}
\left[\frac{\xt_{20}}{\left(\xt_{20}^2\right)^{1-\epsilon-\frac{\eta}{2}}}\vdot\left(\frac{\xt_{20}}{\left(\xt_{20}^2\right)^{1-\epsilon-\frac{\eta}{2}}}\!-\!\frac{\xt_{21}}{\left(\xt_{21}^2\right)^{1-\epsilon-\frac{\eta}{2}}}\right)\right]
\\
=&\,
-\frac{1}{\eta}
\left[\frac{2z q^+\nu_B^-\xt_{01}^2}{4}\right]^{\eta}\,
\frac{\Gamma(-\epsilon\!-\!\eta)}{\Gamma(1\!+\!\eta)}\,
\left[\pi \mu^2 \xt_{01}^2\right]^{\epsilon}
\\
=&\,
\frac{\Gamma(1\!-\!\epsilon)}{\epsilon}\, 
\left[\pi \mu^2 \xt_{01}^2\right]^{\epsilon}
\left\{
\frac{1}{\eta}
+
\log\left(\frac{2z q^+\nu_B^-\xt_{01}^2}{c_0^2}\right)
-\frac{1}{\epsilon}
+\Psi(1)-\Psi(1\!-\!\epsilon)
+\order{\eta}
\right\}
\\
=&\,
\frac{\Gamma(1\!-\!\epsilon)}{\epsilon}\, 
\left[\pi \mu^2 \xt_{01}^2\right]^{\epsilon}
\left[
\frac{1}{\eta}
+
\log\left(\frac{2z q^+\nu_B^-\xt_{01}^2}{c_0^2}\right)
\right]
-\frac{S_{\epsilon} }{\epsilon^2} \left(\frac{\xt_{01}^2 \mu^2}{c_0^2}\right)^{\epsilon}
\\
&\,
+\frac{\pi^2}{12}
+\order{\epsilon}+\order{\eta f(\epsilon)}
\, ,\label{V_a_like_dipole_eta_pole_minus_T_exact}
    \end{split}
\end{equation}
which again agrees with the longitudinal case. Similarly, the BK-like term is given by
\begin{equation}
    \begin{split}
&\sigma^{\gamma^*}_{T} \Big|_{q\bar{q}g,\, |a|^2 \textrm{ like}}^{\textrm{BK-like } \eta \textrm{ pole};\, \eta-}
=\, 4 N_c \aem
\sum_{f}  e_f^2\;
\int_{0}^{1}
\dd{z}
\int \frac{\dd[2-2\epsilon]{\xt_0}}{2\pi} \int \frac{\dd[2-2\epsilon]{\xt_1}}{2\pi}
\\
&\times
\overline{Q}^2\, 
{\cal P}_T(z)\,
\left(\frac{(2\pi)^2\mu^2\xt_{01}^2}{\overline{Q}^2}\right)^{\epsilon}
\left[\Kb_{1-\epsilon}\qty(\overline{Q}|\xt_{01}|)\right]^2
\\
& \times
\frac{2\as \cf}{\pi}\,
\frac{1}{\eta}\left[\frac{2z q^+\nu_B^-}{4}\right]^{\eta}
\qty[\frac{\Gamma(1\!-\!\epsilon\!-\!\frac{\eta}{2})}{\Gamma(1\!+\!\frac{\eta}{2})}]^2\,
\pi^{2\epsilon}
\mu^{2\epsilon}
\\
&\, \times\,
\int \frac{\dd[2-2\epsilon]{ \xt_2}}{2\pi}
\left[\frac{\xt_{20}}{\left(\xt_{20}^2\right)^{1-\epsilon-\frac{\eta}{2}}}\vdot\left(\frac{\xt_{20}}{\left(\xt_{20}^2\right)^{1-\epsilon-\frac{\eta}{2}}}\!-\!\frac{\xt_{21}}{\left(\xt_{21}^2\right)^{1-\epsilon-\frac{\eta}{2}}}\right)\right]
{\textrm{Re}}\left[\dipole\!-\!\tripole\right]
\, .
\label{sigma_T_qqbarg_a_like_BK_eta_pole_minus_2}
    \end{split}
\end{equation}
The last two lines are identical to the longitudinal case~\cite{Altinoluk:2025tms}. Expanding the prefactor in $\eta$, we get
\begin{equation}
 \frac{1}{\eta} \qty[
 \frac{2zq^+\nu_B^-}{4}
 ]^{\eta}\,
 \frac{ \Gamma(1\!-\!\epsilon\!-\!\frac{\eta}{2})^2}{\Gamma(1\!+\!\frac{\eta}{2})^2}
=\Gamma(1\!-\!\epsilon)^2\qty{\frac{1}{\eta}+\log(\frac{2zq^+\nu_B^-}{c_0^2})+\Psi(1)-\Psi(1\!-\!\epsilon)+\order{\eta}}   .
\end{equation}

\subsection{\texorpdfstring{Results for the $\bar q \to g$ contributions}{Results for the qbar to g contributions}}

The $|b|^2$-like contribution in Eq.~\eqref{sigma_T_qqbarg_3} is treated in the same way, using the change of variables 
\begin{align}
    k_0^+ &=z q^+,
    &
    k_1^+ &= (1\!-\!\xi)(1\!-\!z) q^+,
    &
    k_2^+&=\xi (1\!-\!z) q^+,
\end{align}
for which 
\begin{equation}
 {\cal K}_{(b)}= 
{\cal P}_T(z) \big[4(1\!-\!\xi)+2(1\!-\!\deltas\epsilon)\xi^2\big]   
\end{equation}
 and $X_{012}\mapsto X_{012}^{(b)}$ with
\begin{equation}
{X_{012}^{(b)}}^2
=
z(1\!-\!z)(1\!-\!\xi)\xt_{01}^2
+(1\!-\!z)^2\xi(1\!-\!\xi)\xt_{21}^2
+z(1\!-\!z)\xi \xt_{20}^2
\, .
\label{def_X012_qbar2g_T}
\end{equation}
One finds the rapidity-safe UV-subtracted contribution
\begin{equation}
    \begin{split}
&\sigma^{\gamma^*}_{T} \Big|_{\bar q\rightarrow g}^{\textrm{reg.}}
=\,
4 N_c \aem \left(\frac{\as \cf}{\pi}\right)
\sum_{f}  e_f^2\;
\int_{0}^{1}
\dd{z}\, \big[z^2+(1\!-\!z)^2\big] 
\\
&\times
\int \frac{\dd[2]{ \xt_0}}{2\pi}
\int \frac{\dd[2]{ \xt_1}}{2\pi}
\int \frac{\dd[2]{ \xt_2}}{2\pi}
\int_0^1 \dd{\xi}\:
\big(-2+
\xi\big)
\\
&\,
\times
\Bigg\{
\frac{\overline Q^2\,\Big[\Kb_{1}\big(Q X^{(b)}_{012}\big)\Big]^2}{{X^{(b)}_{012}}^2}
\left[ z(1-z) \frac{\xt_{0;1+2}^2}{\xt_{21}^2}
\right.
\\
&\left.
- (1-\xi)(1-z) (z+\xi (1-z)) \frac{(\xt_{20}\vdot\xt_{21})\,(\xt_{0+2;1}\vdot \xt_{0;1+2})}{\xt_{20}^2\,\xt_{21}^2}\right]
{\textrm{Re}}\left[1\!-\!\tripole\right]
\\
&\, \hspace{3cm}
-
\overline{Q}^2\Big[\Kb_{1}\big(\overline{Q}|\xt_{01}|\big)\Big]^2
\left[\frac{\xt_{21}}{\xt_{21}^2}\vdot\left(\frac{\xt_{21}}{\xt_{21}^2}\!-\!\frac{\xt_{20}}{\xt_{20}^2}\right)\right]
{\textrm{Re}}\left[1\!-\!\dipole\right]
\Bigg\}
+\order{\epsilon}
\, ,
\label{sigma_T_qqbarg_b_like_rap_safe_finite_leftover}
    \end{split}
\end{equation}
with the dipole-like UV factor $\widetilde{\cal V}_{|b|^2,\textrm{rap. safe}}^T=\widetilde{\cal V}_{|a|^2,\textrm{rap. safe}}^T$, and the scheme-independent plus-distribution contribution
\begin{equation}
    \begin{split}
\sigma^{\gamma^*}_{T} \Big|_{\bar q\rightarrow g}^{\textrm{+ distr.}}
=&\,
4 N_c \aem
\sum_{f}  e_f^2\;
\int_{0}^{1}
\dd{z}\,  \big[z^2+(1\!-\!z)^2\big]
\int \frac{\dd[2]{\xt_0}}{2\pi} \int \frac{\dd[2]{\xt_1}}{2\pi}\;
\\
&\times
\frac{2\as \cf}{\pi}\!\!\int \frac{\dd[2]{\xt_2}}{2\pi}\:
{\textrm{Re}}\left[1-\tripole\right]
\\
&\times
\int_0^1 \frac{\dd{\xi}}{(\xi)_+}\,
\frac{\overline Q^2\,\Big[\Kb_{1}\big(Q X^{(b)}_{012}\big)\Big]^2}{{X^{(b)}_{012}}^2}
\left[ z(1-z) \frac{\xt_{0;1+2}^2}{\xt_{21}^2}
\right.
\\
&\left.
- (1-\xi)(1-z) (z+\xi (1-z)) \frac{(\xt_{20}\vdot\xt_{21})\,(\xt_{0+2;1}\vdot \xt_{0;1+2})}{\xt_{20}^2\,\xt_{21}^2}\right]
\\
&
+\order{\epsilon}
\, ,
\label{sigma_T_qqbarg_b_like_plus_prescr_4}
    \end{split}
\end{equation}
Additionally, the $\eta$-pole terms are now given by:
\begin{align}
\widetilde{\cal V}_{|b|^2,\textrm{ pole; }\eta+}^T
=&\,
\left[\frac{1}{\eta}
+
\log\left(\frac{(1\!-\!z) q^+}{\nu_B^+}\right)
\right]
\frac{\Gamma(1\!-\!\epsilon)}{\epsilon}\,
\left[\pi \mu^2 \xt_{01}^2\right]^{\epsilon}
+O(\eta)
\, ,
\\
\widetilde{\cal V}_{|b|^2,\textrm{ pole; }\eta-}^T
=&\,
\frac{\Gamma(1\!-\!\epsilon)}{\epsilon}\,
\left[\pi \mu^2 \xt_{01}^2\right]^{\epsilon}
\left\{
\frac{1}{\eta}
+
\log\left(\frac{2(1\!-\!z) q^+\nu_B^-\xt_{01}^2}{c_0^2}\right)
\right.
\nonumber\\
&\hspace{4cm}\left.
-\frac{1}{\epsilon}
+\Psi(1)-\Psi(1\!-\!\epsilon)
+\order{\eta}
\right\}
\, .
\end{align}
The corresponding BK-like contributions follow from the corresponding quark-emission expressions by exchanging $z\leftrightarrow 1-z$ and $\boldsymbol{x}_0\leftrightarrow\boldsymbol{x}_1$. For the $\eta^+$ regulator, we obtain
\begin{equation}
\begin{split}
\left.\sigma_T^{\gamma^*}\right|_{q\bar qg,\,|b|^2\,\mathrm{like}}^{\mathrm{BK-like}\ \eta\ \mathrm{pole};\,\eta^+}
=&\,4N_c\alpha_{\mathrm{em}}\sum_f e_f^2
\int_0^1\!\mathrm{d}z
\int\frac{\mathrm{d}^{2-2\epsilon}\boldsymbol{x}_0}{2\pi}
\int\frac{\mathrm{d}^{2-2\epsilon}\boldsymbol{x}_1}{2\pi}
\\
&\times\overline Q^2\,{\cal P}_T(z)
\left(\frac{(2\pi)^2\mu^2\boldsymbol{x}_{01}^{2}}{\overline Q^2}\right)^\epsilon
\left[K_{1-\epsilon}(\overline Q|\boldsymbol{x}_{01}|)\right]^2
\\
&\times\frac{2\alpha_s C_F}{\pi}\frac1\eta
\left[\frac{(1-z)q^+}{\nu_B^+}\right]^\eta
\Gamma(1-\epsilon)^2\pi^{2\epsilon}\mu^{2\epsilon}
\\
&\times\int\frac{\mathrm{d}^{2-2\epsilon}\boldsymbol{x}_2}{2\pi}
\left[\frac{\boldsymbol{x}_{21}}{(\boldsymbol{x}_{21}^2)^{1-\epsilon}}
\cdot\left(
\frac{\boldsymbol{x}_{21}}{(\boldsymbol{x}_{21}^2)^{1-\epsilon}}
-\frac{\boldsymbol{x}_{20}}{(\boldsymbol{x}_{20}^2)^{1-\epsilon}}
\right)\right]
\operatorname{Re}[S_{01}-S_{012}]\,.
\end{split}
\label{eq:BK_like_b_eta_plus}
\end{equation}
For the $\eta^-$ regulator, the analogous contribution is
\begin{equation}
\begin{split}
\left.\sigma_T^{\gamma^*}\right|_{q\bar qg,\,|b|^2\,\mathrm{like}}^{\mathrm{BK-like}\ \eta\ \mathrm{pole};\,\eta^-}
=&\,4N_c\alpha_{\mathrm{em}}\sum_f e_f^2
\int_0^1\!\mathrm{d}z
\int\frac{\mathrm{d}^{2-2\epsilon}\boldsymbol{x}_0}{2\pi}
\int\frac{\mathrm{d}^{2-2\epsilon}\boldsymbol{x}_1}{2\pi}
\\
&
\hspace{-1.7cm}
\times\overline Q^2\,{\cal P}_T(z)
\left(\frac{(2\pi)^2\mu^2\boldsymbol{x}_{01}^{2}}{\overline Q^2}\right)^\epsilon
\left[K_{1-\epsilon}(\overline Q|\boldsymbol{x}_{01}|)\right]^2
\\
&
\hspace{-1.7cm}
\times\frac{2\alpha_s C_F}{\pi}\frac1\eta
\left[\frac{2(1-z)q^+\nu_B^-}{4}\right]^\eta
\left[\frac{\Gamma(1-\epsilon-\eta/2)}{\Gamma(1+\eta/2)}\right]^2
\pi^{2\epsilon}\mu^{2\epsilon}
\\
&
\hspace{-1.7cm}\times\int\frac{\mathrm{d}^{2-2\epsilon}\boldsymbol{x}_2}{2\pi}
\left[\frac{\boldsymbol{x}_{21}}{(\boldsymbol{x}_{21}^2)^{1-\epsilon-\eta/2}}
\cdot\left(
\frac{\boldsymbol{x}_{21}}{(\boldsymbol{x}_{21}^2)^{1-\epsilon-\eta/2}}
-\frac{\boldsymbol{x}_{20}}{(\boldsymbol{x}_{20}^2)^{1-\epsilon-\eta/2}}
\right)\right]
\operatorname{Re}[S_{01}-S_{012}]\,.
\end{split}
\label{eq:BK_like_b_eta_minus}
\end{equation}
Adding the quark and antiquark emission contributions gives the squared dipole-emission kernel at the level of the rapidity pole, in agreement with the subtraction kernels that will be discussed in Sec.\ref{subsec:Rapidity_sub_for_dipole}.

\subsection{Non-soft contribution}
\label{sec:non_soft}

The last term in Eq.~\eqref{sigma_T_qqbarg_3}, coming from $\Sigma_T^{\textrm{n.s.}}$ in Eq.~\eqref{Sigma_T_split}, gathers the interference terms not included in the $|a|^2$- and $|b|^2$-like contributions, as well as all the terms involving instantaneous quark or antiquark exchanges. It has no rapidity, UV or collinear divergence, and is symmetric under the exchange of the quark and the antiquark. Using the identities
\begin{align}
\mathcal{I}\!\left(a\right)
=&\,
\frac{Q}{(2\pi)^2}\,
\frac{\Kb_1\big(QX_{012}\big)}{X_{012}}\,
\frac{k_1^+(k_0^+\!+\!k_2^+)}{(q^+)^2}
+\order{\epsilon}
\, ,
\label{J_a_D4}
\\
\mathcal{I}\!\left(b\right)
=&\,
\frac{Q}{(2\pi)^2}\,
\frac{\Kb_1\big(QX_{012}\big)}{X_{012}}\,
\frac{k_0^+(k_1^+\!+\!k_2^+)}{(q^+)^2}
+\order{\epsilon}
\, ,
\label{J_b_D4}
\end{align}
as well as Eqs.~\eqref{Ijma} and \eqref{Ijmb} we find:
\begin{equation}
    \Sigma_T^{\textrm{n.s.}} = 
    \frac{Q^2\,\Big[\Kb_{1}\big(Q X_{012}\big)\Big]^2}{(2\pi)^4\,X_{012}^2}\;
{\cal G}_T,
\end{equation}
where
\begin{equation}
    \begin{split}
{\cal G}_T
=&\,
\frac{2z_2^2\big( (z_0+z_2)^2+(z_1+z_2)^2\big)}{ (z_0+z_2)^2 (z_1+z_2)^2}
\Bigg[z_0 z_1(1-z_1)(1-z_0) \frac{(\xt_{20}\vdot\xt_{21})\,(\xt_{0+2;1} \vdot \xt_{0;1+2})}{\xt_{20}^2\,\xt_{21}^2}
+z_0^2z_1^2\Bigg]
\\
&
+\frac{4z_0z_1z_2^2(z_0\!-\!z_1)^2}{ (z_0+z_2) (z_1+z_2)}\,
\frac{\xt_{20}^2\,\xt_{21}^2-(\xt_{20}\vdot\xt_{21})^2}{\xt_{20}^2\,\xt_{21}^2}
\\
&
-4z_0z_1^2 z_2 (1-z_1)
\qty[\frac{z_0z_1}{  (z_0+z_2)^2}+\frac{z_0+z_2}{z_1+z_2}]
\frac{\xt_{20}\vdot \xt_{0+2;1}}{\xt_{20}^2}
\\
&
+4z_0^2 z_1z_2 (1-z_0)
\qty[\frac{z_0z_1}{(z_1+z_2)^2}+\frac{z_1+z_2}{z_0+z_2}]
\frac{\xt_{21}\vdot \xt_{0;1+2}}{\xt_{21}^2}
\, ,
\label{def_G_T}
    \end{split}
\end{equation}
and we have defined the momentum fractions $z_i\equiv k_i^+/q^+$.
The non-soft term in the $q \bar q g$ contribution can then be written as
\begin{equation}
    \begin{split}
\sigma^{\gamma^*}_{T} \Big|_{q\bar{q}g}^{\textrm{n.s.}}
=&\, 4 N_c \aem \left(\frac{\as \cf}{\pi}\right)
\sum_{f}  e_f^2\,
\int_{0}^{1} \dd{z_0} \int_{0}^{1}  \dd{z_1}
\int_{0}^{1}
\frac{\dd{z_2}}{z_2}\; \delta(z_0\!+\!z_1\!+\!z_2\!-\!1)
\\
&\times
\int \frac{\dd[2]{\xt_0}}{2\pi} \int \frac{\dd[2]{\xt_1}}{2\pi} \int \frac{\dd[2]{\xt_2}}{2\pi}\:
{\textrm{Re}}\left[1-\tripole\right]\;
\frac{Q^2\,\Big[\Kb_{1}\big(Q X_{012}\big)\Big]^2}{2\,X_{012}^2}\;
{\cal G}_T
\, .
\label{sigma_T_qqbarg_non_soft}
    \end{split}
\end{equation}
Since ${\cal G}_T$ is proportional to $z_2$, there is no rapidity divergence in Eq.~\eqref{sigma_T_qqbarg_non_soft}. Moreover, each term is integrable for $\xt_2\mapsto\xt_0$ and $\xt_2\mapsto\xt_1$, and exponentially suppressed for $|\xt_2|\rightarrow \infty$ at finite $z_2$.

\subsection{Total dipole-like contribution}

Since the dipole-like loop factors extracted from the $q\bar{q}g$ contribution are identical to the longitudinal case~\cite{Altinoluk:2025tms}, their sum $\widetilde{\cal V}_{q\bar{q}g,\textrm{ UV}}^T$ is the same as in Ref.~\cite{Altinoluk:2025tms} for each of the $\eta^+$, $\eta^-$ and pure rapidity regulators.
Summing the $|a|^2$- and $|b|^2$-like contributions, one finds for the $\eta^+$ regulator
\begin{equation}
\begin{split}
\widetilde{\cal V}_{q\bar{q}g,\textrm{ UV; }\eta+}^T
=&\,
\frac{\Gamma(1\!-\!\epsilon)}{\epsilon_{\textrm{UV}}}
\qty[\pi \mu^2 \xt_{01}^2]^\epsilon
\qty{\frac{1}{\eta}\qty[\frac{zq^+}{\nu_B^+}]^{\eta}+\frac{1}{\eta}\qty[\frac{(1\!-\!z)q^+}{\nu_B^+}]^{\eta}-\frac{1}{2}\big(3+\deltas\epsilon\big)}
\\
=&\,
2\left[ \frac{1}{\eta}
+\log\left(\frac{ \sqrt{z(1\!-\!z)} q^+}{\nu_B^+}\right)\right]
\frac{\Gamma(1\!-\!\epsilon)}{\epsilon}
\qty[\pi \mu^2 \xt_{01}^2]^\epsilon
\\
&
-\frac{3}{2}
\frac{S_{\epsilon} }{\epsilon} \left(\frac{\xt_{01}^2 \mu^2}{c_0^2}\right)^{\epsilon}\,
-\frac{\deltas }{2}
+\order{\epsilon}
+\order{\eta f(\epsilon)}
\, ,
\end{split}
\end{equation}
and for the $\eta^-$ regulator
\begin{equation}
\begin{split}
\widetilde{\cal V}_{q\bar{q}g,\textrm{ UV; }\eta-}^T
=&\,
\frac{\Gamma(1\!-\!\epsilon)}{\epsilon}
\qty[\pi \mu^2 \xt_{01}^2]^\epsilon
\Bigg\{\frac{2}{\eta}-\frac{2}{\epsilon}
+2\log\qty(\frac{2\sqrt{z(1\!-\!z)}\,q^+\nu_B^-\xt_{01}^2}{c_0^2})
\\
&\hspace{3cm}
+2\big[\Psi(1)-\Psi(1\!-\!\epsilon)\big]
-\frac{3}{2}-\frac{\deltas\epsilon}{2}
\Bigg\}
+\order{\eta}
\, .
\end{split}
\end{equation}
Moreover, these dipole-like terms multiply the same LO transverse photon wave function at finite $\epsilon$ as the $q\bar{q}$ contribution~\eqref{sigma_T_qqbar_1}. Then, thanks to the result~\eqref{VT_equals_VL} for the loop factor in the $q\bar{q}$ contribution, we obtain the total dipole-like NLO factor for transverse photon
\begin{equation}
    \begin{split}
\widetilde{\cal V}^{T}_{\textrm{dipole}}
=&\,
\widetilde{\cal V}^{T}\bigg|^{\eta\pm}
+
\widetilde{\cal V}_{q\bar{q}g,\textrm{ UV; }\eta\pm}^T
=
\widetilde{\cal V}^{T}\bigg|^{\textrm{pure rap. reg.}}
+
\widetilde{\cal V}_{q\bar{q}g,\textrm{ UV; pure rap. reg.}}^T
\\
=&\,
\frac{1}{2} \left[ \log\left(\frac{z}{1\!-\!z}\right)\right]^2
-\frac{\pi^2}{6}
+\frac{5}{2}
  +\order{\epsilon}+\order{\eta f(\epsilon)}
=
\widetilde{\cal V}^{L}_{\textrm{dipole}}
\label{VT_dipole}
 \, ,
    \end{split}
\end{equation}
which is independent of the rapidity regulator, UV and rapidity finite, and identical to the result obtained with the $k^+$ cut-off in Ref.~\cite{Beuf:2017bpd}.

\subsection{Rapidity subtraction for the dipole operator}
\label{subsec:Rapidity_sub_for_dipole}

After combining the dipole-like contributions, the remaining rapidity divergences are contained in the BK-like terms given in Eqs.~\eqref{sigma_T_qqbarg_a_like_BK_eta_pole_plus_2}, \eqref{sigma_T_qqbarg_a_like_BK_eta_pole_minus_2}, \eqref{eq:BK_like_b_eta_plus}, and \eqref{eq:BK_like_b_eta_minus}. Summing the quark- and antiquark-emission contributions, the coefficient of the rapidity pole is proportional to the squared dipole-emission kernel, as in the longitudinal case~\cite{Altinoluk:2025tms}. These divergences can therefore be absorbed into the dipole operator appearing in the LO cross section in Eq.~\eqref{sigma_T_qqbar_1}, keeping its full $\epsilon$ dependence. Explicitly, the renormalization is implemented through the following counterterms:
\begin{equation}
    \begin{split}
\dipole \Big|^{\eta +}_{\textrm{sub.}}
\equiv &\,
\dipole \Big|^{\eta +}_{\textrm{unsub.}} 
-
\frac{1}{\eta}\, \left(\frac{\nu^+}{\nu_B^+}\right)^{\eta} \frac{2\as \cf}{\pi}\,
\Gamma(1\!-\!\epsilon)^2\, \pi^{2\epsilon}
\mu^{2\epsilon}\,
\\
&\times
\int \frac{\dd[2-2\epsilon]{\xt_2}}{2\pi}
\left[\frac{\xt_{20}}{(\xt_{20}^2)^{1-\epsilon}}\!-\!\frac{\xt_{21}}{(\xt_{21}^2)^{1-\epsilon}}\right]^2
\left[\dipole \!-\!\tripole\right]
+\order{\as^2}
\label{rap_renorm_dipole_plus_1}
\, ,
    \end{split}
\end{equation}

\begin{equation}
    \begin{split}
\dipole \Big|^{\eta -}_{\textrm{sub.}}
\equiv &\,
\dipole \Big|^{\eta -}_{\textrm{unsub.}} 
-
\frac{1}{\eta}\, \left(\frac{\nu_B^-}{\nu^-}\right)^{\eta} \frac{2\as \cf}{\pi}\,
\Gamma(1\!-\!\epsilon)^2\, \pi^{2\epsilon}
\mu^{2\epsilon}\,
\\
&\times
\int \frac{\dd[2-2\epsilon]{\xt_2}}{2\pi}
\left[\frac{\xt_{20}}{(\xt_{20}^2)^{1-\epsilon}}\!-\!\frac{\xt_{21}}{(\xt_{21}^2)^{1-\epsilon}}\right]^2
\left[\dipole \!-\!\tripole\right]
+\order{\as^2}
\label{rap_renorm_dipole_minus_1}
\, ,
    \end{split}
\end{equation}
and
\begin{equation}
    \begin{split}
\dipole \Big|^{\textrm{pure rap. reg.}}_{\textrm{sub.}}
\equiv &\,
\dipole \Big|^{\textrm{pure rap. reg.}}_{\textrm{unsub.}} 
-
\frac{1}{\eta}\, \left(\frac{\nu_B^-\, \nu^+}{\nu_B^+\, \nu^-}\right)^{\frac{\eta}{2}} \frac{2\as \cf}{\pi}\,
\Gamma(1\!-\!\epsilon)^2\, \pi^{2\epsilon}
\mu^{2\epsilon}\,
\\
&\times
\int \frac{\dd[2-2\epsilon]{\xt_2}}{2\pi}
\left[\frac{\xt_{20}}{(\xt_{20}^2)^{1-\epsilon}}\!-\!\frac{\xt_{21}}{(\xt_{21}^2)^{1-\epsilon}}\right]^2
\left[\dipole \!-\!\tripole\right]
+\order{\as^2}
\label{rap_renorm_dipole_pure_rap_1}
\, .
    \end{split}
\end{equation}
Recall that the unsubtracted operators depend on the scales $\nu_B^{+}$ and/or $\nu_B^{-}$, due to rapidity regularization. By construction, due to the relations \eqref{rap_renorm_dipole_plus_1}, \eqref{rap_renorm_dipole_minus_1} and \eqref{rap_renorm_dipole_pure_rap_1}, that dependence is removed together with the $1/\eta$ pole at the level of the subtracted operators, and replaced by a dependence on the scales $\nu^{+}$ and/or $\nu^{-}$.
This rapidity subtraction or renormalization procedure leads to the standard evolution equations for the subtracted operators:
\begin{equation}
\begin{split}
    \frac{\partial}{\partial \log \nu^+} \dipole \Big|^{\eta +}_{\textrm{sub.}}
    =&
    \frac{\partial}{\partial \log 1/\nu^-} \dipole \Big|^{\eta -}_{\textrm{sub.}}
    =
    \frac{\partial}{\partial y_{(\nu)}}  \dipole \Big|^{\textrm{pure rap. reg.}}_{\textrm{sub.}}
    \\
   = &\,
 -\frac{2\as \cf}{\pi}\,
\Gamma(1\!-\!\epsilon)^2\, \pi^{2\epsilon}
\mu^{2\epsilon}\,
\int \frac{\dd[2-2\epsilon]{\xt_2}}{2\pi}
\\
&\times
\left[\frac{\xt_{20}}{(\xt_{20}^2)^{1-\epsilon}}\!-\!\frac{\xt_{21}}{(\xt_{21}^2)^{1-\epsilon}}\right]^2
\left[\dipole \!-\!\tripole\right]
+O(\eta)+\order{\as^2}
\\
= &\,
-
 \frac{2\as \cf}{\pi}\,
\int \frac{\dd[2]{\xt_2}}{2\pi}\,
\frac{\xt_{01}^2}{\xt_{20}^2\, \xt_{21}^2}\,
\left[\dipole \!-\!\tripole\right]
+O(\epsilon)+O(\eta f(\epsilon))+\order{\as^2}
\label{BK_dipole}
\, ,
\end{split}
\end{equation}
where we have also defined the rapidity variable  $y_{(\nu)}$  in the case of the pure rapidity regulator:
\begin{equation}
y_{(\nu)} \equiv \frac{1}{2}\, \log\left(\frac{\nu^+}{\nu^-}\right) 
\, .
\end{equation}


\section{\texorpdfstring{Final results for $F_T$}{Final results for FT}}
\label{sec:FT_final}

Using rapidity-subtracted operators, all divergences have cancelled, and we can take both the $\eta\mapsto 0$ and the $\epsilon\mapsto 0$ limits. The transverse photon cross section at NLO can be written in the form
\begin{align}
\sigma^{\gamma^*}_{T}
=&\, \sigma^{\gamma^*}_{T} \Big|_{\textrm{dipole}}
+\sigma^{\gamma^*}_{T} \Big|_{q\rightarrow g}
+\sigma^{\gamma^*}_{T} \Big|_{\bar{q}\rightarrow g}
+\sigma^{\gamma^*}_{T} \Big|_{q\bar{q}g}^{\textrm{n.s.}}
+\order{\aem \as^2}
\, .
\label{sigma_T_total_final_1}
\end{align}
The dipole term is given by
\begin{equation}
    \begin{split}
\sigma^{\gamma^*}_{T} \Big|_{\textrm{dipole}}
=&\, 4 N_c \aem
\sum_{f}  e_f^2
\int_{0}^{1} \!\!
\dd{z}
\int\frac{\dd[2]{\xt_0}}{2\pi}
\int\frac{\dd[2]{\xt_1}}{2\pi}
\\
&\, \times\,
\overline{Q}^2\, \big[z^2+(1\!-\!z)^2\big]\,
\left[\Kb_{1}\qty(\overline{Q}|\xt_{01}|)\right]^2
{\textrm{Re}}\left[1-\dipole\right]\Big|_{\textrm{sub.}}\,
\left[1+\frac{\as \cf}{\pi}\,
\widetilde{\cal V}^{T}_{\textrm{dipole}}
\right]
\, ,
\label{sigma_T_dipole_final}
    \end{split}
\end{equation}
with the finite and scheme-independent loop factor given in Eq.~\eqref{VT_dipole}.
The contributions with a gluon emitted from the quark or from the antiquark are decomposed as
\begin{align}
\sigma^{\gamma^*}_{T} \Big|_{q\rightarrow g}
=&\,
\sigma^{\gamma^*}_{T} \Big|_{q\rightarrow g}^{\textrm{reg.}}
+\sigma^{\gamma^*}_{T} \Big|_{q\rightarrow g}^{\textrm{+ distr.}}
+\sigma^{\gamma^*}_{T} \Big|_{q\rightarrow g}^{\textrm{scheme dep.}}
\, ,
\\
\sigma^{\gamma^*}_{T} \Big|_{\bar q\rightarrow g}
=&\,
\sigma^{\gamma^*}_{T} \Big|_{\bar q\rightarrow g}^{\textrm{reg.}}
+\sigma^{\gamma^*}_{T} \Big|_{\bar q\rightarrow g}^{\textrm{+ distr.}}
+\sigma^{\gamma^*}_{T} \Big|_{\bar q\rightarrow g}^{\textrm{scheme dep.}}
\, ,
\end{align}
where the first two terms in each expression are independent of the choice of rapidity regulator, and given in Eqs.~\eqref{sigma_T_qqbarg_a_like_rap_safe_finite_leftover}, \eqref{sigma_T_qqbarg_a_like_plus_prescr_4}, \eqref{sigma_T_qqbarg_b_like_rap_safe_finite_leftover} and \eqref{sigma_T_qqbarg_b_like_plus_prescr_4}.
The scheme-dependent contributions are discussed below.

\subsection{\texorpdfstring{With $\eta^+$ regulator}{With eta+ regulator}}

In the $\eta^+$ scheme, the total scheme-dependent contribution is
\begin{equation}
    \begin{split}
&\sigma^{\gamma^*}_{T} \Big|_{{q}\rightarrow g}^{\textrm{scheme dep.};\, \eta+}
+
\sigma^{\gamma^*}_{T} \Big|_{\bar{q}\rightarrow g}^{\textrm{scheme dep.};\, \eta+}
=\, 4 N_c \aem
\sum_{f}  e_f^2\;
\int_{0}^{1}
\dd{z}
\int \frac{\dd[2]{\xt_0}}{2\pi} \int \frac{\dd[2]{\xt_1}}{2\pi}\,
\\
&\times
\overline{Q}^2\, \big[z^2+(1\!-\!z)^2\big]\,
\left[\Kb_{1}\qty(\overline{Q}|\xt_{01}|)\right]^2
\\
&\hspace{4cm}\times\,
\frac{2\as \cf}{\pi}
\log\left(\frac{q^+\sqrt{z(1\!-\!z)} }{\nu^+}\right)
\int \frac{\dd[2]{\xt_2}}{2\pi}\,
\frac{\xt_{01}^2}{\xt_{20}^2\, \xt_{21}^2}
{\textrm{Re}}\left[\dipole\!-\! \tripole\right]
\, ,
\label{sigma_T_total_scheme_dep_eta_plus_1}
    \end{split}
\end{equation}
where we have used the symmetry of the LO factor under $z\leftrightarrow (1\!-\!z)$.
As in the longitudinal case, the natural choice for the factorization scale is $\nu^+\mapsto\nu_f^+ = {\cal C}\, q^+$, leading to an evolution range $Y_f^{(+)}\sim \log(1/x_{Bj})+\log(Q^2/Q_0^2)$.

\subsection{\texorpdfstring{With $\eta^-$ regulator}{With eta- regulator}}

In the $\eta^-$ scheme, we find similarly:
\begin{equation}
    \begin{split}
& \sigma^{\gamma^*}_{T} \Big|_{q\rightarrow g}^{\textrm{scheme dep.};\, \eta-}
+
\sigma^{\gamma^*}_{T} \Big|_{\bar{q}\rightarrow g}^{\textrm{scheme dep.};\, \eta-}
=\, 4 N_c \aem
\sum_{f}  e_f^2\;
\int_{0}^{1}
\dd{z}
\int \frac{\dd[2]{\xt_0}}{2\pi} \int \frac{\dd[2]{\xt_1}}{2\pi}\,
\\
&\times
\overline{Q}^2\, \big[z^2+(1\!-\!z)^2\big]\,
\left[\Kb_{1}\qty(\overline{Q}|\xt_{01}|)\right]^2
\\
&\, \times\,
\frac{2\as \cf}{\pi}\int \frac{\dd[2]{\xt_2}}{2\pi}
{\textrm{Re}}\left[\dipole\!-\!\tripole\right]\,
\Bigg\{
\frac{\xt_{01}^2}{\xt_{20}^2\, \xt_{21}^2}
\log\left(\frac{2\sqrt{z(1\!-\!z)} q^+\nu^-\, }{Q^2}\right)\,
\\
&
\hspace{3cm}
+\frac{\xt_{01}\cdot \xt_{21}}{\xt_{20}^2\, \xt_{21}^2}
\log\left(\frac{\xt_{20}^2 Q^2}{c_0^2}\right)\,
-
\frac{\xt_{01}\cdot \xt_{20}}{\xt_{20}^2\, \xt_{21}^2}
\log\left(\frac{\xt_{21}^2 Q^2}{c_0^2}\right)
\Bigg\}
\, .
\label{sigma_T_total_scheme_dep_eta_minus_2}
    \end{split}
\end{equation}
With the scale choice $\nu^-\mapsto\nu_f^- = Q^2/(2q^+{\cal C})$, the evolution range is $Y_f^{(-)}\sim \log(1/x_{Bj})$.
As in the longitudinal case, the second and third terms in the bracket cancel the large collinear logarithms of the plus-distribution terms, Eqs.~\eqref{sigma_T_qqbarg_a_like_plus_prescr_4} and \eqref{sigma_T_qqbarg_b_like_plus_prescr_4}, in the regime collinear to the target, and generate instead large logarithms in the anticollinear regimes $\xt_{20}^2\ll \xt_{21}^2\sim \xt_{01}^2 \lesssim 1/Q^2 $ and $\xt_{21}^2\ll \xt_{20}^2\sim \xt_{01}^2 \lesssim 1/Q^2$ in the integrand. Since the operator vanishes in the anticollinear regimes,
$\dipole-\tripole = O(\xt_{20}^2)$ for $\xt_{20} \to 0$ and  $\dipole-\tripole = O(\xt_{21}^2)$ for $\xt_{21} \to 0$, the integral over $\xt_2$ in Eq.~\eqref{sigma_T_total_scheme_dep_eta_minus_2} is finite, and the log enhancement of the integrand is harmless.

\subsection{With pure rapidity regulator}

With the pure rapidity regulator, the scheme-dependent contribution is the average of Eqs.~\eqref{sigma_T_total_scheme_dep_eta_plus_1} and~\eqref{sigma_T_total_scheme_dep_eta_minus_2}:
\begin{equation}
    \begin{split}
&\,
\sigma^{\gamma^*}_{T} \Big|_{q\rightarrow g}^{\textrm{scheme dep.};\, \textrm{pure rap. reg.}}
+
\sigma^{\gamma^*}_{T} \Big|_{\bar{q}\rightarrow g}^{\textrm{scheme dep.};\, \textrm{pure rap. reg.}}
\\
=&\, 4 N_c \aem
\sum_{f}  e_f^2\;
\int_{0}^{1}
\dd{z}
\int \frac{\dd[2]{\xt_0}}{2\pi} \int \frac{\dd[2]{\xt_1}}{2\pi}\,
\\
&\times
\overline{Q}^2\, \big[z^2+(1\!-\!z)^2\big]\,
\left[\Kb_{1}\qty(\overline{Q}|\xt_{01}|)\right]^2
\frac{2\as \cf}{\pi}\int \frac{\dd[2]{\xt_2}}{2\pi}
{\textrm{Re}}\left[\dipole\!-\!\tripole\right]\,
\\
&\, \times\,
 \bigg[\frac{1}{2}\log\left(\frac{2z(1\!-\!z)(q^+)^2\nu^-}{Q^2\, \nu^+}\right)\,
\frac{\xt_{01}^2}{\xt_{20}^2\, \xt_{21}^2}
\\
&\hspace{2cm}
+
\frac{1}{2}\log\left(\frac{\xt_{20}^2 Q^2 }{c_0^2}\right)\,
\frac{\xt_{01}\cdot \xt_{21}}{\xt_{20}^2\, \xt_{21}^2}
-
\frac{1}{2}\log\left(\frac{\xt_{21}^2 Q^2 }{c_0^2}\right)\,
\frac{\xt_{01}\cdot \xt_{20}}{\xt_{20}^2\, \xt_{21}^2}
\bigg]
\, .
\label{sigma_T_total_scheme_dep_pure_rap_reg_1}
    \end{split}
\end{equation}

\subsection{With cut-off in $k^+$}

With the $k^+$ cut-off, the scheme-dependent contributions read
\begin{equation}
    \begin{split}
\sigma^{\gamma^*}_{T} \Big|_{q\rightarrow g}^{\textrm{scheme dep.\: cut-off}}
=&\, 4 N_c \aem
\sum_{f}  e_f^2\;
\int_{0}^{1}
\dd{z}
\int \frac{\dd[2]{\xt_0}}{2\pi} \int \frac{\dd[2]{\xt_1}}{2\pi}\,
\\
&\times
\overline{Q}^2\, \big[z^2+(1\!-\!z)^2\big]\,
\left[\Kb_{1}\qty(\overline{Q}|\xt_{01}|)\right]^2
\\
&\, \times\,
\frac{2\as \cf}{\pi}
\int^{1}_{\frac{k^+_{\min}}{z q^+}} \frac{d\xi}{\xi}
\int \frac{\dd[2]{\xt_2}}{2\pi}
\left[\frac{\xt_{20}}{\xt_{20}^2}\vdot\left(\frac{\xt_{20}}{\xt_{20}^2}\!-\!\frac{\xt_{21}}{\xt_{21}^2}\right)\right]
{\textrm{Re}}\left[ \dipole \!-\! \tripole\right]
\, ,
\label{sigma_T_q2g_scheme_dep_cut-off_1}
    \end{split}
\end{equation}
and
\begin{equation}
    \begin{split}
\sigma^{\gamma^*}_{T} \Big|_{\bar q\rightarrow g}^{\textrm{scheme dep.\: cut-off}}
=&\, 4 N_c \aem
\sum_{f}  e_f^2\;
\int_{0}^{1}
\dd{z}
\int \frac{\dd[2]{\xt_0}}{2\pi} \int \frac{\dd[2]{\xt_1}}{2\pi}\,
\\
&\times
\overline{Q}^2\, \big[z^2+(1\!-\!z)^2\big]\,
\left[\Kb_{1}\qty(\overline{Q}|\xt_{01}|)\right]^2
\\
&\, \times\,
\frac{2\as \cf}{\pi}
\int^{1}_{\frac{k^+_{\min}}{(1-z) q^+}} \frac{d\xi}{\xi}
\int \frac{\dd[2]{\xt_2}}{2\pi}
\left[
-
\frac{\xt_{21}}{\xt_{21}^2}\vdot\left(\frac{\xt_{20}}{\xt_{20}^2}\!-\!\frac{\xt_{21}}{\xt_{21}^2}\right)\right]
{\textrm{Re}}\left[ \dipole \!-\! \tripole\right]
\, ,
\label{sigma_T_q2g_scheme_dep_cut-off_2}
    \end{split}
\end{equation}
in agreement with the structure of the results of Ref.~\cite{Beuf:2017bpd}.

\subsection{Scheme-dependence of the dipole amplitude}

While we have found that the NLO expressions for the cross section contain scheme-dependent terms,
the value of the cross section cannot depend on regularization procedures.
This can be true only if the dipole amplitude in different regulator schemes can be related to each other through scheme transformations.
Indeed, by comparing scheme-dependent terms in $\eta^+$ and $\eta^-$ regulators, we find that they can be reproduced with the following identification:
\begin{equation}
\begin{split}
\dipole \Big|^{\eta +}_{\textrm{sub.}}
= 
&\dipole \Big|^{\eta -}_{\textrm{sub.}}
-
\frac{2\as C_F}{\pi} \int \frac{\dd[2]{\xt_2}}{2\pi}
    \frac{\xt_{01}^2}{\xt_{20}^2 \xt_{21}^2}
    \qty[ \dipole - \tripole   ]
    \\
&    \times 
    \qty[
    \log( \frac{2\xt_{01}^2 \nu^- \nu^+}{c_0^2} )    
+\frac{\xt_{01}\cdot \xt_{21}}{\xt_{01}^2}
\log\left(\frac{\xt_{20}^2}{ \xt_{01}^2}\right)\,
-
\frac{\xt_{01}\cdot \xt_{20}}{\xt_{01}^2}
\log\left(\frac{\xt_{21}^2 }{\xt_{01}^2}\right)
    ] 
    +
    \order{\as^2}
    .
\end{split}
\end{equation}
Similarly, the relation to the rapidity regulator scheme is given by: 
\begin{equation}
\dipole \Big|^{\textrm{pure rap. reg.}}_{\textrm{sub.}} 
= \frac{1}{2} \qty[\dipole \Big|^{\eta +}_{\textrm{sub.}}+\dipole \Big|^{\eta -}_{\textrm{sub.}}]   \, ,
\end{equation}
and the results for the cutoff regulator are recovered by replacing $\nu^+ \mapsto \kmin^+$ for the $\eta^+$ regulator.

Comparing to the longitudinal polarization case~\cite{Altinoluk:2025tms}, we see that the results in the different schemes can be recovered with the scheme transformations of the dipole amplitude given above.
This is expected: the results for different schemes should be connected to each other through the scheme dependence of the renormalized quantities, regardless of the process.
Recovering the same scheme dependence in both longitudinal and transverse DIS works as a cross-check of our results.


\section{Conclusions\label{sec:conclu}}

In this work, we have calculated the NLO corrections in the dipole picture to the transverse DIS structure function $F_T$ with three different rapidity regulators, corresponding to the projectile momentum ($k^+$), target momentum ($k^-$), and rapidity.
This work is an extension of our previous work for the longitudinal structure function $F_L$~\cite{Altinoluk:2025tms}, and the combined results also complete the calculation of the $F_2 = F_T + F_L$ structure function.
Our results are completely finite and free of divergences, with the rapidity divergence absorbed into the renormalization of the dipole amplitude, and can be used in NLO numerical analyses of the structure functions at small $x$.

Compared to the longitudinal polarization, additional complications arise for the transverse case due to the more complicated Lorentz structure of the transverse photon polarization vectors.
An interesting observation of our results is that the NLO corrections to the $\gamma^*_T \to q \bar q$ wave function in the mixed space can be written in the factorized form $\text{LO} \times \left[1+\frac{\as \cf}{2\pi}\,
\widetilde{\cal V}
\right]$, where $\widetilde{\cal V}$ depends on the rapidity regulator but does not depend on the photon polarization.
We note that this factorized form, along with its polarization independence, only appears after Fourier transforming the transverse momenta to the mixed space.
A similar result was found before using the cutoff regulator~\cite{Beuf:2016wdz} which we have now shown to extend to the other regulators considered in this work.

Many of the observations that applied to the longitudinal case~\cite{Altinoluk:2025tms} are also valid for the transverse polarization.
For example, the different regulators correspond to a different evolution variable, and also introduce additional scheme-dependent components that can have an effect on the collinear and anticollinear logarithms in the cross section.
Additionally, we have found that the scheme dependence between the different regulators is exactly the same as for the longitudinal structure function, which provides a nontrivial crosscheck of the universality of the low $x$ resummation including gluon saturation effects.

With the analytical expressions of the NLO DIS structure functions with these different regulators now available, it will be interesting to consider the numerical consequences of the additional scheme-dependent terms and their importance in the different domains of $Q^2$ and $x$.
Additionally, it will be important to understand better the role of the different regulators for a wider range of processes.
Especially interesting is the case of the $k^-$ regulator, as similar implementations~\cite{Liu:2020mpy,Liu:2022ijp,Kang:2019ysm,Mukherjee:2023snp} have been shown to mimic the behavior of the kinematic constraint that has been found to be crucial for consistency with the TMD factorization~\cite{Taels:2022tza,Altinoluk:2024vgg,Caucal:2022ulg,Caucal:2024nsb}.
Finally, the calculation of the NLO BK/JIMWLK evolution with these different regulators would help us understand the instabilities found using the cutoff regulator~\cite{Lappi:2015fma,Lappi:2016fmu}, with recent work~\cite{Boussarie:2025mzh,Boussarie:2025bpq} pointing out the potential of the $k^-$ regulator in solving these instabilities.


\acknowledgments
TA is supported in part by the National Science Centre (Poland) under the research Grant No. 2023/50/E/ST2/00133
(SONATA BIS 13). GB is supported in part by the National Science Centre (Poland) under the research
Grant No. 2020/38/E/ST2/00122 (SONATA BIS 10). 
J.P. is supported by the UPSaclay STAR $\varphi$ programme that has received funding from the European Union's COFUND action, a part of the Marie Sklodowska-Curie Actions Program within the European Commission MSCA framework, UPSaclay STAR $\varphi$ Grant Agreement ID: 101216532, co-funded by the European Union. Views and opinions expressed are however those of the author(s) only and do not necessarily reflect those of the European Union or European Research Executive Agency. Neither the European Union nor the REA can be held responsible for them.

\appendix

\section{Cancellation of the additional Dirac structure}
\label{app:NT_cancellation}

In this appendix, we discuss the coefficient ${\cal N}^T$ of the additional Dirac structure introduced in Eq. \eqref{NLO_qqbar_LFWF_T}. Only the vertex correction diagrams $1$ and $2$ contribute to this coefficient. Under the exchange of the quark and antiquark, $z\leftrightarrow (1-z)$ and $\Pt\to-\Pt$, the contributions from these two diagrams are related by 
\begin{equation}
{\cal N}_2^T(z)=-{\cal N}_1^T(1-z)\, , 
\qquad 
{\cal N}^T={\cal N}_1^T(z)-{\cal N}_1^T(1-z)
\, . 
\end{equation}
Therefore, to show that $\mathcal{N}^T$ vanishes, it is sufficient to demonstrate that $\mathcal N_1^T$ is symmetric under the exchange $z\leftrightarrow (1-z)$. 

The vanishing of ${\cal N}^T$ was demonstrated in Ref. \cite{Beuf:2016wdz} using a $k^+$ cutoff regulator. In the present calculation, the same argument applies to $\eta^+$ regulator, which does not depend on the transverse loop momentum. Let us first recall this result before considering the transverse-momentum-dependent rapidity regulators. The longitudinal integral contributing to ${\cal N}_1^T$ is convergent in the limit $\xi\to 0$. Following Ref. \cite{Beuf:2016wdz}, and keeping the dependence on $D_s=4-2\deltas\epsilon$, we obtain
\begin{equation}
\begin{split}
{\cal N}_1^T\big|_{\eta^+}
=&\,-\frac{3}{2}\Gamma(\epsilon)
\qty(\frac{\overline{Q}^2}{4\pi\mu^2})^{-\epsilon}
+\frac{3}{2}\qty(\frac{\Pt^2+\overline{Q}^2}{\Pt^2})
\log\qty(\frac{\Pt^2+\overline{Q}^2}{\overline{Q}^2})
-\frac{7+\deltas}{2}+\order{\epsilon}
\, .
\end{split}
\label{app:NT_unregulated}
\end{equation}
For $\deltas=1$, this result agrees with the calculation performed using a $k^+$ cutoff regulator in Ref. \cite{Beuf:2016wdz}. Since $\overline{Q}^2=z(1-z)Q^2$, the expression is symmetric under $z\leftrightarrow (1-z)$, and hence ${\cal N}^T$ vanishes for $\eta^+$ regulator. 

Let us now focus on the $\eta^-$ regulator. As discussed in Sec.~\ref{sec:gamma_T_qqbar}, this regulator depends on the transverse momentum of the emitted gluon and must therefore be kept inside the transverse integrals. To determine the terms that can give a finite contribution after integration over $\xi$ and removal of the rapidity regulator, it is sufficient to evaluate the transverse integrals in the limit $\xi\to 0$. In this limit, the regulator factor reduces to $[\Kt^2]^{-\eta}$, while $\Delta_2\to\overline{Q}^2$ and $\Lt\to-\Pt$. In addition to the scalar integral $\mathcal A_0^\eta$ introduced in Eq. \eqref{A0_eta_L}, the tensor reduction involves the vector integral  
\begin{equation}
{\cal T}_{\eta}^i
\equiv 4\pi\mu^{2\epsilon}
\int\frac{\dd[2-2\epsilon]{\Kt}}{(2\pi)^{2-2\epsilon}}
\frac{\Kt^i}{\qty[\Kt^2]^\eta
\qty[(\Kt-\Pt)^2+\overline{Q}^2]}
\, .
\label{app:NT_vector_tadpole}
\end{equation}
The corresponding scalar integral is $\mathcal A_0^\eta(-\Pt, \overline{Q}^2)$, as defined in Eq. \eqref{A0_eta_L}. In the absence of the transverse-momentum-dependent regulator, a shift of the loop momentum gives 
\begin{equation}
\frac{\Pt^i}{\Pt^2}{\cal T}_{\eta=0}^i
=\mathcal A_0(-\Pt,\overline{Q}^2)
=\mathcal A_0(\overline{Q}^2)
\, .
\label{app:NT_unregulated_tadpoles}
\end{equation}
For the $\eta^-$ regulator, however, the relation between the scalar and vector integrals is modified by the transverse-momentum dependence of the regulator as discussed in Sec.~\ref{sec:vertex_T} and Appendix \ref{app:integrals}. 

For non-zero $\eta$, the transverse-momentum dependence of the regulator modifies the relation between the scalar and vector integrals. To determine the resulting contribution to ${\cal N}_1^T$, we consider the terms proportional to $1/\xi$ in the projections of the numerator contributions ${\rm I}$-${\rm IV}$ onto additional Dirac structure $(\Pt\vdot\boldsymbol\varepsilon_\lambda)\overline{u}(0)\gamma^+v(1)/q^+$. Using the notation of Sec. \ref{sec:vertex_T}, we obtain 
\begin{align}
{\cal J}_{1,{\rm N}}^{T,({\rm I})}\Big|_{1/\xi}
=&\,\frac{4-(D_s-2)}{z\xi}(1-z)
\frac{\Pt^i}{\Pt^2}{\cal T}_\eta^i 
\, ,
\nonumber \\
{\cal J}_{1,{\rm N}}^{T,({\rm II})}\Big|_{1/\xi}
=&\,\frac{4-(D_s-2)}{\xi}
\frac{\Pt^i}{\Pt^2}{\cal T}_\eta^i
\, ,
\nonumber\\
{\cal J}_{1,{\rm N}}^{T,({\rm III})}\Big|_{1/\xi}
=&\,0
\, ,
\nonumber \\
{\cal J}_{1,{\rm N}}^{T,({\rm IV})}\Big|_{1/\xi}
=&\,\frac{1}{z\xi}\qty[
(D_s-2)\frac{\Pt^i}{\Pt^2}{\cal T}_\eta^i
-4\mathcal A_0^\eta(-\Pt,\overline{Q}^2)]
\, .
\label{app:NT_sensitive_terms}
\end{align}
Here, the subscript ${\rm N}$ denotes the projection onto the additional Dirac structure associated with ${\cal N}_1^T$, while superscripts ${\rm I}$-${\rm IV}$ label the individual numerator contributions. The sum of these contributions is independent of $D_s$ and reads
\begin{equation}
{\cal J}_{1,{\rm N}}^{T,({\rm I})}\Big|_{1/\xi}
+
{\cal J}_{1,{\rm N}}^{T,({\rm II})}\Big|_{1/\xi}
+
{\cal J}_{1,{\rm N}}^{T,({\rm III})}\Big|_{1/\xi}
+
{\cal J}_{1,{\rm N}}^{T,({\rm IV})}\Big|_{1/\xi}
=\frac{4}{z\xi}\qty[
\frac{\Pt^i}{\Pt^2}{\cal T}_\eta^i
-\mathcal A_0^\eta(-\Pt,\overline{Q}^2)]
\, ,
\label{app:NT_sensitive_sum}
\end{equation}
Including the overall factor $-z(1-\xi)/2$ from Eq. \eqref{def_V1T_N1T} and the $\eta^-$ regulator, the additional contribution that survives the removal of the rapidity regulator is given by 
\begin{equation}
\delta{\cal N}_1^T
=-2\lim_{\eta\to0}
\int_0^1\frac{\dd{\xi}}{\xi}
\qty[2\xi zq^+\nu_B^-]^\eta
\qty[
\frac{\Pt^i}{\Pt^2}{\cal T}_\eta^i
-\mathcal A_0^\eta(-\Pt,\overline{Q}^2)]
\, .
\label{app:NT_regulator_contribution}
\end{equation}
In obtaining this expression, we have evaluated the transverse integrals at $\xi=0$, keeping the $\xi$ dependence of the rapidity regulator in the longitudinal integration. The regulator-dependent corrections to the remaining  terms, which are integrable as $\xi\to 0$, vanish when $\eta\to 0$ at fixed $\epsilon$.  

The difference between the transverse integrals appearing in Eq. \eqref{app:NT_regulator_contribution} can be evaluated using Feynman parametrization. We obtain
\begin{equation}
\begin{split}
\frac{\Pt^i}{\Pt^2}{\cal T}_\eta^i
-\mathcal A_0^\eta(-\Pt,\overline{Q}^2)
&=4\pi\mu^{2\epsilon}
\int\frac{\dd[2-2\epsilon]{\Kt}}{(2\pi)^{2-2\epsilon}} \bigg(\frac{\Pt\vdot\Kt}{\Pt^2}-1\bigg)
\frac{1}
{\qty[\Kt^2]^\eta
\qty[(\Kt-\Pt)^2+\overline{Q}^2]}
\\
&=-(4\pi\mu^2)^\epsilon
\frac{\Gamma(\epsilon+\eta)}{\Gamma(\eta)}
\int_0^1\dd{u}\,u^\eta
\qty[(1-u)(\overline{Q}^2+u\Pt^2)]^{-\epsilon-\eta}
\\
&=-\eta(4\pi\mu^2)^\epsilon\Gamma(\epsilon)
\int_0^1\dd{u}\,
\qty[(1-u)(\overline{Q}^2+u\Pt^2)]^{-\epsilon}
+\order{\eta^2 f(\epsilon)}
\, .
\end{split}
\label{app:NT_parameter_integral}
\end{equation}
Here, the expansion in $\eta$ is performed at fixed $\epsilon$, following the regularization prescription adopted throughout the calculation. Since the longitudinal integration produces a factor $1/\eta$, the term proportional to $\eta$ in Eq. \eqref{app:NT_parameter_integral} gives a finite contribution when rapidity regulator is removed. We thus obtain
\begin{equation}
\delta{\cal N}_1^T
=2(4\pi\mu^2)^\epsilon\Gamma(\epsilon)
\int_0^1\dd{u}\,
\qty[(1-u)(\overline{Q}^2+u\Pt^2)]^{-\epsilon}
\, .
\label{app:NT_regulator_shift}
\end{equation}
Expanding the remaining integral in $\epsilon$, we obtain 
\begin{equation}
\begin{split}
\delta{\cal N}_1^T
=&\,2\Gamma(\epsilon)
\qty(\frac{\overline{Q}^2}{4\pi\mu^2})^{-\epsilon}
+4
-2\qty(\frac{\Pt^2+\overline{Q}^2}{\Pt^2})
\log\qty(\frac{\Pt^2+\overline{Q}^2}{\overline{Q}^2})
+\order{\epsilon}
\, .
\end{split}
\label{app:NT_regulator_shift_expanded}
\end{equation}
Both the result obtained with the $\eta^+$ regulator in Eq. \eqref{app:NT_unregulated} and the additional contribution in Eq. \eqref{app:NT_regulator_shift_expanded} depend on $z$ only through $\overline{Q}^2=z(1-z)Q^2$ and $\Pt^2$, and are therefore symmetric under the exchange $z\leftrightarrow 1-z$. Since the contributions of diagrams $1$ and $2$ are related by ${\cal N}_2^T(z)=-{\cal N}_1^T(1-z)$, the symmetry under $z\leftrightarrow 1-z$ implies that 
\begin{equation}
\begin{split}
{\cal N}^T
=&\,\qty[
{\cal N}_1^T\big|_{\eta^+}(z)
-{\cal N}_1^T\big|_{\eta^+}(1-z)]
+\qty[
\delta{\cal N}_1^T(z)
-\delta{\cal N}_1^T(1-z)]
=\order{\epsilon}
\, .
\end{split}
\label{app:NT_cancellation_result}
\end{equation}

The pure rapidity regulator can be treated in the same way. Its transverse-momentum-dependent factor contains the power $[\Kt^2]^{-\eta/2}$ rather than $[\Kt^2]^{-\eta}$. Accordingly, the additional contribution to an individual vertex diagram is one half of Eq. \eqref{app:NT_regulator_shift}, and it is again symmetric under quark-antiquark exchange. The additional Dirac structure thus vanishes in the four-dimensional limit for all three rapidity regularization prescriptions.

\section{Loop integrals}
\label{app:integrals}

\subsection{\texorpdfstring{Tadpole integral with the $\eta^-$ regulator}{Tadpole integral with the eta- regulator}}

The modified tadpole integral~\eqref{A0_eta} can be computed using Schwinger parameters:
\begin{equation}
\begin{split}
\mathcal{A}_0^{\eta}(\Delta)
=&\,
\frac{4\pi\mu^{2\epsilon}}{\Gamma(\eta)}
\int_0^{+\infty}\dd{\sigma}\,\sigma^{\eta-1}
\int_0^{+\infty}\dd{\tau}\,e^{-\tau\Delta}
\int \frac{\dd[2-2\epsilon]{\Kt}}{(2\pi)^{2-2\epsilon}}\,
e^{-(\tau+\sigma)\Kt^2}
\\
=&\,
\frac{\qty[4\pi\mu^2]^{\epsilon}}{\Gamma(\eta)}
\int_0^{+\infty}\dd{\sigma}\,\sigma^{\eta-1}
\int_0^{+\infty}\dd{\tau}\,e^{-\tau\Delta}\,(\tau+\sigma)^{\epsilon-1}
\, .
\end{split}
\end{equation}
Changing variables to $t=\tau+\sigma$ and $s=\sigma/t$, one obtains
\begin{equation}
\begin{split}
\mathcal{A}_0^{\eta}(\Delta)
=&\,
\frac{\qty[4\pi\mu^2]^{\epsilon}}{\Gamma(\eta)}
\int_0^1\dd{s}\,s^{\eta-1}
\int_0^{+\infty}\dd{t}\,t^{-1+\epsilon+\eta}\,e^{-t(1-s)\Delta}
\\
=&\,
\frac{\Gamma(\epsilon\!+\!\eta)}{\Gamma(\eta)}
\qty[\frac{\Delta}{4\pi\mu^2}]^{-\epsilon}\Delta^{-\eta}
\int_0^1\dd{s}\,s^{\eta-1}(1\!-\!s)^{-\epsilon-\eta}
\\
=&\,
\frac{\Gamma(\epsilon\!+\!\eta)\,\Gamma(1\!-\!\epsilon\!-\!\eta)}{\Gamma(1\!-\!\epsilon)}\;
\Delta^{-\eta}\qty[\frac{\Delta}{4\pi\mu^2}]^{-\epsilon}
\, .
\end{split}
\end{equation}
Expanding around $\eta=0$ at fixed $\epsilon$,
\begin{equation}
\frac{1}{\eta}\,\Delta^{\eta}\,\mathcal{A}_0^{\eta}(\Delta)
=
\Gamma(\epsilon)\qty[\frac{\Delta}{4\pi\mu^2}]^{-\epsilon}
\qty{\frac{1}{\eta}+\Psi(\epsilon)-\Psi(1\!-\!\epsilon)+\order{\eta}}
\, ,
\end{equation}
which leads to Eq.~\eqref{V1T_A0D2_eta_minus}.

\subsection{Momentum routing with the \texorpdfstring{$\eta^-$}{eta-} regulator}

Let us derive Eq.~\eqref{Delta_A0_eta}. Since the difference $\delta\mathcal{A}_0^{\eta}$ vanishes for $\eta=0$ by shift of the loop momentum, and is UV and IR finite, it is sufficient to expand the integrand to first order in $\eta$, and to take $\epsilon=0$:
\begin{equation}
\delta\mathcal{A}_0^{\eta}
=
-\frac{\eta}{\pi}
\int \dd[2]{\Kt}\,
\log\big(\Kt^2\big)
\qty[\frac{1}{(\Kt\!+\!\Lt)^2+\Delta}-\frac{1}{\Kt^2+\Delta}]
+\order{\eta^2}+\order{\eta\,\epsilon}
\, .
\end{equation}
Shifting $\Kt\mapsto\Kt-\Lt$ in the first term, and using the angular average
$\int_0^{2\pi}\frac{\dd{\phi}}{2\pi}\log\big((\Kt\!-\!\Lt)^2\big)=\log\big(\max(\Kt^2,\Lt^2)\big)$, one finds
\begin{equation}
\delta\mathcal{A}_0^{\eta}
=
-\eta
\int_0^{\Lt^2} \dd{t}\,
\frac{\log\big(\Lt^2/t\big)}{t+\Delta}
+\order{\eta^2}+\order{\eta\,\epsilon}
=
\eta\, \textrm{Li}_2\qty(-\frac{\Lt^2}{\Delta})
+\order{\eta^2}+\order{\eta\,\epsilon}
\, .
\end{equation}

The detailed derivations for the $\mathcal{B}_0$ terms are identical to the longitudinal case, see Appendix~A of Ref.~\cite{Altinoluk:2025tms}.

\section{Fourier transforms}
\label{app:FT}

In this appendix, we derive the Fourier transforms~\eqref{FTj_log_combination} and~\eqref{FTj_eta_pole_combination}, with the notation~\eqref{def_FTj}.

\subsection{Logarithmic and rational terms}

From the results of Ref.~\cite{Beuf:2016wdz}, one has
\begin{align}
&\textrm{FT}^j\qty[\log\qty(\frac{\Pt^2\!+\!\overline{Q}^2}{\overline{Q}^2})]
\nonumber\\
&=
i\,\rt^j\qty(\frac{\overline{Q}}{2\pi|\rt|})^{1-\epsilon}
\qty{
\Kb_{1-\epsilon}\big(\overline{Q}|\rt|\big)\qty[-\frac{1}{2}\log\qty(\frac{\rt^2\overline{Q}^2}{c_0^2})]
+\frac{1}{|\rt|\overline{Q}}\Kb_0\big(\overline{Q}|\rt|\big)
+\order{\epsilon}}
\, ,
\\
&\textrm{FT}^j\qty[\qty(\frac{\Pt^2\!+\!\overline{Q}^2}{\Pt^2})\log\qty(\frac{\Pt^2\!+\!\overline{Q}^2}{\overline{Q}^2})]
\nonumber\\
&=
2i\,\rt^j\qty(\frac{\overline{Q}}{2\pi|\rt|})^{1-\epsilon}
\qty{
\frac{1}{|\rt|\overline{Q}}\Kb_0\big(\overline{Q}|\rt|\big)
+\order{\epsilon}}
\, ,
\end{align}
from which Eq.~\eqref{FTj_log_combination} follows, since $(\overline{Q}^2-\Pt^2)/\Pt^2 = (\Pt^2+\overline{Q}^2)/\Pt^2-2$.
Moreover, using the Schwinger parametrization and a Gaussian integration,
\begin{equation}
\begin{split}
\textrm{FT}^j\qty[\frac{\Pt^2\!+\!\overline{Q}^2}{\Pt^2}]
=&\,
\int \frac{\dd[2-2\epsilon]{\Pt}}{(2\pi)^{2-2\epsilon}}\;
\frac{\Pt^j}{\Pt^2}\;e^{i\Pt\vdot\rt}
\\
=&\,
\frac{i\,\rt^j}{2}\,\frac{1}{(4\pi)^{1-\epsilon}}
\int_0^{+\infty}\dd{\tau}\,\tau^{-2+\epsilon}\,e^{-\frac{\rt^2}{4\tau}}
=
\frac{i}{2}\,\frac{\rt^j}{\qty[\pi\rt^2]^{1-\epsilon}}\,\Gamma(1\!-\!\epsilon)
\, .
\end{split}
\label{FTj_rational}
\end{equation}

\subsection{Terms with the incomplete Beta function}

Let us define
\begin{equation}
I^j_{\alpha,\beta}
\equiv
\int \frac{\dd[2-2\epsilon]{\Pt}}{(2\pi)^{2-2\epsilon}}\;
\frac{\Pt^j\; e^{i\Pt\vdot\rt}}{(\Pt^2)^\alpha\qty[\Pt^2\!+\!\overline{Q}^2]^\beta}\;
\qty(\frac{\Pt^2}{\Pt^2\!+\!\overline{Q}^2})^{\epsilon}
\text{B}\qty(\frac{\Pt^2}{\Pt^2 + \overline Q^2};-\epsilon,-\epsilon)
\, .
\end{equation}
Using the integral representation~\cite{Altinoluk:2025tms}
$x^\epsilon \text{B}(x;-\epsilon,-\epsilon) = \int_0^1 \dd{y}\, y^{-1-\epsilon}(1-xy)^{-1-\epsilon}$,
one has
\begin{equation}
I^j_{\alpha,\beta}
=
\int_0^1\dd{y}\,y^{-1-\epsilon}
\int \frac{\dd[2-2\epsilon]{\Pt}}{(2\pi)^{2-2\epsilon}}\;
\frac{\Pt^j\; e^{i\Pt\vdot\rt}}{\qty[\Pt^2(1\!-\!y)+\overline{Q}^2]^{1+\epsilon}}\;
\frac{\qty[\Pt^2\!+\!\overline{Q}^2]^{1+\epsilon}}{(\Pt^2)^\alpha\qty[\Pt^2\!+\!\overline{Q}^2]^\beta}
\, .
\end{equation}
The two Fourier transforms needed are
\begin{equation}
\textrm{FT}^j\qty[\frac{(\Pt^2)^\epsilon}{(\Pt^2\!+\!\overline{Q}^2)^{2\epsilon}}\,\text{B}]=I^j_{0,1+\epsilon}
\, ,
\qquad
\textrm{FT}^j\qty[\frac{\overline{Q}^2}{\Pt^2}\,\frac{(\Pt^2)^\epsilon}{(\Pt^2\!+\!\overline{Q}^2)^{2\epsilon}}\,\text{B}]=\overline{Q}^2\,I^j_{1,1+\epsilon}
\, ,
\end{equation}
where $\text{B}$ stands for $\text{B}\big(\Pt^2/(\Pt^2+\overline{Q}^2);-\epsilon,-\epsilon\big)$.

Let us first consider the calculation of $I^j_{0,1+\epsilon}$.  After Schwinger parametrization and Gaussian integration over $\Pt$, one finds
\begin{equation}
\begin{split}
I^j_{0,1+\epsilon}
=&\,
\frac{i\,\rt^j}{2}\,\frac{1}{(4\pi)^{1-\epsilon}\,\Gamma(1\!+\!\epsilon)}
\int_0^1\dd{y}\,y^{-1-\epsilon}(1\!-\!y)^{-1-\epsilon}
\int_0^{+\infty}\dd{\tau}\,\tau^{-2+2\epsilon}\,
e^{-\frac{\tau\overline{Q}^2}{(1-y)}-\frac{\rt^2}{4\tau}}
\\
=&\,
\frac{i\,\rt^j}{(4\pi)^{1-\epsilon}\,\Gamma(1\!+\!\epsilon)}
\qty(\frac{|\rt|}{2\overline{Q}})^{-1+2\epsilon}
\int_0^1\dd{y}\,y^{-1-\epsilon}(1\!-\!y)^{-\frac{3}{2}}\,
\Kb_{1-2\epsilon}\qty(\frac{\overline{Q}|\rt|}{\sqrt{1-y}})
\, .
\end{split}
\end{equation}
With the change of variable $w=1/(1-y)$, this becomes
\begin{equation}
I^j_{0,1+\epsilon}
=
\frac{i\,\rt^j}{(4\pi)^{1-\epsilon}\,\Gamma(1\!+\!\epsilon)}
\qty(\frac{|\rt|}{2\overline{Q}})^{-1+2\epsilon}
\int_1^{+\infty}\dd{w}\,(w\!-\!1)^{-1-\epsilon}\,w^{\frac{1}{2}+\epsilon}\,
\Kb_{1-2\epsilon}\big(\overline{Q}|\rt|\sqrt{w}\big)
\, .
\end{equation}
Writing $w^{\frac{1}{2}+\epsilon}=w^{-\frac{1}{2}+\epsilon}\big[(w-1)+1\big]$ and using the integral~\cite{MR2360010}
\begin{equation}
\int_1^{+\infty}\dd{x}\,x^{-\frac{\nu}{2}}(x\!-\!1)^{\mu-1}\,\Kb_\nu(a\sqrt{x})
=
\Gamma(\mu)\qty(\frac{a}{2})^{-\mu}\Kb_{\nu-\mu}(a)
\, ,
\qquad \Re(a)>0,\ \Re(\mu)>0,
\label{GR_integral}
\end{equation}
with $\nu=1-2\epsilon$ and $\mu=1-\epsilon$ or $\mu=-\epsilon$ (the latter case being understood by analytic continuation from $\epsilon<0$), we obtain
\begin{equation}
\begin{split}
I^j_{0,1+\epsilon}
=&\,
\frac{i\,\rt^j}{(4\pi)^{1-\epsilon}\,\Gamma(1\!+\!\epsilon)}
\qty(\frac{\rt^2}{4})^{-1+2\epsilon}
\Bigg\{
\Gamma(1\!-\!\epsilon)\qty(\frac{\overline{Q}|\rt|}{2})^{-\epsilon}\Kb_{-\epsilon}\big(\overline{Q}|\rt|\big)
\\
&\hspace{4.5cm}
+\Gamma(-\epsilon)\qty(\frac{\overline{Q}|\rt|}{2})^{1-\epsilon}\Kb_{1-\epsilon}\big(\overline{Q}|\rt|\big)
\Bigg\}
\, .
\end{split}
\label{I0_result}
\end{equation}

We can now focus on the calculation of $\overline{Q}^2 I^j_{1,1+\epsilon}$. With two Schwinger parameters, one finds
\begin{equation}
\begin{split}
\overline{Q}^2 I^j_{1,1+\epsilon}
=&\,
\frac{i}{2}\,\frac{\rt^j\,\overline{Q}^2}{(4\pi)^{1-\epsilon}\,\Gamma(1\!+\!\epsilon)}
\int_0^1\dd{y}\,y^{-1-\epsilon}(1\!-\!y)^{-1-\epsilon}
\\
&\times
\int_0^{+\infty}\dd{\tau}\,\tau^{\epsilon}\,e^{-\frac{\tau\overline{Q}^2}{(1-y)}}
\int_0^{+\infty}\dd{\sigma}\,(\tau\!+\!\sigma)^{-2+\epsilon}\,e^{-\frac{\rt^2}{4(\tau+\sigma)}}
\, .
\end{split}
\end{equation}
Changing variables to $s=\tau/(\tau+\sigma)$, the $\sigma$ integral becomes
\begin{equation}
\begin{split}
\int_0^{+\infty}\dd{\sigma}\,(\tau\!+\!\sigma)^{-2+\epsilon}\,e^{-\frac{\rt^2}{4(\tau+\sigma)}}
=&\,
\tau^{-1+\epsilon}\int_0^1\dd{s}\,s^{-\epsilon}\,e^{-\frac{s\rt^2}{4\tau}}
\\
=&\,
\tau^{-1+\epsilon}\qty{
\Gamma(1\!-\!\epsilon)\qty(\frac{\rt^2}{4\tau})^{-1+\epsilon}
-\int_1^{+\infty}\dd{s}\,s^{-\epsilon}\,e^{-\frac{s\rt^2}{4\tau}}
}
\, .
\end{split}
\end{equation}
In the first term, the $\tau$ and $y$ integrals are elementary, using $\int_0^1\dd{y}\,y^{-1-\epsilon}=-1/\epsilon$. In the second term, the $\tau$ integral gives a Bessel function, and the $y$ and $s$ integrals can be performed successively with the change of variable $w=1/(1-y)$ and the integral~\eqref{GR_integral}, with $(\nu,\mu)=(-2\epsilon,-\epsilon)$ and then $(\nu,\mu)=(-\epsilon,1)$. One obtains
\begin{equation}
\begin{split}
\overline{Q}^2 I^j_{1,1+\epsilon}
=&\,
-\frac{i}{2}\,\rt^j\,\frac{\Gamma(1\!-\!\epsilon)}{\epsilon}\qty[\pi\rt^2]^{-1+\epsilon}\qty[\overline{Q}^2]^{-\epsilon}
\\
&
-\frac{i\,\rt^j\,\Gamma(-\epsilon)}{(4\pi)^{1-\epsilon}\,\Gamma(1\!+\!\epsilon)}
\qty(\frac{\rt^2}{4})^{-1+2\epsilon}
\qty(\frac{\overline{Q}|\rt|}{2})^{1-\epsilon}
\Kb_{-1-\epsilon}\big(\overline{Q}|\rt|\big)
\, .
\end{split}
\label{I1_result}
\end{equation}

Subtracting Eq.~\eqref{I1_result} from Eq.~\eqref{I0_result}, and using the recurrence relation
$\frac{Z}{2}\Kb_{-1-\epsilon}(Z)=\frac{Z}{2}\Kb_{1-\epsilon}(Z)+\epsilon\, \Kb_{-\epsilon}(Z)$, we find
\begin{equation}
\begin{split}
\textrm{FT}^j\qty[\qty(\frac{\Pt^2\!-\!\overline{Q}^2}{\Pt^2})\frac{(\Pt^2)^\epsilon}{(\Pt^2\!+\!\overline{Q}^2)^{2\epsilon}}\,\text{B}]
=&\,
\frac{i\,\rt^j\,\Gamma(-\epsilon)}{(4\pi)^{1-\epsilon}\,\Gamma(1\!+\!\epsilon)}
\qty(\frac{\rt^2}{4})^{-1+2\epsilon}
\qty(\frac{\overline{Q}|\rt|}{2})^{-\epsilon}
\; 2\qty(\frac{\overline{Q}|\rt|}{2})\Kb_{1-\epsilon}\big(\overline{Q}|\rt|\big)
\\
&
-\frac{i}{2}\,\rt^j\,\Gamma(-\epsilon)\qty[\pi\rt^2]^{-1+\epsilon}\qty[\overline{Q}^2]^{-\epsilon}
\, .
\end{split}
\label{FTj_beta_combination}
\end{equation}
Multiplying by $\Gamma(1+\epsilon)(4\pi\mu^2)^\epsilon$ and subtracting the Fourier transform of $(\Pt^2+\overline{Q}^2)/\Pt^2$ multiplied by $\frac{\Gamma(1+\epsilon)}{\epsilon}\big(\frac{\overline{Q}^2}{4\pi\mu^2}\big)^{-\epsilon}$, from Eq.~\eqref{FTj_rational}, the last term in Eq.~\eqref{FTj_beta_combination} cancels exactly, and one is left with
\begin{equation}
2i\,\rt^j\,\Gamma(-\epsilon)\qty[\pi\mu^2\rt^2]^{\epsilon}\qty[\pi\rt^2]^{-1+\epsilon}
\qty(\frac{\overline{Q}|\rt|}{2})^{1-\epsilon}\Kb_{1-\epsilon}\big(\overline{Q}|\rt|\big)
=
\textrm{FT}^j\Big[1\Big]\;2\,\Gamma(-\epsilon)\,\qty[\pi\mu^2\rt^2]^{\epsilon}
\, ,
\end{equation}
which proves Eq.~\eqref{FTj_eta_pole_combination}.

\subsection{Dilogarithm and squared logarithm terms}
\label{app:FT_dilog}

Let us prove Eq.~\eqref{FTj_dilog_T}, at $\epsilon=0$. Using $\textrm{FT}^j[1]=\frac{i\overline{Q}}{2\pi}\frac{\rt^j}{|\rt|}\Kb_1(\overline{Q}|\rt|)$, it is equivalent to show that the inverse Fourier transform
\begin{equation}
{\cal I}^j
\equiv
\int \dd[2]{\rt}\, e^{-i\Pt\vdot\rt}\,
\frac{i\overline{Q}}{2\pi}\frac{\rt^j}{|\rt|}\Kb_1(|\rt|\overline{Q})
\qty[-\log^2\qty(\frac{\rt^2\overline{Q}^2}{c_0^2})+\frac{\pi^2}{3}]
\end{equation}
is equal to $\Pt^j/(\Pt^2+\overline{Q}^2)$ times the bracket on the left-hand side of Eq.~\eqref{FTj_dilog_T}.
Using $\partial_{\rt^j}\Kb_0(|\rt|\overline{Q})=-\overline{Q}\,\frac{\rt^j}{|\rt|}\Kb_1(|\rt|\overline{Q})$ and integrating by parts, we get
\begin{equation}
\begin{split}
{\cal I}^j
=&\,
\frac{\Pt^j}{2\pi}
\int \dd[2]{\rt}\, \Kb_0(|\rt|\overline{Q})\,e^{-i\Pt\vdot\rt}
\qty[-\log^2\qty(\frac{\rt^2\overline{Q}^2}{c_0^2})+\frac{\pi^2}{3}]
\\
&
-\frac{4i}{2\pi}
\int \dd[2]{\rt}\, \Kb_0(|\rt|\overline{Q})\,e^{-i\Pt\vdot\rt}\,
\frac{\rt^j}{\rt^2}\log\qty(\frac{\rt^2\overline{Q}^2}{c_0^2})
\, .
\end{split}
\end{equation}
The first term is given by the inverse of Eq.~(B.6) of Ref.~\cite{Altinoluk:2025tms}, and equals
$\frac{\Pt^j}{\Pt^2+\overline{Q}^2}\big[2\,\textrm{Li}_2\big(\frac{\Pt^2}{\Pt^2+\overline{Q}^2}\big)-3\log^2\big(\frac{\overline{Q}^2}{\Pt^2+\overline{Q}^2}\big)\big]$.
For the second term, we write $\log(\rt^2\overline{Q}^2/c_0^2) = 2\lim_{\nu\to 0}\partial_\nu (|\rt|\overline{Q}/c_0)^\nu$, perform the angular integration, and use Eq.~(6.576.3) of Ref.~\cite{MR2360010},
\begin{equation}
\int_0^{\infty}\dd{r}\, J_1(r|\Pt|)\,\Kb_0(r\overline{Q})\qty(\frac{r\overline{Q}}{c_0})^{\nu}
=
\frac{|\Pt|}{2\overline{Q}^2}\,e^{\nu\gamma_E}\,
\Gamma\qty(1\!+\!\frac{\nu}{2})^2\,
{}_2F_1\qty(1\!+\!\frac{\nu}{2},1\!+\!\frac{\nu}{2};2;-\frac{\Pt^2}{\overline{Q}^2})
\, .
\end{equation}
The derivative of the hypergeometric function can be obtained with the \texttt{HypExp} package in \texttt{Mathematica}~\cite{Huber:2005yg,Huber:2007dx},
\begin{equation}
\lim_{\nu\to 0}\partial_\nu\, {}_2F_1\qty(1\!+\!\frac{\nu}{2},1\!+\!\frac{\nu}{2};2;-x)
=
-\frac{1}{2x}\log^2(1+x)
\, ,
\end{equation}
so that the second term in ${\cal I}^j$ is
$\frac{2\Pt^j}{\Pt^2}\log^2\big(\frac{\overline{Q}^2}{\Pt^2+\overline{Q}^2}\big)$. Summing the two terms, one obtains Eq.~\eqref{FTj_dilog_T}.

\bibliographystyle{JHEP-2modlong.bst}
\bibliography{mybib}

@article{Gelis:2010nm,
    author = "Gelis, Francois and Iancu, Edmond and Jalilian-Marian, Jamal and Venugopalan, Raju",
    title = "{The Color Glass Condensate}",
    eprint = "1002.0333",
    archivePrefix = "arXiv",
    primaryClass = "hep-ph",
    doi = "10.1146/annurev.nucl.010909.083629",
    journal = "Ann. Rev. Nucl. Part. Sci.",
    volume = "60",
    pages = "463--489",
    year = "2010"
}

@article{Albacete:2014fwa,
    author = "Albacete, Javier L. and Marquet, Cyrille",
    title = "{Gluon saturation and initial conditions for relativistic heavy ion collisions}",
    eprint = "1401.4866",
    archivePrefix = "arXiv",
    primaryClass = "hep-ph",
    doi = "10.1016/j.ppnp.2014.01.004",
    journal = "Prog. Part. Nucl. Phys.",
    volume = "76",
    pages = "1--42",
    year = "2014"
}

@article{Blaizot:2016qgz,
    author = "Blaizot, Jean-Paul",
    title = "{High gluon densities in heavy ion collisions}",
    eprint = "1607.04448",
    archivePrefix = "arXiv",
    primaryClass = "hep-ph",
    doi = "10.1088/1361-6633/aa5435",
    journal = "Rept. Prog. Phys.",
    volume = "80",
    number = "3",
    pages = "032301",
    year = "2017"
}

@article{McLerran:1993ni,
    author = "McLerran, Larry D. and Venugopalan, Raju",
    title = "{Computing quark and gluon distribution functions for very large nuclei}",
    eprint = "hep-ph/9309289",
    archivePrefix = "arXiv",
    reportNumber = "TPI-MINN-93-44-T, NUC-MINN-93-24-T, HEP-UMN-TH-1220-93",
    doi = "10.1103/PhysRevD.49.2233",
    journal = "Phys. Rev. D",
    volume = "49",
    pages = "2233--2241",
    year = "1994"
}

@article{McLerran:1993ka,
    author = "McLerran, Larry D. and Venugopalan, Raju",
    title = "{Gluon distribution functions for very large nuclei at small transverse momentum}",
    eprint = "hep-ph/9311205",
    archivePrefix = "arXiv",
    reportNumber = "TPI-MINN-93-52-T, NUC-MINN-93-28-T, UMN-TH-1224-93",
    doi = "10.1103/PhysRevD.49.3352",
    journal = "Phys. Rev. D",
    volume = "49",
    pages = "3352--3355",
    year = "1994"
}

@article{McLerran:1994vd,
    author = "McLerran, Larry D. and Venugopalan, Raju",
    title = "{Green's functions in the color field of a large nucleus}",
    eprint = "hep-ph/9402335",
    archivePrefix = "arXiv",
    reportNumber = "TPI-MINN-94-7-T, NUC-MINN-94-2-T, HEP-MINN-94-1242-T",
    doi = "10.1103/PhysRevD.50.2225",
    journal = "Phys. Rev. D",
    volume = "50",
    pages = "2225--2233",
    year = "1994"
}

@article{Balitsky:1995ub,
    author = "Balitsky, I.",
    title = "{Operator expansion for high-energy scattering}",
    eprint = "hep-ph/9509348",
    archivePrefix = "arXiv",
    reportNumber = "MIT-CTP-2470",
    doi = "10.1016/0550-3213(95)00638-9",
    journal = "Nucl. Phys. B",
    volume = "463",
    pages = "99--160",
    year = "1996"
}

@article{Kovchegov:1999yj,
    author = "Kovchegov, Yuri V.",
    title = "{Small x F(2) structure function of a nucleus including multiple pomeron exchanges}",
    eprint = "hep-ph/9901281",
    archivePrefix = "arXiv",
    reportNumber = "NUC-MN-99-1-T, TPI-MINN-99-05",
    doi = "10.1103/PhysRevD.60.034008",
    journal = "Phys. Rev. D",
    volume = "60",
    pages = "034008",
    year = "1999"
}

@article{Kovchegov:1999ua,
    author = "Kovchegov, Yuri V.",
    title = "{Unitarization of the BFKL pomeron on a nucleus}",
    eprint = "hep-ph/9905214",
    archivePrefix = "arXiv",
    reportNumber = "NUC-MN-99-8-T, TPI-MINN-99-26",
    doi = "10.1103/PhysRevD.61.074018",
    journal = "Phys. Rev. D",
    volume = "61",
    pages = "074018",
    year = "2000"
}

@article{Jalilian-Marian:1996mkd,
    author = "Jalilian-Marian, Jamal and Kovner, Alex and McLerran, Larry D. and Weigert, Heribert",
    title = "{The Intrinsic glue distribution at very small x}",
    eprint = "hep-ph/9606337",
    archivePrefix = "arXiv",
    reportNumber = "TPI-MINN-96-1429, NUC-MINN-96-10-T, TPI-MINN-96-08",
    doi = "10.1103/PhysRevD.55.5414",
    journal = "Phys. Rev. D",
    volume = "55",
    pages = "5414--5428",
    year = "1997"
}

@article{Jalilian-Marian:1997qno,
    author = "Jalilian-Marian, Jamal and Kovner, Alex and Leonidov, Andrei and Weigert, Heribert",
    title = "{The BFKL equation from the Wilson renormalization group}",
    eprint = "hep-ph/9701284",
    archivePrefix = "arXiv",
    reportNumber = "TPI-MINN-96-28-T, NUC-MINN-96-22-T, HEP-MINN-96-1524",
    doi = "10.1016/S0550-3213(97)00440-9",
    journal = "Nucl. Phys. B",
    volume = "504",
    pages = "415--431",
    year = "1997"
}

@article{Jalilian-Marian:1997jhx,
    author = "Jalilian-Marian, Jamal and Kovner, Alex and Leonidov, Andrei and Weigert, Heribert",
    title = "{The Wilson renormalization group for low x physics: Towards the high density regime}",
    eprint = "hep-ph/9706377",
    archivePrefix = "arXiv",
    reportNumber = "TPI-MINN-97-20-T, NUC-MINN-97-6-T, HEP-MINN-97-1546, CAVENDISH-HEP-97-09",
    doi = "10.1103/PhysRevD.59.014014",
    journal = "Phys. Rev. D",
    volume = "59",
    pages = "014014",
    year = "1998"
}

@article{Jalilian-Marian:1997ubg,
    author = "Jalilian-Marian, Jamal and Kovner, Alex and Weigert, Heribert",
    title = "{The Wilson renormalization group for low x physics: Gluon evolution at finite parton density}",
    eprint = "hep-ph/9709432",
    archivePrefix = "arXiv",
    reportNumber = "TPI-MINN-97-26, NUC-MINN-97-11-T, HEP-MINN-1607, OUTP-97-45-P, CAVENDISH-HEP-97-15",
    doi = "10.1103/PhysRevD.59.014015",
    journal = "Phys. Rev. D",
    volume = "59",
    pages = "014015",
    year = "1998"
}

@article{Kovner:2000pt,
    author = "Kovner, Alex and Milhano, J. Guilherme and Weigert, Heribert",
    title = "{Relating different approaches to nonlinear QCD evolution at finite gluon density}",
    eprint = "hep-ph/0004014",
    archivePrefix = "arXiv",
    reportNumber = "OUTP-00-10-P, NORDITA-2000-14-HE",
    doi = "10.1103/PhysRevD.62.114005",
    journal = "Phys. Rev. D",
    volume = "62",
    pages = "114005",
    year = "2000"
}

@article{Weigert:2000gi,
    author = "Weigert, Heribert",
    title = "{Unitarity at small Bjorken x}",
    eprint = "hep-ph/0004044",
    archivePrefix = "arXiv",
    reportNumber = "NORDITA-2000-34-HE",
    doi = "10.1016/S0375-9474(01)01668-2",
    journal = "Nucl. Phys. A",
    volume = "703",
    pages = "823--860",
    year = "2002"
}

@article{Iancu:2000hn,
    author = "Iancu, Edmond and Leonidov, Andrei and McLerran, Larry D.",
    title = "{Nonlinear gluon evolution in the color glass condensate. 1.}",
    eprint = "hep-ph/0011241",
    archivePrefix = "arXiv",
    reportNumber = "SACLAY-T00-166, BNL-NT-00-24",
    doi = "10.1016/S0375-9474(01)00642-X",
    journal = "Nucl. Phys. A",
    volume = "692",
    pages = "583--645",
    year = "2001"
}

@article{Iancu:2001ad,
    author = "Iancu, Edmond and Leonidov, Andrei and McLerran, Larry D.",
    title = "{The Renormalization group equation for the color glass condensate}",
    eprint = "hep-ph/0102009",
    archivePrefix = "arXiv",
    reportNumber = "BNL-NT-01-3",
    doi = "10.1016/S0370-2693(01)00524-X",
    journal = "Phys. Lett. B",
    volume = "510",
    pages = "133--144",
    year = "2001"
}

@article{Ferreiro:2001qy,
    author = "Ferreiro, Elena and Iancu, Edmond and Leonidov, Andrei and McLerran, Larry",
    title = "{Nonlinear gluon evolution in the color glass condensate. 2.}",
    eprint = "hep-ph/0109115",
    archivePrefix = "arXiv",
    reportNumber = "SACLAY-T01-085, BNL-NT-01-21",
    doi = "10.1016/S0375-9474(01)01329-X",
    journal = "Nucl. Phys. A",
    volume = "703",
    pages = "489--538",
    year = "2002"
}

@article{Gribov:1983ivg,
    author = "Gribov, L. V. and Levin, E. M. and Ryskin, M. G.",
    title = "{Semihard Processes in QCD}",
    doi = "10.1016/0370-1573(83)90022-4",
    journal = "Phys. Rept.",
    volume = "100",
    pages = "1--150",
    year = "1983"
}

@article{Mueller:1985wy,
    author = "Mueller, Alfred H. and Qiu, Jian-wei",
    title = "{Gluon Recombination and Shadowing at Small Values of x}",
    reportNumber = "CU-TP-322",
    doi = "10.1016/0550-3213(86)90164-1",
    journal = "Nucl. Phys. B",
    volume = "268",
    pages = "427--452",
    year = "1986"
}

@article{Salam:1998tj,
    author = "Salam, G. P.",
    title = "{A Resummation of large subleading corrections at small x}",
    eprint = "hep-ph/9806482",
    archivePrefix = "arXiv",
    reportNumber = "IFUM-627-FT",
    doi = "10.1088/1126-6708/1998/07/019",
    journal = "JHEP",
    volume = "07",
    pages = "019",
    year = "1998"
}

@article{Motyka:2009gi,
    author = "Motyka, Leszek and Stasto, Anna M.",
    title = "{Exact kinematics in the small x evolution of the color dipole and gluon cascade}",
    eprint = "0901.4949",
    archivePrefix = "arXiv",
    primaryClass = "hep-ph",
    doi = "10.1103/PhysRevD.79.085016",
    journal = "Phys. Rev. D",
    volume = "79",
    pages = "085016",
    year = "2009"
}

@article{Beuf:2014uia,
    author = "Beuf, Guillaume",
    title = "{Improving the kinematics for low-$x$ QCD evolution equations in coordinate space}",
    eprint = "1401.0313",
    archivePrefix = "arXiv",
    primaryClass = "hep-ph",
    doi = "10.1103/PhysRevD.89.074039",
    journal = "Phys. Rev. D",
    volume = "89",
    number = "7",
    pages = "074039",
    year = "2014"
}

@article{Iancu:2015vea,
    author = "Iancu, E. and Madrigal, J. D. and Mueller, A. H. and Soyez, G. and Triantafyllopoulos, D. N.",
    title = "{Resumming double logarithms in the QCD evolution of color dipoles}",
    eprint = "1502.05642",
    archivePrefix = "arXiv",
    primaryClass = "hep-ph",
    doi = "10.1016/j.physletb.2015.03.068",
    journal = "Phys. Lett. B",
    volume = "744",
    pages = "293--302",
    year = "2015"
}

@article{Iancu:2015joa,
    author = "Iancu, E. and Madrigal, J. D. and Mueller, A. H. and Soyez, G. and Triantafyllopoulos, D. N.",
    title = "{Collinearly-improved BK evolution meets the HERA data}",
    eprint = "1507.03651",
    archivePrefix = "arXiv",
    primaryClass = "hep-ph",
    doi = "10.1016/j.physletb.2015.09.071",
    journal = "Phys. Lett. B",
    volume = "750",
    pages = "643--652",
    year = "2015"
}

@article{Hatta:2016ujq,
    author = "Hatta, Yoshitaka and Iancu, Edmond",
    title = "{Collinearly improved JIMWLK evolution in Langevin form}",
    eprint = "1606.03269",
    archivePrefix = "arXiv",
    primaryClass = "hep-ph",
    reportNumber = "YITP-16-75",
    doi = "10.1007/JHEP08(2016)083",
    journal = "JHEP",
    volume = "08",
    pages = "083",
    year = "2016"
}

@article{Ducloue:2019ezk,
    author = "Duclou{\'e}, B. and Iancu, E. and Mueller, A. H. and Soyez, G. and Triantafyllopoulos, D. N.",
    title = "{Non-linear evolution in QCD at high-energy beyond leading order}",
    eprint = "1902.06637",
    archivePrefix = "arXiv",
    primaryClass = "hep-ph",
    reportNumber = "INT-PUB-19-006",
    doi = "10.1007/JHEP04(2019)081",
    journal = "JHEP",
    volume = "04",
    pages = "081",
    year = "2019"
}

@article{Boussarie:2025mzh,
    author = "Boussarie, Renaud and Caucal, Paul and Mehtar-Tani, Yacine",
    title = "{Collinear Structure of Nonlinear Small-$x$ Evolution}",
    eprint = "2509.20236",
    archivePrefix = "arXiv",
    primaryClass = "hep-ph",
    month = "9",
    year = "2025"
}

@article{Avsar:2011ds,
    author = "Avsar, E. and Stasto, A. M. and Triantafyllopoulos, D. N. and Zaslavsky, D.",
    title = "{Next-to-leading and resummed BFKL evolution with saturation boundary}",
    eprint = "1107.1252",
    archivePrefix = "arXiv",
    primaryClass = "hep-ph",
    doi = "10.1007/JHEP10(2011)138",
    journal = "JHEP",
    volume = "10",
    pages = "138",
    year = "2011"
}

@article{Lappi:2015fma,
    author = {Lappi, T. and M{\"a}ntysaari, H.},
    title = "{Direct numerical solution of the coordinate space Balitsky-Kovchegov equation at next to leading order}",
    eprint = "1502.02400",
    archivePrefix = "arXiv",
    primaryClass = "hep-ph",
    doi = "10.1103/PhysRevD.91.074016",
    journal = "Phys. Rev. D",
    volume = "91",
    number = "7",
    pages = "074016",
    year = "2015"
}

@article{Lappi:2016fmu,
    author = {Lappi, T. and M{\"a}ntysaari, H.},
    title = "{Next-to-leading order Balitsky-Kovchegov equation with resummation}",
    eprint = "1601.06598",
    archivePrefix = "arXiv",
    primaryClass = "hep-ph",
    doi = "10.1103/PhysRevD.93.094004",
    journal = "Phys. Rev. D",
    volume = "93",
    number = "9",
    pages = "094004",
    year = "2016"
}

@article{Balitsky:2007feb,
    author = "Balitsky, Ian and Chirilli, Giovanni A.",
    title = "{Next-to-leading order evolution of color dipoles}",
    eprint = "0710.4330",
    archivePrefix = "arXiv",
    primaryClass = "hep-ph",
    reportNumber = "JLAB-THY-07-741",
    doi = "10.1103/PhysRevD.77.014019",
    journal = "Phys. Rev. D",
    volume = "77",
    pages = "014019",
    year = "2008"
}

@article{Balitsky:2009xg,
    author = "Balitsky, Ian and Chirilli, Giovanni A.",
    title = "{NLO evolution of color dipoles in N=4 SYM}",
    eprint = "0903.5326",
    archivePrefix = "arXiv",
    primaryClass = "hep-ph",
    reportNumber = "JLAB-THY-09-961",
    doi = "10.1016/j.nuclphysb.2009.07.003",
    journal = "Nucl. Phys. B",
    volume = "822",
    pages = "45--87",
    year = "2009"
}

@article{Balitsky:2013fea,
    author = "Balitsky, Ian and Chirilli, Giovanni A.",
    title = "{Rapidity evolution of Wilson lines at the next-to-leading order}",
    eprint = "1309.7644",
    archivePrefix = "arXiv",
    primaryClass = "hep-ph",
    reportNumber = "JLAB-THY-13-1806",
    doi = "10.1103/PhysRevD.88.111501",
    journal = "Phys. Rev. D",
    volume = "88",
    pages = "111501",
    year = "2013"
}

@article{Kovner:2013ona,
    author = "Kovner, Alex and Lublinsky, Michael and Mulian, Yair",
    title = "{Jalilian-Marian, Iancu, McLerran, Weigert, Leonidov, Kovner evolution at next to leading order}",
    eprint = "1310.0378",
    archivePrefix = "arXiv",
    primaryClass = "hep-ph",
    doi = "10.1103/PhysRevD.89.061704",
    journal = "Phys. Rev. D",
    volume = "89",
    number = "6",
    pages = "061704",
    year = "2014"
}

@article{Kovner:2014lca,
    author = "Kovner, Alex and Lublinsky, Michael and Mulian, Yair",
    title = "{NLO JIMWLK evolution unabridged}",
    eprint = "1405.0418",
    archivePrefix = "arXiv",
    primaryClass = "hep-ph",
    doi = "10.1007/JHEP08(2014)114",
    journal = "JHEP",
    volume = "08",
    pages = "114",
    year = "2014"
}

@article{Lublinsky:2016meo,
    author = "Lublinsky, Michael and Mulian, Yair",
    title = "{High Energy QCD at NLO: from light-cone wave function to JIMWLK evolution}",
    eprint = "1610.03453",
    archivePrefix = "arXiv",
    primaryClass = "hep-ph",
    doi = "10.1007/JHEP05(2017)097",
    journal = "JHEP",
    volume = "05",
    pages = "097",
    year = "2017"
}

@article{Bjorken:1970ah,
    author = "Bjorken, J. D. and Kogut, John B. and Soper, Davison E.",
    title = "{Quantum Electrodynamics at Infinite Momentum: Scattering from an External Field}",
    reportNumber = "SLAC-PUB-0819",
    doi = "10.1103/PhysRevD.3.1382",
    journal = "Phys. Rev. D",
    volume = "3",
    pages = "1382",
    year = "1971"
}

@article{Nikolaev:1990ja,
    author = "Nikolaev, Nikolai N. and Zakharov, B. G.",
    editor = "Khalatnikov, I. M. and Mineev, V. P.",
    title = "{Color transparency and scaling properties of nuclear shadowing in deep inelastic scattering}",
    reportNumber = "OUTP-90-23-P",
    doi = "10.1007/BF01483577",
    journal = "Z. Phys. C",
    volume = "49",
    pages = "607--618",
    year = "1991"
}

@article{Nikolaev:1991et,
    author = "Nikolaev, Nikolai and Zakharov, Bronislav G.",
    title = "{Pomeron structure function and diffraction dissociation of virtual photons in perturbative QCD}",
    reportNumber = "DFTT-5-91",
    doi = "10.1007/BF01597573",
    journal = "Z. Phys. C",
    volume = "53",
    pages = "331--346",
    year = "1992"
}

@article{Balitsky:2010ze,
    author = "Balitsky, Ian and Chirilli, Giovanni A.",
    title = "{Photon impact factor in the next-to-leading order}",
    eprint = "1009.4729",
    archivePrefix = "arXiv",
    primaryClass = "hep-ph",
    reportNumber = "JLAB-THY-10-1231, LPT-ORSAY-10-74, CPHT-RR081-0910",
    doi = "10.1103/PhysRevD.83.031502",
    journal = "Phys. Rev. D",
    volume = "83",
    pages = "031502",
    year = "2011"
}

@article{Balitsky:2012bs,
    author = "Balitsky, Ian and Chirilli, Giovanni A.",
    title = "{Photon impact factor and $k_T$-factorization for DIS in the next-to-leading order}",
    eprint = "1207.3844",
    archivePrefix = "arXiv",
    primaryClass = "hep-ph",
    reportNumber = "JLAB-THY-12-1596, NT-LBL-12-014",
    doi = "10.1103/PhysRevD.87.014013",
    journal = "Phys. Rev. D",
    volume = "87",
    number = "1",
    pages = "014013",
    year = "2013"
}

@article{Beuf:2011xd,
    author = "Beuf, Guillaume",
    title = "{NLO corrections for the dipole factorization of DIS structure functions at low x}",
    eprint = "1112.4501",
    archivePrefix = "arXiv",
    primaryClass = "hep-ph",
    doi = "10.1103/PhysRevD.85.034039",
    journal = "Phys. Rev. D",
    volume = "85",
    pages = "034039",
    year = "2012"
}

@article{Beuf:2016wdz,
    author = "Beuf, Guillaume",
    title = "{Dipole factorization for DIS at NLO: Loop correction to the $\gamma^*_{T,L}\to q\overline q$ light-front wave functions}",
    eprint = "1606.00777",
    archivePrefix = "arXiv",
    primaryClass = "hep-ph",
    doi = "10.1103/PhysRevD.94.054016",
    journal = "Phys. Rev. D",
    volume = "94",
    number = "5",
    pages = "054016",
    year = "2016"
}

@article{Beuf:2017bpd,
    author = "Beuf, Guillaume",
    title = "{Dipole factorization for DIS at NLO: Combining the $q\bar{q}$ and $q\bar{q}g$ contributions}",
    eprint = "1708.06557",
    archivePrefix = "arXiv",
    primaryClass = "hep-ph",
    doi = "10.1103/PhysRevD.96.074033",
    journal = "Phys. Rev. D",
    volume = "96",
    number = "7",
    pages = "074033",
    year = "2017"
}

@article{Ducloue:2017ftk,
    author = {Duclou\'e, B. and H\"anninen, H. and Lappi, T. and Zhu, Y.},
    title = "{Deep inelastic scattering in the dipole picture at next-to-leading order}",
    eprint = "1708.07328",
    archivePrefix = "arXiv",
    primaryClass = "hep-ph",
    doi = "10.1103/PhysRevD.96.094017",
    journal = "Phys. Rev. D",
    volume = "96",
    number = "9",
    pages = "094017",
    year = "2017"
}

@article{Hanninen:2017ddy,
    author = {H\"anninen, H. and Lappi, T. and Paatelainen, R.},
    title = "{One-loop corrections to light cone wave functions: the dipole picture DIS cross section}",
    eprint = "1711.08207",
    archivePrefix = "arXiv",
    primaryClass = "hep-ph",
    reportNumber = "HIP-2017-32-TH",
    doi = "10.1016/j.aop.2018.04.015",
    journal = "Annals Phys.",
    volume = "393",
    pages = "358--412",
    year = "2018"
}

@article{Beuf:2020dxl,
    author = {Beuf, G. and H\"anninen, H. and Lappi, T. and M\"antysaari, H.},
    title = "{Color Glass Condensate at next-to-leading order meets HERA data}",
    eprint = "2007.01645",
    archivePrefix = "arXiv",
    primaryClass = "hep-ph",
    doi = "10.1103/PhysRevD.102.074028",
    journal = "Phys. Rev. D",
    volume = "102",
    pages = "074028",
    year = "2020"
}

@article{Hanninen:2022gje,
    author = {H\"anninen, Henri and M\"antysaari, Heikki and Paatelainen, Risto and Penttala, Jani},
    title = "{Proton Structure Functions at Next-to-Leading Order in the Dipole Picture with Massive Quarks}",
    eprint = "2211.03504",
    archivePrefix = "arXiv",
    primaryClass = "hep-ph",
    doi = "10.1103/PhysRevLett.130.192301",
    journal = "Phys. Rev. Lett.",
    volume = "130",
    number = "19",
    pages = "192301",
    year = "2023"
}

@article{Casuga:2025etc,
    author = {Casuga, Carlisle and H{\"a}nninen, Henri and M{\"a}ntysaari, Heikki},
    title = "{Initial condition for the Balitsky-Kovchegov equation at next-to-leading order}",
    eprint = "2506.00487",
    archivePrefix = "arXiv",
    primaryClass = "hep-ph",
    doi = "10.1103/54zd-hyvg",
    journal = "Phys. Rev. D",
    volume = "112",
    number = "3",
    pages = "034003",
    year = "2025"
}

@article{Beuf:2021qqa,
    author = "Beuf, G. and Lappi, T. and Paatelainen, R.",
    title = "{Massive quarks in NLO dipole factorization for DIS: Longitudinal photon}",
    eprint = "2103.14549",
    archivePrefix = "arXiv",
    primaryClass = "hep-ph",
    reportNumber = "HIP-2021/TH",
    doi = "10.1103/PhysRevD.104.056032",
    journal = "Phys. Rev. D",
    volume = "104",
    number = "5",
    pages = "056032",
    year = "2021"
}

@article{Beuf:2021srj,
    author = "Beuf, G. and Lappi, T. and Paatelainen, R.",
    title = "{Massive Quarks at One Loop in the Dipole Picture of Deep Inelastic Scattering}",
    eprint = "2112.03158",
    archivePrefix = "arXiv",
    primaryClass = "hep-ph",
    reportNumber = "HIP-2021-46/TH",
    doi = "10.1103/PhysRevLett.129.072001",
    journal = "Phys. Rev. Lett.",
    volume = "129",
    number = "7",
    pages = "072001",
    year = "2022"
}

@article{Beuf:2022ndu,
    author = "Beuf, G. and Lappi, T. and Paatelainen, R.",
    title = "{Massive quarks in NLO dipole factorization for DIS: Transverse photon}",
    eprint = "2204.02486",
    archivePrefix = "arXiv",
    primaryClass = "hep-ph",
    reportNumber = "HIP-2021-47/TH",
    doi = "10.1103/PhysRevD.106.034013",
    journal = "Phys. Rev. D",
    volume = "106",
    number = "3",
    pages = "034013",
    year = "2022"
}

@article{Caucal:2024cdq,
    author = "Caucal, Paul and Ferrand, Elouan and Salazar, Farid",
    title = "{Semi-inclusive single-jet production in DIS at next-to-leading order in the Color Glass Condensate}",
    eprint = "2401.01934",
    archivePrefix = "arXiv",
    primaryClass = "hep-ph",
    reportNumber = "INT-PUB-24-009",
    doi = "10.1007/JHEP05(2024)110",
    journal = "JHEP",
    volume = "05",
    pages = "110",
    year = "2024"
}

@article{Bergabo:2024ivx,
    author = "Bergabo, Filip and Jalilian-Marian, Jamal",
    title = "{SIDIS at small x at next-to-leading order: Gluon contribution}",
    eprint = "2401.06259",
    archivePrefix = "arXiv",
    primaryClass = "hep-ph",
    doi = "10.1103/PhysRevD.109.074011",
    journal = "Phys. Rev. D",
    volume = "109",
    number = "7",
    pages = "074011",
    year = "2024"
}

@article{Bergabo:2022zhe,
    author = "Bergabo, Filip and Jalilian-Marian, Jamal",
    title = "{Single inclusive hadron production in DIS at small x: next to leading order corrections}",
    eprint = "2210.03208",
    archivePrefix = "arXiv",
    primaryClass = "hep-ph",
    doi = "10.1007/JHEP01(2023)095",
    journal = "JHEP",
    volume = "01",
    pages = "095",
    year = "2023"
}

@article{Altinoluk:2024vgg,
    author = "Altinoluk, Tolga and Jalilian-Marian, Jamal and Marquet, Cyrille",
    title = "{Sudakov double logs in single-inclusive hadron production in DIS at small $x$ from the Color Glass Condensate formalism}",
    eprint = "2406.08277",
    archivePrefix = "arXiv",
    primaryClass = "hep-ph",
    month = "6",
    year = "2024"
}

@article{Altinoluk:2025dwd,
    author = "Altinoluk, Tolga and Bergabo, Filip and Jalilian-Marian, Jamal and Marquet, Cyrille and Shi, Yu",
    title = "{SIDIS at small x at next-to-leading order: Transverse photon}",
    eprint = "2505.04557",
    archivePrefix = "arXiv",
    primaryClass = "hep-ph",
    doi = "10.1103/s561-vqh8",
    journal = "Phys. Rev. D",
    volume = "112",
    number = "5",
    pages = "054020",
    year = "2025"
}

@article{Caucal:2021ent,
    author = "Caucal, Paul and Salazar, Farid and Venugopalan, Raju",
    title = "{Dijet impact factor in DIS at next-to-leading order in the Color Glass Condensate}",
    eprint = "2108.06347",
    archivePrefix = "arXiv",
    primaryClass = "hep-ph",
    doi = "10.1007/JHEP11(2021)222",
    journal = "JHEP",
    volume = "11",
    pages = "222",
    year = "2021"
}

@article{Taels:2022tza,
    author = "Taels, Pieter and Altinoluk, Tolga and Beuf, Guillaume and Marquet, Cyrille",
    title = "{Dijet photoproduction at low x at next-to-leading order and its back-to-back limit}",
    eprint = "2204.11650",
    archivePrefix = "arXiv",
    primaryClass = "hep-ph",
    doi = "10.1007/JHEP10(2022)184",
    journal = "JHEP",
    volume = "10",
    pages = "184",
    year = "2022"
}

@article{Caucal:2022ulg,
    author = {Caucal, Paul and Salazar, Farid and Schenke, Bj\"orn and Venugopalan, Raju},
    title = "{Back-to-back inclusive dijets in DIS at small x: Sudakov suppression and gluon saturation at NLO}",
    eprint = "2208.13872",
    archivePrefix = "arXiv",
    primaryClass = "hep-ph",
    doi = "10.1007/JHEP11(2022)169",
    journal = "JHEP",
    volume = "11",
    pages = "169",
    year = "2022"
}

@article{Caucal:2023fsf,
    author = {Caucal, Paul and Salazar, Farid and Schenke, Bj\"orn and Stebel, Tomasz and Venugopalan, Raju},
    title = "{Back-to-Back Inclusive Dijets in Deep Inelastic Scattering at Small x: Complete NLO Results and Predictions}",
    eprint = "2308.00022",
    archivePrefix = "arXiv",
    primaryClass = "hep-ph",
    doi = "10.1103/PhysRevLett.132.081902",
    journal = "Phys. Rev. Lett.",
    volume = "132",
    number = "8",
    pages = "081902",
    year = "2024"
}

@article{Bergabo:2023wed,
    author = "Bergabo, Filip and Jalilian-Marian, Jamal",
    title = "{Dihadron production in DIS at small x at next-to-leading order: Transverse photons}",
    eprint = "2301.03117",
    archivePrefix = "arXiv",
    primaryClass = "hep-ph",
    doi = "10.1103/PhysRevD.107.054036",
    journal = "Phys. Rev. D",
    volume = "107",
    number = "5",
    pages = "054036",
    year = "2023"
}

@article{Bergabo:2022tcu,
    author = "Bergabo, Filip and Jalilian-Marian, Jamal",
    title = "{One-loop corrections to dihadron production in DIS at small x}",
    eprint = "2207.03606",
    archivePrefix = "arXiv",
    primaryClass = "hep-ph",
    doi = "10.1103/PhysRevD.106.054035",
    journal = "Phys. Rev. D",
    volume = "106",
    number = "5",
    pages = "054035",
    year = "2022"
 }

@article{Caucal:2024nsb,
    author = "Caucal, Paul and Salazar, Farid",
    title = "{Dihadron correlations in small-$x$ DIS at NLO: transverse momentum dependent fragmentation}",
    eprint = "2405.19404",
    archivePrefix = "arXiv",
    primaryClass = "hep-ph",
    reportNumber = "INT-PUB-24-022",
    month = "5",
    year = "2024"
}

@article{Roy:2019hwr,
    author = "Roy, Kaushik and Venugopalan, Raju",
    title = "{NLO impact factor for inclusive photon$+$dijet production in $e+A$ DIS at small $x$}",
    eprint = "1911.04530",
    archivePrefix = "arXiv",
    primaryClass = "hep-ph",
    doi = "10.1103/PhysRevD.101.034028",
    journal = "Phys. Rev. D",
    volume = "101",
    number = "3",
    pages = "034028",
    year = "2020"
}

@article{Taels:2023czt,
    author = "Taels, Pieter",
    title = "{Forward production of a Drell-Yan pair and a jet at small x at next-to-leading order}",
    eprint = "2308.02449",
    archivePrefix = "arXiv",
    primaryClass = "hep-ph",
    doi = "10.1007/JHEP01(2024)005",
    journal = "JHEP",
    volume = "01",
    pages = "005",
    year = "2024"
}

@article{Beuf:2022kyp,
    author = {Beuf, G. and H\"anninen, H. and Lappi, T. and Mulian, Y. and M\"antysaari, H.},
    title = "{Diffractive deep inelastic scattering at NLO in the dipole picture: The qq\textasciimacron{}g contribution}",
    eprint = "2206.13161",
    archivePrefix = "arXiv",
    primaryClass = "hep-ph",
    doi = "10.1103/PhysRevD.106.094014",
    journal = "Phys. Rev. D",
    volume = "106",
    number = "9",
    pages = "094014",
    year = "2022"
}

@article{Beuf:2024msh,
    author = {Beuf, Guillaume and Lappi, Tuomas and M\"antysaari, Heikki and Paatelainen, Risto and Penttala, Jani},
    title = "{Diffractive deep inelastic scattering at NLO in the dipole picture}",
    eprint = "2401.17251",
    archivePrefix = "arXiv",
    primaryClass = "hep-ph",
    month = "1",
    year = "2024"
}

@article{Fucilla:2023mkl,
    author = "Fucilla, Michael and Grabovsky, Andrey and Li, Emilie and Szymanowski, Lech and Wallon, Samuel",
    title = "{Diffractive single hadron production in a saturation framework at the NLO}",
    eprint = "2310.11066",
    archivePrefix = "arXiv",
    primaryClass = "hep-ph",
    doi = "10.1007/JHEP02(2024)165",
    journal = "JHEP",
    volume = "02",
    pages = "165",
    year = "2024"
}

@article{Boussarie:2016ogo,
    author = "Boussarie, R. and Grabovsky, A. V. and Szymanowski, L. and Wallon, S.",
    title = "{On the one loop $ {\gamma}^{\left(\ast \right)}\to q\overline{q} $ impact factor and the exclusive diffractive cross sections for the production of two or three jets}",
    eprint = "1606.00419",
    archivePrefix = "arXiv",
    primaryClass = "hep-ph",
    reportNumber = "LPT-ORSAY-16-44",
    doi = "10.1007/JHEP11(2016)149",
    journal = "JHEP",
    volume = "11",
    pages = "149",
    year = "2016"
}

@article{Boussarie:2019ero,
    author = "Boussarie, R. and Grabovsky, A. V. and Szymanowski, L. and Wallon, S.",
    title = "{Towards a complete next-to-logarithmic description of forward exclusive diffractive dijet electroproduction at HERA: real corrections}",
    eprint = "1905.07371",
    archivePrefix = "arXiv",
    primaryClass = "hep-ph",
    reportNumber = "LPT-Orsay-19-22",
    doi = "10.1103/PhysRevD.100.074020",
    journal = "Phys. Rev. D",
    volume = "100",
    number = "7",
    pages = "074020",
    year = "2019"
}

@article{Fucilla:2022wcg,
    author = "Fucilla, Michael and Grabovsky, Andrey V. and Li, Emilie and Szymanowski, Lech and Wallon, Samuel",
    title = "{NLO computation of diffractive di-hadron production in a saturation framework}",
    eprint = "2211.05774",
    archivePrefix = "arXiv",
    primaryClass = "hep-ph",
    doi = "10.1007/JHEP03(2023)159",
    journal = "JHEP",
    volume = "03",
    pages = "159",
    year = "2023"
}

@article{Boussarie:2016bkq,
    author = "Boussarie, R. and Grabovsky, A. V. and Ivanov, D. Yu. and Szymanowski, L. and Wallon, S.",
    title = "{Next-to-Leading Order Computation of Exclusive Diffractive Light Vector Meson Production in a Saturation Framework}",
    eprint = "1612.08026",
    archivePrefix = "arXiv",
    primaryClass = "hep-ph",
    reportNumber = "LPT-ORSAY-16-85",
    doi = "10.1103/PhysRevLett.119.072002",
    journal = "Phys. Rev. Lett.",
    volume = "119",
    number = "7",
    pages = "072002",
    year = "2017"
}

@article{Mantysaari:2022kdm,
    author = {M\"antysaari, Heikki and Penttala, Jani},
    title = "{Complete calculation of exclusive heavy vector meson production at next-to-leading order in the dipole picture}",
    eprint = "2204.14031",
    archivePrefix = "arXiv",
    primaryClass = "hep-ph",
    doi = "10.1007/JHEP08(2022)247",
    journal = "JHEP",
    volume = "08",
    pages = "247",
    year = "2022"
}

@article{Mantysaari:2022bsp,
    author = {M\"antysaari, Heikki and Penttala, Jani},
    title = "{Exclusive production of light vector mesons at next-to-leading order in the dipole picture}",
    eprint = "2203.16911",
    archivePrefix = "arXiv",
    primaryClass = "hep-ph",
    doi = "10.1103/PhysRevD.105.114038",
    journal = "Phys. Rev. D",
    volume = "105",
    number = "11",
    pages = "114038",
    year = "2022"
}

@article{Mantysaari:2021ryb,
    author = {M\"antysaari, Heikki and Penttala, Jani},
    title = "{Exclusive heavy vector meson production at next-to-leading order in the dipole picture}",
    eprint = "2104.02349",
    archivePrefix = "arXiv",
    primaryClass = "hep-ph",
    doi = "10.1016/j.physletb.2021.136723",
    journal = "Phys. Lett. B",
    volume = "823",
    pages = "136723",
    year = "2021"
}

@book{Collins:2011zzd,
    author = "Collins, John",
    title = "{Foundations of Perturbative QCD}",
    doi = "10.1017/9781009401845",
    isbn = "978-1-00-940184-5, 978-1-00-940183-8, 978-1-00-940182-1",
    publisher = "Cambridge University Press",
    series = "Cambridge Monographs on Particle Physics, Nuclear Physics and Cosmology",
    volume = "32",
    month = "7",
    year = "2023"
}

@article{Liu:2020mpy,
    author = "Liu, Hao-Yu and Kang, Zhong-Bo and Liu, Xiaohui",
    title = "{Threshold resummation for hadron production in the small-$x$ region}",
    eprint = "2004.11990",
    archivePrefix = "arXiv",
    primaryClass = "hep-ph",
    doi = "10.1103/PhysRevD.102.051502",
    journal = "Phys. Rev. D",
    volume = "102",
    number = "5",
    pages = "051502",
    year = "2020"
}

@book {MR2360010,
    AUTHOR = {Gradshteyn, I. S. and Ryzhik, I. M.},
     TITLE = {Table of integrals, series, and products},
   EDITION = {Seventh},
 PUBLISHER = {Elsevier/Academic Press, Amsterdam},
      YEAR = {2007},
     PAGES = {xlviii+1171},
      ISBN = {978-0-12-373637-6; 0-12-373637-4},
   MRCLASS = {00A22 (33-00 65-00 65A05)},
  MRNUMBER = {2360010},
}

@article{Echevarria:2011epo,
    author = "Echevarria, Miguel G. and Idilbi, Ahmad and Scimemi, Ignazio",
    title = "{Factorization Theorem For Drell-Yan At Low $q_T$ And Transverse Momentum Distributions On-The-Light-Cone}",
    eprint = "1111.4996",
    archivePrefix = "arXiv",
    primaryClass = "hep-ph",
    doi = "10.1007/JHEP07(2012)002",
    journal = "JHEP",
    volume = "07",
    pages = "002",
    year = "2012"
}

@article{Echevarria:2012js,
    author = "Echevarr{\'\i}a, Miguel G. and Idilbi, Ahmad and Scimemi, Ignazio",
    title = "{Soft and Collinear Factorization and Transverse Momentum Dependent Parton Distribution Functions}",
    eprint = "1211.1947",
    archivePrefix = "arXiv",
    primaryClass = "hep-ph",
    doi = "10.1016/j.physletb.2013.09.003",
    journal = "Phys. Lett. B",
    volume = "726",
    pages = "795--801",
    year = "2013"
}

@article{Echevarria:2015usa,
    author = "Echevarria, Miguel G. and Scimemi, Ignazio and Vladimirov, Alexey",
    title = "{Transverse momentum dependent fragmentation function at next-to{\textendash}next-to{\textendash}leading order}",
    eprint = "1509.06392",
    archivePrefix = "arXiv",
    primaryClass = "hep-ph",
    reportNumber = "NIKHEF-2015-028",
    doi = "10.1103/PhysRevD.93.011502",
    journal = "Phys. Rev. D",
    volume = "93",
    number = "1",
    pages = "011502",
    year = "2016",
    note = "[Erratum: Phys.Rev.D 94, 099904 (2016)]"
}

@article{Echevarria:2015byo,
    author = "Echevarria, Miguel G. and Scimemi, Ignazio and Vladimirov, Alexey",
    title = "{Universal transverse momentum dependent soft function at NNLO}",
    eprint = "1511.05590",
    archivePrefix = "arXiv",
    primaryClass = "hep-ph",
    reportNumber = "NIKHEF-2015-34",
    doi = "10.1103/PhysRevD.93.054004",
    journal = "Phys. Rev. D",
    volume = "93",
    number = "5",
    pages = "054004",
    year = "2016"
}

@article{Chiu:2011qc,
    author = "Chiu, Jui-yu and Jain, Ambar and Neill, Duff and Rothstein, Ira Z.",
    title = "{The Rapidity Renormalization Group}",
    eprint = "1104.0881",
    archivePrefix = "arXiv",
    primaryClass = "hep-ph",
    doi = "10.1103/PhysRevLett.108.151601",
    journal = "Phys. Rev. Lett.",
    volume = "108",
    pages = "151601",
    year = "2012"
}

@article{Chiu:2012ir,
    author = "Chiu, Jui-Yu and Jain, Ambar and Neill, Duff and Rothstein, Ira Z.",
    title = "{A Formalism for the Systematic Treatment of Rapidity Logarithms in Quantum Field Theory}",
    eprint = "1202.0814",
    archivePrefix = "arXiv",
    primaryClass = "hep-ph",
    reportNumber = "INT-PUB-11-057, CALT-68-2864",
    doi = "10.1007/JHEP05(2012)084",
    journal = "JHEP",
    volume = "05",
    pages = "084",
    year = "2012"
}

@article{Becher:2010tm,
    author = "Becher, Thomas and Neubert, Matthias",
    title = "{Drell-Yan Production at Small $q_T$, Transverse Parton Distributions and the Collinear Anomaly}",
    eprint = "1007.4005",
    archivePrefix = "arXiv",
    primaryClass = "hep-ph",
    reportNumber = "HD-THEP-10-13, MZ-TH-10-26",
    doi = "10.1140/epjc/s10052-011-1665-7",
    journal = "Eur. Phys. J. C",
    volume = "71",
    pages = "1665",
    year = "2011"
}

@article{Becher:2011dz,
    author = "Becher, Thomas and Bell, Guido",
    title = "{Analytic Regularization in Soft-Collinear Effective Theory}",
    eprint = "1112.3907",
    archivePrefix = "arXiv",
    primaryClass = "hep-ph",
    doi = "10.1016/j.physletb.2012.05.016",
    journal = "Phys. Lett. B",
    volume = "713",
    pages = "41--46",
    year = "2012"
}

@article{Li:2016axz,
    author = "Li, Ye and Neill, Duff and Zhu, Hua Xing",
    title = "{An exponential regulator for rapidity divergences}",
    eprint = "1604.00392",
    archivePrefix = "arXiv",
    primaryClass = "hep-ph",
    reportNumber = "FERMILAB-PUB-16-090-PPD-T, MIT-CTP-4795",
    doi = "10.1016/j.nuclphysb.2020.115193",
    journal = "Nucl. Phys. B",
    volume = "960",
    pages = "115193",
    year = "2020"
}

@article{Ebert:2018gsn,
    author = "Ebert, Markus A. and Moult, Ian and Stewart, Iain W. and Tackmann, Frank J. and Vita, Gherardo and Zhu, Hua Xing",
    title = "{Subleading power rapidity divergences and power corrections for q$_{T}$}",
    eprint = "1812.08189",
    archivePrefix = "arXiv",
    primaryClass = "hep-ph",
    reportNumber = "MIT-CTP 5087, DESY 18-207, DESY-18-207",
    doi = "10.1007/JHEP04(2019)123",
    journal = "JHEP",
    volume = "04",
    pages = "123",
    year = "2019"
}

@article{Kang:2019ysm,
    author = "Kang, Zhong-Bo and Liu, Xiaohui",
    title = "{Power Counting the Small-$x$ Observables}",
    eprint = "1910.10166",
    archivePrefix = "arXiv",
    primaryClass = "hep-ph",
    month = "10",
    year = "2019"
}

@article{Liu:2022ijp,
    author = "Liu, Hao-yu and Xie, Kexin and Kang, Zhongbo and Liu, Xiaohui",
    title = "{Single inclusive jet production in pA collisions at NLO in the small-x regime}",
    eprint = "2204.03026",
    archivePrefix = "arXiv",
    primaryClass = "hep-ph",
    doi = "10.1007/JHEP07(2022)041",
    journal = "JHEP",
    volume = "07",
    pages = "041",
    year = "2022"
}

@article{Mukherjee:2023snp,
    author = "Mukherjee, Swagato and Skokov, Vladimir V. and Tarasov, Andrey and Tiwari, Shaswat",
    title = "{Unified description of DGLAP, CSS, and BFKL evolution: TMD factorization bridging large and small x}",
    eprint = "2311.16402",
    archivePrefix = "arXiv",
    primaryClass = "hep-ph",
    doi = "10.1103/PhysRevD.109.034035",
    journal = "Phys. Rev. D",
    volume = "109",
    number = "3",
    pages = "034035",
    year = "2024"
}

@article{Passarino:1978jh,
    author = "Passarino, G. and Veltman, M. J. G.",
    title = "{One Loop Corrections for e+ e- Annihilation Into mu+ mu- in the Weinberg Model}",
    reportNumber = "Print-79-0284 (UTRECHT)",
    doi = "10.1016/0550-3213(79)90234-7",
    journal = "Nucl. Phys. B",
    volume = "160",
    pages = "151--207",
    year = "1979"
}

@article{Boussarie:2025bpq,
    author = "Boussarie, Renaud and Caucal, Paul and Korcyl, Piotr and Mehtar-Tani, Yacine",
    title = "{Rotating the Color Glass Condensate}",
    eprint = "2511.07509",
    archivePrefix = "arXiv",
    primaryClass = "hep-ph",
    doi = "10.1103/k59p-5nb6",
    journal = "Phys. Rev. Lett.",
    volume = "137",
    number = "12",
    pages = "121903",
    year = "2026"
}

@article{Altinoluk:2025tms,
    author = "Altinoluk, Tolga and Beuf, Guillaume and Penttala, Jani",
    title = "{Exploring rapidity regularization schemes at low $x$ with the DIS longitudinal structure function}",
    eprint = "2510.08550",
    archivePrefix = "arXiv",
    primaryClass = "hep-ph",
    doi = "10.1007/JHEP04(2026)125",
    journal = "JHEP",
    volume = "04",
    pages = "125",
    year = "2026"
}

@article{Huber:2005yg,
    author = "Huber, T. and Maitre, Daniel",
    title = "{HypExp: A Mathematica package for expanding hypergeometric functions around integer-valued parameters}",
    eprint = "hep-ph/0507094",
    archivePrefix = "arXiv",
    doi = "10.1016/j.cpc.2006.01.007",
    journal = "Comput. Phys. Commun.",
    volume = "175",
    pages = "122--144",
    year = "2006"
}

@article{Huber:2007dx,
    author = "Huber, Tobias and Maitre, Daniel",
    title = "{HypExp 2, Expanding Hypergeometric Functions about Half-Integer Parameters}",
    eprint = "0708.2443",
    archivePrefix = "arXiv",
    doi = "10.1016/j.cpc.2007.11.007",
    journal = "Comput. Phys. Commun.",
    volume = "178",
    pages = "755--776",
    year = "2008"
}

\end{document}